\documentclass[usenatbib]{mnras}

\usepackage[T1]{fontenc}

\DeclareRobustCommand{\VAN}[3]{#2}
\let\VANthebibliography\thebibliography
\def\thebibliography{\DeclareRobustCommand{\VAN}[3]{##3}\VANthebibliography}

\usepackage{amsmath,amstext,physics}
\usepackage{float}
\usepackage[export]{adjustbox}
\usepackage{graphicx}
\usepackage{printlen,enumitem}
\usepackage{txfonts} 
\usepackage[figure,figure*]{hypcap} 
\usepackage{sidecap}
\usepackage{comment}
\usepackage{subcaption}
\usepackage{xcolor}
\usepackage[normalem]{ulem}
\usepackage{orcidlink}

\newcommand\msun[1]{{\rm M}_{\odot}}
\newcommand{\Msun}{{\rm M}_{\odot}}

\newcommand{\disperse}{\texttt{DisPerSE}}
\newcommand{\nbody}{$N$-body}

\title[The cosmic web in CAMELS]{Tracing the cosmic web and impact of baryonic physics in CAMELS}

\author[J. Mercedes-Feliz et al.]{Jonathan~Mercedes-Feliz\orcidlink{0000-0002-8390-6726},$^{1}$\thanks{E-mail: jonathan.mercedes\_feliz@uconn.edu}
Daniel Angl{\'e}s-Alc{\'a}zar\orcidlink{0000-0001-5769-4945},$^{1}$
Pragyan Yadav\orcidlink{0009-0007-3885-5265},$^{1}$
Sagan Sutherland\orcidlink{0009-0009-3195-3211},$^{1}$\newauthor
Boon~Kiat Oh\orcidlink{0000-0003-4597-6739},$^{2,1}$
Katarina Kraljic\orcidlink{0000-0001-6180-0245},$^{3}$
Daisuke Nagai\orcidlink{0000-0002-6766-5942},$^{4,5}$
Xavier Sims\orcidlink{0009-0000-6189-099X},$^{1}$
Isabel Medlock\orcidlink{0009-0000-7415-8239},$^{5}$\newauthor
Christopher C. Lovell\orcidlink{0000-0001-7964-5933},$^{6,7}$
Yueying Ni\orcidlink{0000-0001-7899-7195},$^{8}$
Tjitske Starkenburg\orcidlink{0000-0003-2539-8206},$^{9,10,11}$
Romeel Dav{\'e}\orcidlink{0000-0003-2842-9434},$^{12,13}$\newauthor
Shy Genel\orcidlink{0000-0002-3185-1540},$^{14,15}$
and Francisco Villaescusa-Navarro\orcidlink{0000-0002-4816-0455}$^{14,16}$
\\
$^{1}$Department of Physics, University of Connecticut, 196 Auditorium Road, U-3046, Storrs, CT 06269-3046, USA \\
$^{2}$School of Physics, Korea Institute for Advanced Study, 85 Hoegiro, Dongdaemun-gu, Seoul 02455, Republic of Korea \\
$^{3}$Universit{\'e} de Strasbourg, CNRS, Observatoire Astronomique de Strasbourg, UMR 7550, F-67000 Strasbourg, France \\
$^{4}$Department of Physics, Yale University, New Haven, CT 06520, USA \\
$^{5}$Department of Astronomy, Yale University, New Haven, CT 06520, USA \\
$^{6}$Kavli Institute for Cosmology, University of Cambridge, Madingley Road, Cambridge CB3 0HA, UK \\
$^{7}$Institute of Astronomy, University of Cambridge, Madingley Road, Cambridge CB3 0HA, UK\\
$^{8}$Michigan Institute for Data and AI in Society, University of Michigan, Ann Arbor, MI, 48109, USA\\
$^{9}$Department of Physics and Astronomy, Northwestern University, 2145 Sheridan Road, Evanston IL 60208, USA\\
$^{10}$Center for Interdisciplinary Exploration and Research in Astrophysics (CIERA), Northwestern University, 1800 Sherman Avenue, Evanston IL 60201, USA\\
$^{11}$ NSF-Simons AI Institute for the Sky (SkAI), 172 E. Chestnut Street, Chicago, IL 60611, USA\\
$^{12}$Institute for Astronomy, University of Edinburgh, Royal Observatory, Edinburgh, EH9 3HJ, UK\\
$^{13}$Department of Physics and Astronomy, University of the Western Cape, Bellville, Cape Town 7535, South Africa\\
$^{14}$Center for Computational Astrophysics, Flatiron Institute, New York, NY 10010, USA\\
$^{15}$Columbia Astrophysics Laboratory, Columbia University, 550 West 120th Street, New York, NY 10027, USA\\
$^{16}$Department of Astrophysical Sciences, Princeton University, Princeton, NJ 08544, USA
}

\date{Accepted XXX. Received YYY; in original form ZZZ}

\pubyear{2026}

\begin{document}
\label{firstpage}
\pagerange{\pageref{firstpage}--\pageref{lastpage}}
\maketitle

\begin{abstract}
We compare the cosmic web filament networks traced by dark matter (DM) and gas in CAMELS simulations across four galaxy formation models (ASTRID, IllustrisTNG, SIMBA, and Swift-EAGLE), together with matched \nbody\ simulations. Using the Discrete Persistent Structures Extractor (\disperse) with common gridding, smoothing, mean normalisation, and persistence selection, we examine the response of filament length functions and halo-centred connectivity, multiplicity, and branching to systematic variations in cosmological parameters and the strength of stellar and active galactic nuclei (AGN) feedback. DM-derived networks change little between matched \nbody\ and hydrodynamic simulations, with limited baryonic back-reaction on the filament length distribution and halo topology. In contrast, gas-derived networks contain fewer filaments, have length distributions shifted towards longer structures, and generally show lower connectivity and multiplicity than their DM-derived counterparts. Across the CAMELS parameter variations, the DM filament abundance increases systematically with $\Omega_{\rm m}$ and decreases with $\sigma_8$ across all four galaxy formation models, while remaining comparatively insensitive to variations in the feedback parameters. Gas filament abundance also decreases with increasing $\sigma_{8}$ in all four models, while its response to $\Omega_{\rm m}$ and to galaxy formation physics is stronger and more model dependent. These results show that the resolved DM filament network provides a robust tracer of cosmological variation, while the gaseous cosmic web is substantially more sensitive to baryonic physics and may therefore provide complementary constraints on feedback processes in galaxy formation.
\end{abstract}



\section{Introduction}
\label{sec:intro}

The large-scale structure of the Universe forms a cosmic web of sheets, filaments, nodes, and voids that emerges from gravitational instability in an initially nearly Gaussian density field \citep[e.g.,][]{Bond1996,Aragon-Calvo2010,Codis2018}. Filaments are a key component of this network, connecting haloes across a wide range of masses and shaping the anisotropic flow of matter into galaxies. Cosmic filaments influence how dark matter (DM) and gas are distributed around haloes, how galaxies accrete material, and how angular momentum is built up through the surrounding large-scale structure. Understanding the physical mechanisms that shape the cosmic web, and how baryonic processes alter it, is essential for connecting observations of galaxies and intergalactic gas to the underlying DM distribution that drives cosmic structure formation.

A growing body of work has sought to characterise the geometry and connectivity of the cosmic web using both simulations and observations \citep[e.g.,][]{Cautun2014,Tempel2014,Laigle2018,Malavasi2020,Rost2020}. Filament-finding algorithms have been applied to DM fields, galaxy distributions, and halo catalogues to study how cosmic web environment relates to galaxy properties such as spin alignment, colour, star formation, metallicity, gas content, and morphology \citep[e.g.,][]{Dubois2014,CroneOdekon2018,Kraljic2018,GaneshaiahVeena2019,Chen2019,Donnan2022,OKane2024,Bulichi2024}. These studies suggest that the cosmic web is not simply a visual description of large-scale structure, but a measurable environment whose geometry and connectivity are linked to galaxy evolution.

The recovered filament network depends on both the tracer used to sample the density field \citep[e.g.,][]{Zakharova2023,Bahe2025} and on the web identification or reconstruction method \citep{Libeskind2018}. Recent studies have applied the \emph{Discrete Persistent Structures Extractor} \citep[\disperse;][]{Sousbie2011theory,Sousbie2011illustration} to simulated and observed galaxy or halo catalogues \citep[e.g.,][]{Kraljic2019,Cornwell2023,Gallagher2026}, used continuous density reconstructions \citep[e.g.,][]{Santoni2024,Hasan2024}, or developed alternative graph-based filament finders such as \textsc{T-Rex} \citep{Bonnaire2020}. Many observationally motivated studies rely on discrete tracers, such as galaxies or haloes, which may introduce effects from sparse sampling, galaxy bias, survey selection, and the nontrivial relation between galaxies and the underlying matter field. 
Direct comparisons in simulations show that filament networks reconstructed from galaxies and from the DM distribution do not necessarily coincide even within the same underlying large-scale structure \citep[e.g.,][]{Chen2015,Laigle2018}. Continuous density field approaches therefore provide a complementary view in which the underlying simulated matter components can be compared directly, without first selecting a discrete galaxy or halo population.

The role of baryons adds a second layer of complexity. Current uncertainties in subgrid prescriptions for star formation, stellar feedback, and active galactic nuclei (AGN) feedback \citep[e.g.,][]{Somerville&Dave2015,Crain2023} mean that the baryonic cosmic web may depend on the implementation of galaxy formation physics. This is particularly important for gas, which is directly affected by pressure forces, shocks, radiative cooling, and feedback-driven redistribution. 
Simulations further show that gas around filament spines is multiphase and can have radial distributions and thermodynamic structure that differ from the collisionless matter distribution \citep{Dolag2006,Martizzi2019,Tuominen2021,Galarraga-Espinosa2022}.
Filament gas thermodynamics also correlates with the gas mass per unit filament length \citep{Galarraga-Espinosa2026_linemass}.
Recent work on gas-field topology has shown that stellar and AGN feedback can leave measurable large-scale signatures in the geometry and topology of gas fields \citep{Schimd2024}. Similarly, studies of baryonic effects in simulations have shown that feedback can redistribute baryons relative to the DM distribution and alter matter clustering \citep{Borrow2020,vanDaalen2020,Delgado2023,Gebhardt2024}, while baryonic back-reaction can also modify the DM distribution itself in hydrodynamic simulations relative to matched \nbody\ simulations \citep{vanDaalen2011,Gebhardt2026}. These results motivate asking not only where the DM skeleton lies, but how closely the gas skeleton follows it and how this relation varies across galaxy formation models.

In this study, we quantify the filamentary structure of the cosmic web and its dependence on cosmology and baryonic physics using simulations from the Cosmology and Astrophysics with MachinE Learning Simulations \citep[CAMELS;][]{Villaescusa-Navarro2021c,Villaescusa-Navarro2023} project at $z=0$. Using \disperse, we extract the cosmic web skeleton directly from the full DM and gas density fields. Unlike tracer-based analyses, this field-based approach does not construct the cosmic web from a sparsely sampled galaxy or halo population. We place the different density fields on the same grid, apply the same spatial smoothing, normalise each field by its own mean density, and use a common dimensionless persistence threshold and graph post-processing. This provides a controlled basis for separating differences associated with baryonic back-reaction, tracer choice, and variations in the underlying cosmological and galaxy formation models.
The CAMELS suite is well suited to this problem because it systematically varies both cosmological and astrophysical parameters while maintaining consistent resolution across different models and paired \nbody\ and hydrodynamic simulations with identical initial conditions. The four galaxy formation models considered here, SIMBA \citep{Dave2019}, IllustrisTNG \citep{Weinberger2017,Pillepich2018}, ASTRID \citep{Bird2022,Ni2022,Ni2023}, and Swift-EAGLE (Lovell et al.\ in prep.), implement different hydrodynamic solvers and prescriptions for key physics ingredients such as star formation, stellar feedback, and AGN feedback. This makes CAMELS a controlled testbed for separating cosmological trends from baryonic model dependence.

CAMELS was originally designed to train and benchmark machine learning methods, including fast simulation emulators \citep{Hassan2022,Delgado2023,Lee2024} and cosmological inference tools \citep{Villaescusa-Navarro2022,deSanti2023,Lovell2025}, but it has also become a framework for testing how galaxy formation predictions depend on subgrid physics \citep[][Oh et al. in prep.]{Ni2023,Tillman2023a,Gebhardt2024,Medlock2024,Medlock2025b}. Recent CAMELS work further shows that the impact of environment on galaxy properties such as star formation rates or halo baryon fractions depends on the adopted galaxy formation model \citep{Sims2026}. Our analysis extends this model comparison approach to the cosmic web itself by asking how filament statistics change with cosmology, feedback, and tracer choice.

This paper is organised as follows. \S\ref{sec:methods} describes the simulation data, construction and normalisation of the density fields, \disperse\ extraction, graph construction, halo matching, and statistical methods. \S\ref{sec:filaments} introduces the cleaned filament network. \S\ref{sec:dmo_vs_hydro} compares matched \nbody\ and hydrodynamic DM skeletons, while \S\ref{sec:gastracers} compares skeletons traced by DM and gas within the hydrodynamic simulations. \S\ref{sec:1P_variations} examines the response of the recovered networks to systematic variations in cosmological and astrophysical parameters. \S\ref{sec:network_theory} presents complementary global graph-level measurements. \S\ref{sec:discussion} discusses the results in the context of previous work and methodological limitations, and \S\ref{sec:conclusions} summarises our main findings.

\begin{table*}
  \centering
  \caption{Physical meaning of the four astrophysical parameters ($A_{\rm SN1}$, $A_{\rm SN2}$, $A_{\rm AGN1}$, $A_{\rm AGN2}$) in the SIMBA, IllustrisTNG, ASTRID, and Swift-EAGLE suites. The fiducial value of each dimensionless multiplier is unity ($A_{\rm SN1}=A_{\rm SN2}=A_{\rm AGN1}=A_{\rm AGN2}=1$). $A_{\rm SN1}$ and $A_{\rm AGN1}$ take the values $\{$0.25, 0.5, 1, 2, 4$\}$, while $A_{\rm SN2}$ and $A_{\rm AGN2}$ span approximately $\{$0.5, $1/\sqrt{2}$, 1, $\sqrt{2}$, 2$\}$. Although the same parameter labels are used across the four simulation suites, the physical quantity modified by a given parameter is model dependent, as listed below. Consequently, equal numerical changes in a parameter should not be interpreted as identical physical modifications across the four galaxy formation models.}
  \label{tab:feedback_parameters}

  \setlength{\tabcolsep}{6pt}
  \renewcommand{\arraystretch}{1.2}

  \begin{tabular*}{\textwidth}{@{\extracolsep{\fill}} l
      p{0.21\textwidth} p{0.21\textwidth} p{0.21\textwidth} p{0.21\textwidth}}
    \hline\hline
    Simulation & $A_{\rm SN1}$ & $A_{\rm SN2}$ & $A_{\rm AGN1}$ & $A_{\rm AGN2}$ \\
    \hline\hline
    SIMBA &
      Galactic winds:\newline mass loading &
      Galactic winds:\newline wind speed &
      QSO \& jet-mode BH feedback:\newline momentum flux &
      Jet-mode BH feedback:\newline jet speed \\
    \hline
    IllustrisTNG &
      Galactic winds:\newline energy per unit SFR &
      Galactic winds:\newline wind speed &
      Kinetic mode BH feedback:\newline energy per unit BH accretion &
      Kinetic mode BH feedback:\newline ejection speed / burstiness \\
    \hline
    ASTRID &
      Galactic winds:\newline energy per unit SFR &
      Galactic winds:\newline wind speed &
      Kinetic mode BH feedback:\newline energy per unit BH accretion &
      Thermal mode BH feedback:\newline energy per unit BH accretion \\
    \hline
    Swift-EAGLE &
      Galactic winds:\newline energy per unit SFR &
      Galactic winds:\newline metallicity dependence &
      BH feedback:\newline scaling of Bondi accretion rate &
      BH feedback: temperature\newline jump of gas particles in\newline feedback events \\
    \hline
  \end{tabular*}
\end{table*}

\section{Methods}
\label{sec:methods}

\subsection{CAMELS project} \label{subsec:camels_methods}

In this work we use simulations from the CAMELS public data release\footnote{\url{https://camels.readthedocs.io/en/latest/}} \citep[][]{Villaescusa-Navarro2023}. Each simulation evolves a comoving volume of $V_{\rm box}=(25\,h^{-1}{\rm Mpc})^3$. The hydrodynamic simulations begin with $256^3$ DM particles and $256^3$ gas particles, with mass resolution \(m_{\rm DM}=6.49\times10^{7}\,(\Omega_{\rm m}-\Omega_{\rm b})/0.251\,h^{-1}\,\Msun\) and \(m_{\rm b}=1.27\times10^{7}\,\Omega_{\rm b}/0.049\,h^{-1}\,\Msun\). The CAMELS dataset adopts a fiducial cosmology with parameters \(\Omega_{\rm m}=0.3\), \(\Omega_{\rm b}=0.049\), \(\sigma_{8}=0.8\), and \(h=0.6711\). The cosmological parameter variations considered here span \(0.1\leq\Omega_{\rm m}\leq0.5\) and \(0.6\leq\sigma_{8}\leq1.0\).

The relatively small volume of each simulation limits the range of spatial scales and environments sampled by CAMELS. In particular, density fluctuations on scales larger than the simulation box are not represented, and the most massive haloes and longest filamentary structures are poorly sampled. Our analysis therefore focuses on comparative measurements of the resolved filamentary networks across matter tracers, cosmologies, and galaxy formation models, rather than on recovering the full cosmological distribution of filament properties.

To quantify changes in the cosmic web associated with baryonic physics, we compare CAMELS \nbody\ simulations with their hydrodynamic counterparts, where each pair shares identical initial conditions. The \nbody\ simulations evolve the matter collisionlessly, whereas the hydrodynamic simulations additionally model the gas and the galaxy formation processes described below. We analyse CAMELS simulations based on the four galaxy formation models briefly described below.

\subsubsection{SIMBA} \label{subsubsec:SIMBA}
SIMBA \citep[][]{Dave2019}, the successor to MUFASA \citep[][]{Dave2016}, uses GIZMO \citep[][]{Hopkins2015gizmo} to solve gravity and hydrodynamics, with radiative cooling and photoionization from \textsc{Grackle}-3.1 \citep[][]{Smith2017}. Stellar feedback is implemented using two-phase, kinetic galactic winds as in MUFASA, with wind velocities and mass-loading factors calibrated to FIRE results \citep[][]{Muratov2015,Angles-Alcazar2017b}. Supermassive black hole (SMBH) growth combines gravitational-torque accretion for cold gas \citep[][]{Hopkins&Quataert2011,Angles-Alcazar2017a} with Bondi accretion for hot gas \citep[][]{Bondi1952}. AGN feedback includes kinetic quasar-mode winds \citep[][]{Angles-Alcazar2017a} and high-speed collimated jets \citep{Dave2019}.

\subsubsection{IllustrisTNG} \label{subsubsec:IllustrisTNG}
IllustrisTNG, the successor to Illustris \citep[][]{Genel2014,Vogelsberger2014}, uses AREPO \citep[][]{Springel2010} to solve gravity and magnetohydrodynamics, with radiative cooling following \citet{Katz1996}, \citet{Wiersma2009b}, and \citet{Rahmati2013}. Stellar feedback–driven galactic winds follow a kinetic scheme based on \citet{Springel2003} and are fully described in \citet{Pillepich2018}. The SMBH framework builds on \citet{Springel2005}, \citet{Sijacki2007}, \citet{Vogelsberger2013}, and \citet{Weinberger2017}. AGN feedback includes thermal high-accretion and kinetic low-accretion feedback, together with radiative effects associated with the SMBH population.

\subsubsection{ASTRID} \label{subsubsec:ASTRID}
ASTRID uses \textsc{MP-Gadget} \citep{Feng2018} with smoothed particle hydrodynamics (SPH), and radiative cooling and heating following \citet{Vogelsberger2013}. Stellar feedback is kinetic, launching wind particles from newly formed stars. The CAMELS implementation \citep[][]{Ni2023} does not include the original subgrid dynamical friction treatment for SMBHs, but extends the production ASTRID model \citep[][]{Bird2022,Ni2022} with a two-mode AGN feedback prescription that injects thermal feedback at high accretion rates and kinetic feedback at low accretion rates. Feedback energy is coupled to gas within the local BH environment, with the implementation described in detail in \citet{Ni2023}.

\subsubsection{Swift-EAGLE} \label{subsubsec:Swift-EAGLE}
Swift-EAGLE solves gravity and hydrodynamics with Swift \citep[][]{Schaller2024} using the \textsc{SPHENIX} SPH scheme \citep[][]{Borrow2022}, and implements a modified EAGLE galaxy formation model \citep[][]{Schaye2015,Crain2015}. Radiative cooling and heating follow \citet{Wiersma2009a} on an element-by-element basis. Star formation follows a modified \citet{Schaye2008} prescription with metallicity-dependent density and temperature thresholds. Stellar feedback is thermal and stochastic \citep{DallaVecchia2012}. AGN feedback follows \citet{Booth2009}, with thermal energy injected stochastically in proportion to the BH accretion rate. Both stellar and AGN feedback deposit thermal energy in discrete events after sufficient energy has accumulated to heat neighbouring gas above the prescribed temperature increment, reducing immediate radiative losses.

\subsection{Datasets and parameter variations} \label{subsec:dataset_parameter_variation}

Simulation suites in CAMELS are organised into datasets according to how parameters or initial conditions are varied. We use two sets in this work:
\begin{itemize}[label={},leftmargin=0pt]
  \item \makebox[1em][l]{\textbullet} \textbf{Cosmic Variance (CV) set:} The CV set contains 27 realisations for each galaxy formation model in which the cosmological and astrophysical parameters are fixed at their fiducial values while the initial random seed is varied (different initial conditions). We use these simulations to quantify realisation-to-realisation variation at fixed physics. They also provide the basis for our paired comparisons: when comparing matched \nbody\ and hydrodynamic simulations, or DM and gas cosmic web skeletons extracted from the same hydrodynamic simulation, measurements from the same CV realisation are paired before constructing differences or statistical tests. We therefore treat the simulation realisation, rather than individual filaments or haloes pooled across boxes, as the independent unit when estimating CV-level differences.
  
  \item \makebox[1em][l]{\textbullet} \textbf{One-parameter-at-a-time (1P) set:} The 1P simulations vary one parameter while all others are held fixed at their fiducial values. The full CAMELS 1P dataset includes additional model-specific parameters, up to 28 parameters (depending on the simulation family; \citealt{Ni2023}). Here we focus on the ``six-parameter 1P set'', varying two cosmological parameters ($\Omega_{\rm m}$, \(\sigma_{8}\)) and four astrophysical parameters that control stellar (\(A_{\rm SN1}\), \(A_{\rm SN2}\)) and AGN (\(A_{\rm AGN1}\), \(A_{\rm AGN2}\)) feedback in each galaxy formation model. Each parameter is sampled at five values, consisting of the fiducial model and two variations on either side. The cosmological parameters are sampled at $\Omega_{\rm m}=\{0.1, 0.2, 0.3, 0.4, 0.5\}$ and $\sigma_{8}=\{0.6, 0.7, 0.8, 0.9, 1\}$. 
  Across the $\Omega_{\rm m}$ variations considered here, $\Omega_{\rm b}=0.049$ is held fixed, so the cosmic baryon fraction, $f_{\rm b}=\Omega_{\rm b}/\Omega_{\rm m}$, decreases as $\Omega_{\rm m}$ increases. The response of the gas-derived filament network may therefore reflect changes in both gravitational structure formation and the relative baryon content.
  The sampled values and model-dependent physical meanings of the four astrophysical parameters are summarized in Table~\ref{tab:feedback_parameters}. These simulations allow us to isolate the response of the filament and halo topology statistics to changes in one cosmological or feedback parameter at a time.
\end{itemize}
Unless otherwise stated, all primary results in this work are evaluated at \(z=0\).

\subsection{DisPerSE} \label{subsec:disperse_methods}

To identify filament spines and maxima in CAMELS, we use the publicly available\footnote{\url{https://www2.iap.fr/users/sousbie/web/html/ indexd41d.html}} \disperse\ \citep{Sousbie2011theory, Sousbie2011illustration}. \disperse\ is a topological structure-finding algorithm that constructs the discrete Morse–Smale complex of a scalar field \(f\) and extracts its ridge network, or ``skeleton''.

The Morse--Smale complex partitions the field into ascending and descending manifolds associated with its critical points. In three dimensions, the Morse critical points are locations where the field gradient vanishes ($\nabla f=0$) and are classified as maxima, minima, and two classes of saddle points. These critical points and the integral lines connecting them encode the topology of the scalar field. In the post-processed skeleton used in this work, we additionally retain type-4 bifurcation points.
These bifurcation points mark geometric branch or merge locations in the decomposed skeleton and are therefore distinct from the Morse critical points identified directly from the density field. 

In this work, we supply \disperse\ with three-dimensional gridded density fields constructed directly from the simulated matter components. 
Filamentary ridges are represented by integral-line paths joining critical points. In the upper skeleton used here, the native ridge structure is associated primarily with maxima, 2-saddles, and bifurcation points. Each filament spine is stored as an ordered set of sampling points describing its geometry.

The robustness of a topological feature is quantified through its persistence $P$. For the absolute persistence used in this work, a paired feature has
\begin{equation*}
P = \left| f_{\rm high} - f_{\rm low} \right|,
\end{equation*}
where $f_{\rm high}$ and $f_{\rm low}$ are the scalar field values of the paired critical points. Absolute persistence therefore has the same units as the scalar field supplied to \disperse. 
This quantity is distinct from the persistence ratio, $f_{\rm high}/f_{\rm low}$, and from persistence significance expressed in units of $N_\sigma$, commonly used for density fields reconstructed from discrete tracers using the Delaunay Tessellation Field Estimator (DTFE; \citealt{Sousbie2011theory,Sousbie2011illustration}). We apply a persistence threshold to remove low-persistence topological features before constructing the filament network analysed below.

In the following subsection, we describe how the DM and gas density fields are constructed, smoothed, normalised, and passed to \disperse, followed by the graph-processing steps used to define the filament network analysed throughout this work.
Appendix~\ref{app:filament_definition} describes the graph cleaning procedure, Appendix~\ref{app:sensitivity} examines the persistence threshold and its effect on the filament length function, and Appendix~\ref{app:numerical_robustness} tests the sensitivity of the results to grid resolution, smoothing, and the adopted filament length range.

\subsection{Tracing dark matter and gas distributions} \label{subsec:dmtracers_methods}

Constructing the filament network directly from the underlying gridded density fields allows us to separate the cosmic web definition from the halo and galaxy catalogues that are subsequently associated with it, while avoiding introducing sparse sampling or galaxy-selection effects into the initial filament extraction.

For the CV simulations and 1P variations, we construct three directly comparable cosmic web skeletons from: (1) the total matter field in the \nbody\ simulations (``\nbody\ DM''), (2) the DM component in the hydrodynamic simulations (``hydrodynamic DM''), and (3) the gas component in the hydrodynamic simulations (``hydrodynamic gas''). The matter component used to construct the input field changes between these cases, while the grid resolution, Gaussian smoothing, field normalisation, persistence definition and threshold, periodic boundary treatment, and graph post-processing are held fixed. 
The \nbody\ DM versus hydrodynamic DM comparison quantifies differences in the recovered DM-defined networks between matched simulations with and without baryonic physics.
The hydrodynamic DM versus hydrodynamic gas comparison isolates the dependence on the matter component used to trace the network within the same hydrodynamic simulation. 
Finally, comparing the gas-derived network in each hydrodynamic simulation with the network traced by the collisionless matter in its matched \nbody\ run captures the combined effects of baryonic physics and tracer choice.

\subsubsection{Density field and pre-processing}\label{subsubsec:process-densityfield}

Starting from the coordinates and masses of the corresponding resolution elements, we construct the DM and gas fields on a regular three-dimensional grid with \(256\) cells per dimension spanning the full periodic volume of side length \(L_{\rm box}=25\,h^{-1}\,{\rm Mpc}\). Mass is deposited onto the grid using \textsc{Meshoid}\footnote{\textsc{Meshoid} is a lightweight particle\(\to\)mesh interpolator that constructs smoothed fields on user-defined grids using adaptive smoothing lengths; see \url{https://github.com/mikegrudic/meshoid}.} \citep{grudic_meshoid_2022}. For both the DM and gas fields, the adaptive smoothing lengths are determined using the nearest 32 resolution elements of the corresponding component, ensuring a consistent deposition procedure across simulation suites.

The resulting grid has a cell width \(\Delta x=L_{\rm box}/256\simeq 97.66\,h^{-1}\,{\rm kpc}\). We subsequently apply a three-dimensional Gaussian filter with width \(\sigma=2\) grid cells. This corresponds to $\sigma_{\rm phys}\simeq0.195\,h^{-1}\,{\rm Mpc}$, or ${\rm FWHM}=2\sqrt{2\ln 2}\,\sigma \simeq 4.71\,\Delta x=0.460\,h^{-1}\,{\rm Mpc}$. 
Using the same grid and physical smoothing scale allows us to compare filaments in the DM and gas fields across all four suites, including simulations that represent the gas with different hydrodynamic solvers.
Our measurements consequently characterise the filamentary network resolved at these scales, rather than the complete multiscale structure of the underlying density field.
Appendix~\ref{app:numerical_robustness} examines the dependence of the filament statistics on the grid and Gaussian smoothing choices and compares numerical configurations with matched physical smoothing scales.

Before passing the smoothed field to \disperse, we normalise each simulation and tracer independently by the mean of its smoothed density field over the full simulation volume.
For tracer $X$, where $X$ denotes \nbody\ DM, hydrodynamic DM, or hydrodynamic gas, we define 
\begin{equation*}
    C_{X}(\mathbf{x}) \equiv \frac{\rho_{X,\,{\rm sm}}(\mathbf{x})}{\left\langle \rho_{X,\,{\rm sm}} \right\rangle_{V}},
\end{equation*}
so that by construction, $\langle C_{X} \rangle_{V} = 1$.
This normalisation is essential when comparing different tracers and simulations using a common absolute persistence threshold. Under the positive rescaling $C=\rho/\langle \rho\rangle_{V}$, the additive persistence rescales as $P_{C}=P_{\rho}/\langle \rho \rangle_{V}$. A fixed numerical persistence cut applied directly to unnormalised density fields would therefore correspond to an effective dimensionless threshold $c_{\rm eff}=c_{\rm raw}/\langle \rho \rangle_{V}$, which changes with the mean field amplitude and hence with tracer and cosmological parameters. Normalising by the mean removes this global amplitude dependence while preserving the ordering of the scalar field. 
This normalisation places the different density fields on a common additive-persistence scale, but does not require their density distributions or persistence-pair distributions to be identical.
Appendix~\ref{app:persistence_normalisation} verifies the expected mapping between the native-density and mean-normalised persistence scales.

We extract the upper skeleton from each mean-normalised density grid using fully periodic boundaries and a fiducial additive persistence threshold of $c_{\rm per}=10$. We then apply one smoothing pass to the sampling points along the extracted filament spines and decompose overlapping arcs into separate segments, marking the locations where paths branch or merge. Appendix~\ref{app:filament_definition} gives the \disperse\ options used for extraction and conversion.
We adopt $c_{\rm per}=10$ based on the normalised-field persistence tests presented in Appendix~\ref{app:sensitivity}. Those tests follow the abundance of surviving critical points and filaments, the filament length distribution, and the relative behaviour of the DM– and gas-derived networks over a broad persistence range. The fiducial value retained a well-populated network for all three tracer choices while removing a substantial population of lower-persistence structures. Larger thresholds progressively enter a sparse-network regime, particularly for the gas field. 
We therefore adopt $c_{\rm per}=10$ as the fiducial threshold for comparisons among tracers and simulations.

\subsubsection{Critical points and cleaned filament graph} \label{subsubsec:cps-filament_definition}

For the native three-dimensional Morse--Smale complex, we follow the \disperse\ convention \(S=3,2,1,0\) for maxima (node), 2-saddles, 1-saddles, and minima (void), respectively. 
The upper skeleton primarily traces ridges connecting type-2 saddles to type-3 maxima. Decomposing overlapping arcs introduces type-4 bifurcation points where filament paths branch or merge. Type-3 maxima thus identify peaks in the density field, while type-4 points record the branching geometry of the extracted network.
In the decomposed skeleton, individual skeleton arcs can connect endpoints of types 2--3, 2--4, 3--4, and 4--4. Here and below, a ``type \(a\)--\(b\)'' skeleton arc denotes a polyline whose endpoint labels are \(a\) and \(b\) (e.g.\ 2--3 links a 2-saddle to a maximum, while 2--4 links a 2-saddle to a bifurcation). Intermediate sampling points along each polyline record the geometrical path of the ridge but are not themselves treated as topological vertices.

For the analysis used in this work, we convert the decomposed skeleton into a cleaned periodic graph. Type-2 saddles are retained as part of the stored ridge geometry but are not retained as vertices of the final analysis graph. Paths passing through these saddle points are joined so that the resulting graph is anchored by type-3 maxima and by the retained type-4 bifurcations required to preserve the resolved branching structure. We additionally merge very short bifurcation--maximum or bifurcation--bifurcation stubs whose characteristic scale is comparable to one grid cell. When such a merge is performed, the associated ridge geometry is rerouted and the local graph topology is recomputed so that the final connectivity is defined from the cleaned network rather than inherited from the pre-cleaning bookkeeping. For the fiducial \(256^3\) grid, one cell corresponds to \(\Delta x\simeq97.66\,h^{-1}\,{\rm kpc}\). Appendix~\ref{app:filament_definition} illustrates these operations schematically and quantifies their effect on the number and length of retained graph elements.

All graph geometry is treated periodically. Distances between sampling points and graph vertices are evaluated using minimum-image displacements, and a filament crossing a face of the simulation box remains a single physical graph connection. Any auxiliary coordinate introduced solely to represent or visualise a periodic crossing is not retained as an additional graph vertex. Consequently, periodic boundary handling does not create artificial degree-2 vertices or alter the connected-component count of the physical network. The final cleaned network therefore contains three classes of filaments (graph edges): maximum--maximum (\(3\)--\(3\)), maximum--bifurcation (\(3\)--\(4\)), and bifurcation--bifurcation (\(4\)--\(4\)). Type-3 maxima are the only vertices used for halo association. Type-4 bifurcations remain internal graph vertices that preserve how filament arms branch between maxima, but they are not interpreted as halo-like density peaks. This distinction underlies the definitions of multiplicity, branching, and connectivity introduced below.

This contraction and cleaning procedure defines the analysis graph used in this work; it is a post-processed representation of the \disperse\ skeleton rather than the native Morse--Smale complex returned by \disperse.

\subsubsection{Filament length and filament length function}\label{subsubsec:flf_definition}

For each cleaned filament, we define the filament length $L_{\rm f}$ as the sum of the three-dimensional distances between consecutive ordered sampling points along its spine, with all displacements evaluated using the periodic minimum-image convention:
\[ L_{\rm f} \equiv \sum_{j=1}^{N_{\rm p}-1} \big\|\Delta\mathbf{x}_{j, j+1}\big\|_{\rm min.image}\, , \]
where $N_{\rm p}$ is the number of ordered sampling points defining the filament. This definition therefore measures the arc length of the sampled filament path rather than the straight-line separation of its endpoints. 
We describe the filament population using the volume-normalised filament length function \citep[e.g.,][]{Wu2025}, 
\begin{equation*}
\Phi_{L} \;\equiv\; \frac{1}{V_{\rm box}}\,\frac{{\rm d}N}{{\rm d}\log_{10} L_{\rm f}}\,,
\end{equation*}
with units $(h^{-1}\,{\rm Mpc})^{-3}\,{\rm dex}^{-1}$. For a finite logarithmic bin $i$, we estimate 
\begin{equation*}
    \Phi_{L}(L_{{\rm f},\,i}) \;\approx\; \frac{N_i}{V_{\rm box}\,\Delta\log_{10} L_{{\rm f},\,i}}\,,
\end{equation*}
where $N_i$ is the number of filaments in the $i$-th bin centred at $L_{{\rm f},i}$ with width $\Delta\log_{10} L_{{\rm f},i}$, and $V_{\rm box}=L_{\rm box}^3$. 
For all simulations and tracer comparisons we use bins of width $0.1\,{\rm dex}$ in $\log_{10}(L_{\rm f}\,/\,h^{-1}\,{\rm kpc})$, with bin edges spanning from 1.95 to 4.45.
For the CV set, \(\Phi_L\) is measured independently in each realisation before any ensemble summary is constructed. We report the median across the 27 realisations together with the stated realisation-to-realisation percentile range. Individual filaments from different simulation volumes are not pooled when estimating CV realisations or when performing the paired \nbody--hydrodynamic and DM--gas comparisons described below.

\subsubsection{Connecting maxima to haloes} \label{subsubsec:maxima_to_halo}

Haloes in CAMELS are identified as Friends-of-Friends (FoF) groups with associated  sub-haloes identified by SUBFIND \citep{Springel2001}. Throughout this work, we use group-level halo properties unless stated otherwise. We define $M_{\rm halo}$ as the FoF group mass, where FoF groups are constructed using a linking length of 0.2 times the mean interparticle separation. 
For halo association, we consider only type-3 maxima in the cleaned \disperse\ skeleton.
We impose a minimum FoF group mass of $M_{\rm halo} > 10^{10}\,h^{-1}\Msun$ (for both the \nbody\ and hydrodynamic simulations) before associating haloes with type-3 maxima. For each selected halo, we identify the nearest type-3 maximum and retain the association only when that maximum independently identifies the same halo as its nearest halo. This mutual nearest-neighbour requirement produces a one-to-one halo--maximum catalogue and prevents multiple selected haloes from being assigned to the same skeleton maximum. The corresponding central subhalo is attached to each matched FoF group through the group catalogue, allowing central galaxy properties such as stellar mass to be associated with the same filament maximum when required.

\subsubsection{Matched \nbody--hydrodynamic halo samples}
\label{subsubsec:matched_halo_connectivity}

To compare the topology of the same physical halo population between the hydrodynamic and \nbody\ simulations, we construct matched halo catalogues between each hydrodynamic simulation and its corresponding \nbody\ counterpart. We follow the particle-overlap matching approach described in Section~2.3 of \citet{Gebhardt2026}, in which particles are assigned to haloes in one simulation and then mapped to their corresponding particle IDs in the paired simulation. The counterpart halo is identified as the halo containing the largest number of matched particles. 
For each candidate pair, we define the matched fraction as $f_{\rm match} = N_{\rm shared}/\,N_{\rm halo}$, where $N_{\rm shared}$ is the number of particles assigned to the dominant counterpart halo and $N_{\rm halo}$ is the number of particles in the source halo used for the match. We retain only pairs with $f_{\rm match}>0.5$ and additionally require the match to be reciprocal: the \nbody\ halo and  hydrodynamic halo must independently identify one another as their preferred counterpart. We refer to this reciprocal requirement as the cross-match criterion. 

Halo matching and \disperse\ cosmic web skeleton matching are performed independently. A matched \nbody\ and hydrodynamic halo pair does not require the two independently extracted skeletons to contain the same critical point, the same filament, or a one-to-one maximum correspondence. Instead, each member of the halo pair is matched to a type-3 maximum in the relevant skeleton following the methodology outlined in \S\ref{subsubsec:maxima_to_halo}. The matched halo pair therefore provides the common physical object through which the two network measurements are compared.

For the \nbody\ DM--hydrodynamic DM comparison in \S\ref{sec:dmo_vs_hydro}, we retain a halo pair only when the \nbody\ halo has a valid type-3 maximum association in the \nbody\ DM skeleton and the corresponding hydrodynamic halo has a valid type-3 maximum association in the hydrodynamic DM skeleton. For the hydrodynamic DM--gas comparison in \S\ref{sec:gastracers}, the same hydrodynamic halo must have a valid type-3 maximum association in both the DM-derived and gas-derived skeletons. We refer to these intersections as the strict two-skeleton samples. For the exact three-way comparison in Appendix~\ref{app:appendix_threeway}, we impose all association requirements simultaneously. The retained system must consist of a valid reciprocal \nbody--hydrodynamic halo pair for which the \nbody\ halo is associated with a maximum in the \nbody\ DM skeleton and the corresponding hydrodynamic halo is associated with maxima in both the hydrodynamic DM and hydrodynamic gas skeletons. All three topology measurements are therefore evaluated for the same underlying matched halo system. This prevents differences among the three tracer measurements from being generated simply by changes in the halo population entering the comparison.

\subsubsection{Connectivity, multiplicity, and branching}
\label{subsubsec:kappa_mu_branch}

The cleaned graph allows us to distinguish three related halo-centred topology measurements: local multiplicity, global connectivity, and downstream branching. We follow the conceptual distinction between connectivity and multiplicity introduced for persistent cosmic web skeletons by \citet{Codis2018}, in which connectivity counts the distinct peaks connected to a peak whereas multiplicity characterises the local number of filamentary arms. Here we implement these quantities on our cleaned maxima--bifurcation graph and introduce an additional branching statistic to isolate the contribution of downstream resolved bifurcations.

All three measurements are defined for haloes associated with type-3 maxima. For a halo-associated maximum $i$, we define the multiplicity $\mu_i$ as the number of distinct cleaned filament arms incident directly on that maximum. Multiplicity is therefore a local measurement of how many separate filamentary directions leave the density peak before accounting for subsequent splitting or branching at type-4 bifurcation points farther along those arms.
We define the connectivity $\kappa_{i}$ as the number of distinct type-3 maxima connected to maximum $i$ through the cleaned filament graph. Beginning with each local arm incident on the central maximum, the graph is followed through any intervening type-4 bifurcation until another type-3 maximum is reached. Each connected maximum is counted once. Thus, $\kappa_{i}$ measures the number of distinct peak-to-peak connections associated with the halo's local filament environment and is not equivalent to the immediate graph degree of the maximum (incident filaments on the maximum).

Motivated by this distinction, we additionally define the branching contribution
\begin{equation*}
    b_i \equiv \kappa_i-\mu_i,
\end{equation*}
such that $\kappa_i=\mu_i+b_i$ for every halo by construction.
A filament arm that reaches another maximum without additional resolved splitting contributes equally to $\mu$ and $\kappa$. By contrast, when an arm branches through one or more type-4 bifurcation points toward additional maxima, $\kappa$ can increase without a corresponding increase in the number of arms incident on the central maximum. The quantity $b$ therefore isolates the contribution of this downstream branching to the total halo connectivity.

For the common three-way halo sample, we additionally decompose the response of any topology statistic $T \in\{\kappa,\mu,b\}$ we define the tracer $\Delta_{\rm Tr}T$, baryonic $\Delta_{\rm B}T$, and total $\Delta_{\rm Tot}T$ effects as $$\Delta_{\rm Tr} T=T_{\rm Hydro\, gas}-T_{\rm Hydro\, DM},$$ $$\Delta_{\rm B} T=T_{\rm Hydro\, DM}-T_{N \rm \!-\!body\, DM},$$ and $$\Delta_{\rm Tot} T=T_{\rm Hydro\, gas}-T_{N \rm \!-\!body\, DM}.$$ 
These quantities satisfy $\Delta_{\rm Tot} T=\Delta_{\rm Tr} T + \Delta_{\rm B} T$ exactly for every halo. 
The same identity is preserved after averaging the topology measurements within an individual CV realisation and mass bin. However, because the plotted ensemble lines are medians of the CV-level responses, the median total response is not required to equal the sum of the separately evaluated median baryonic and tracer responses in every mass bin.

\subsubsection{Mass binning, CV aggregation, and statistical tests}
\label{subsubsec:binning_stats}

For the fiducial mass resolved halo topology relations, we use bins of width $\Delta \log_{10}M_{\rm halo}=0.25$ over the range $10.75\leq \log_{10}\big(M_{\rm halo}/h^{-1}\,\Msun\big)<14$. For matched \nbody\--hydrodynamic comparisons, the \nbody\ FoF mass, $M_{\rm halo}^{N\!-\! \rm body}$, provides the common mass coordinate for both measurements. For comparisons between the hydrodynamic DM- and gas-derived networks, both measurements refer to the same hydrodynamic halo, and we therefore use its FoF mass, \(M_{\rm halo}^{\rm Hydro}\), as the common mass coordinate.

Within each CV realisation and halo mass bin, we first compute the mean topology statistic over the strict matched-halo population in that bin. A realisation-level bin must contain at least three matched haloes to contribute to the ensemble summary. The central relation plotted in the figures is then the median of these CV-level means, and the shaded interval spans the 16$^{\rm th}$--84$^{\rm th}$ percentile range across the contributing CV realisations. Thus, the mean over haloes and the median over simulation realisations represent two distinct levels of the statistical hierarchy. We separately track the number of qualifying halo systems and the maximum-association completeness as functions of halo mass. Appendix~\ref{app:halo_topology_robustness} shows these diagnostics for the relevant skeleton combinations and tests how the topology responses change when the strict same-halo requirement is relaxed. These checks are particularly important at low halo mass, where maximum-association completeness can decline and differ between the DM- and gas-derived networks.

Direct comparisons between two networks are performed at the CV-realisation level. For a topology statistic $T$, simulation realisation $r$, and halo mass bin $j$, we define the paired difference  $$\Delta T_{r,\,j} = \langle T \rangle_{r,\,j}^{A} - \langle T \rangle_{r,\,j}^{B},$$ where $A$ and $B$ denote the two network definitions being compared and both measurements are evaluated on the corresponding strict common-halo population. We test whether the paired CV-level differences are consistent with zero using the two-sided Wilcoxon signed-rank test \citep{Wilcoxon1945}. We require at least six valid paired CV realisations before a test is evaluated for a given mass bin. The same method is used for the filament length function: $\Phi_{L}$ is measured separately in each CV simulation box, and comparisons are made between corresponding CV-level values rather than by pooling individual filaments across simulations. This preserves the pairing supplied by the common initial conditions and avoids treating individual haloes or filaments within one box as independent cosmological realisations.

Because the paired tests are evaluated independently in multiple mass or filament length bins, an uncorrected raw $p<0.05$ is not by itself treated as a detection. We control the false discovery rate (FDR) using the \citet{BenjaminiHochberg1995} procedure with a target level $\alpha_{\rm FDR}=0.05$ (see also \citealt{Miller2001}). We denote the adjusted $p$-values by $q_{\rm FDR}$ and regard bins with $q_{\rm FDR} < 0.05$ as statistically significant. The correction is performed separately for each simulation suite, measured statistic, and physical comparison, using the finite $p$-values across the tested bins of that relation. For global suite-level comparisons, such as differences in the total filament abundance or median filament length, the corresponding suite-level $p$-values are corrected across the four galaxy formation models rather than across length or mass bins. Confidence intervals on median paired responses are estimated by bootstrap resampling the contributing CV realisations with replacement while preserving the paired measurements within each resampled realisation. We use 10,000 bootstrap resamples. 

For the 1P simulations, the Spearman rank coefficient \(\rho_S\) is used to describe monotonic responses across the five sampled parameter values. Its two-sided significance is evaluated from the exact permutation distribution over all $5!=120$ possible orderings of the five sampled values. For a fixed tracer and varied 1P parameter, the four suite-level exact Spearman $p$-values are additionally corrected across the four galaxy formation models  using the Benjamini--Hochberg procedure. Pearson $r$ is quoted only as a descriptive measure when a relation is approximately linear. Given the small number of sampled values, the correlation coefficients are interpreted together with the amplitude and form of the response rather than as standalone evidence for a physical trend. The CV reference ranges shown with the parameter-response figures in \S\ref{sec:1P_variations} are descriptive rather than formal detection intervals. They represent realisation-to-realisation variation at the fiducial parameter values after the centring procedure specified for each figure. Because the 1P set contains only one simulation at each parameter value, the corresponding 1P halo topology comparison uses a stricter halo count requirement than the CV relations. A halo mass bin is retained for a five-point parameter sequence only when it contains at least 10 strict DM--gas halo associations at every sampled parameter value.

\begin{figure*}
\centerline{\includegraphics[height=0.44\textwidth]{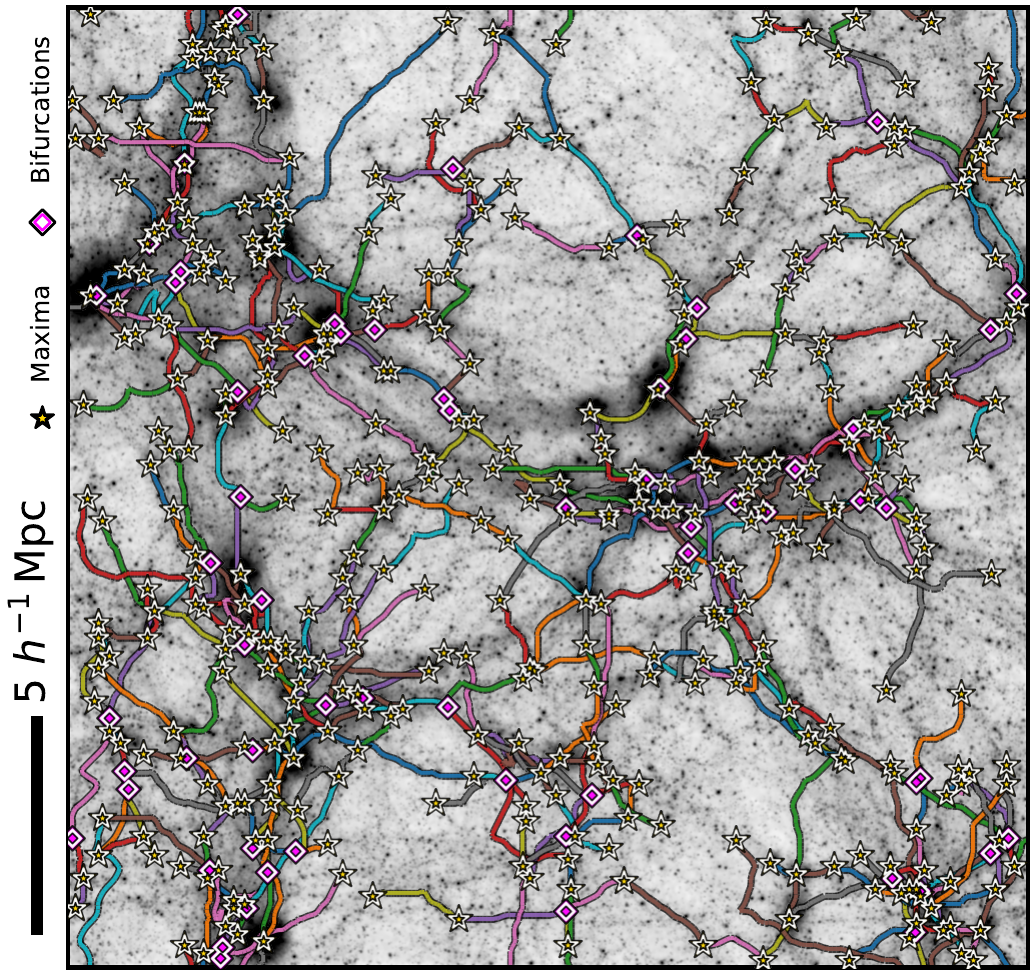}
\includegraphics[height=0.44\textwidth]{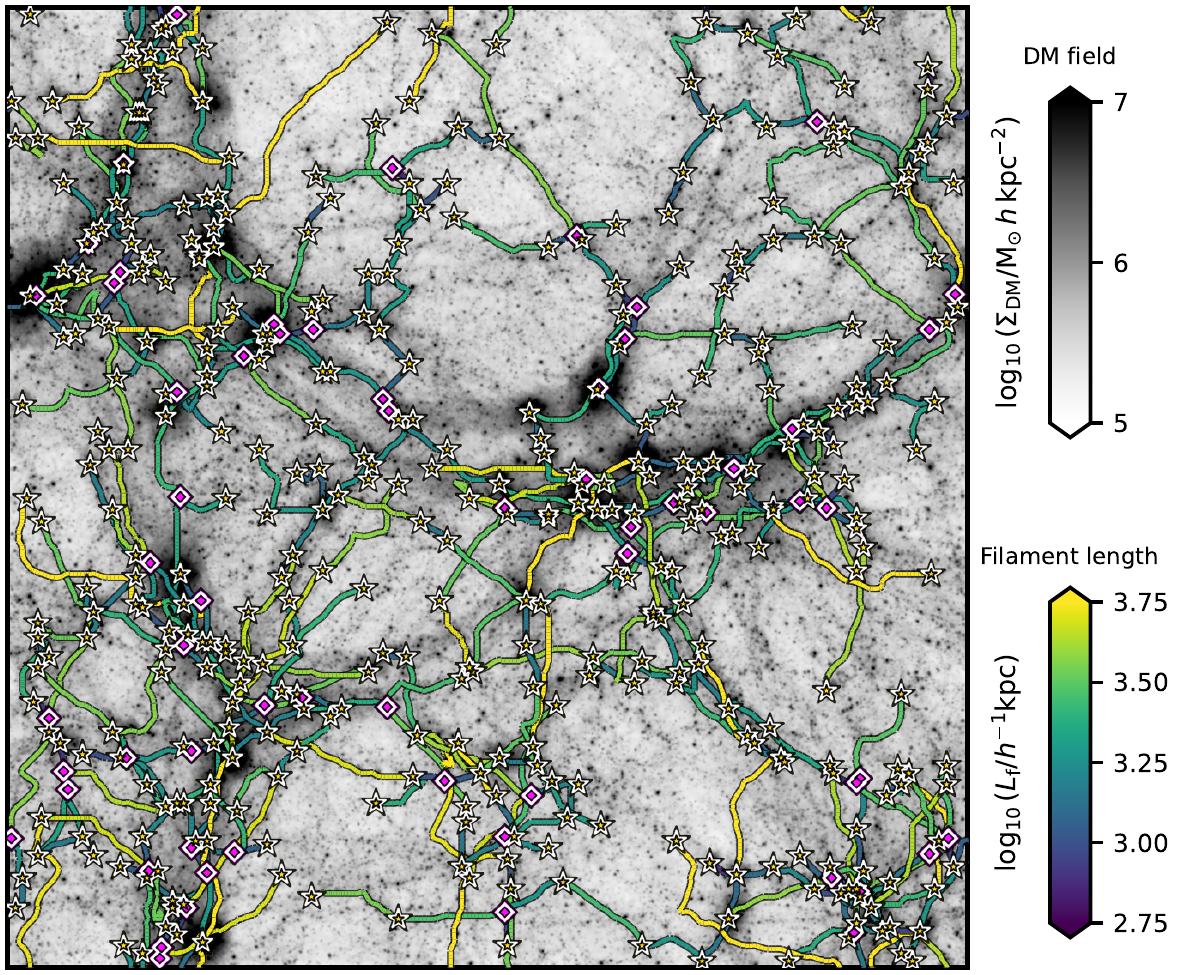}}
\caption{Projected DM surface density for the $(25\,h^{-1}\,{\rm Mpc})^{3}$ volume at $z=0$ from the SIMBA CV\!\_0 hydrodynamic simulation, overlaid with the cleaned \disperse\ filament graph. \textit{Left:} Type-3 maxima are shown as star markers and are used for halo association, while diamond markers denote type-4 bifurcation points that preserve the branching structure of the network. Coloured lines show individual cleaned filaments connecting type-3 maxima and retained type-4 bifurcations. \textit{Right:} The same cleaned network, now colouring the filaments by their lengths ($L_{\rm f}$). The network closely traces the prominent ridges of the underlying DM distribution, with filament lengths extending from sub-$h^{-1}\,{\rm Mpc}$ scales to several $h^{-1}\,{\rm Mpc}$. This maxima-anchored graph representation is used for all subsequent filament and halo topology measurements.}
\label{fig:filament_overview} 
\end{figure*}

\subsubsection{Graph construction and global network statistics}
\label{subsubsec:graph_construction}

Graph-based descriptions provide a complementary view of large-scale structure by explicitly encoding network connectivity and topology. Previous cosmological applications have constructed graphs directly from galaxy catalogues using distance- or linking-based rules, both in observational data sets such as the COSMOS field \citep[e.g.][]{Hong2015,deRegt2018} and in simulation-based galaxy catalogues used for cosmological inference \citep[e.g.][]{Villanueva-Domingo2022,deSanti2023}. Here, by contrast, the graph is defined directly by the cleaned filament network identified from the \disperse\ skeleton, so that graph edges correspond to retained filamentary connections rather than to links imposed through an additional proximity criterion.

We begin from the same cleaned network used throughout the paper and define an undirected graph \(G=(V,E)\). Each retained type-3 maximum and retained type-4 bifurcation forms a graph vertex \(v\in V\), while the cleaned 3--3, 3--4, and 4--4 filaments form the graph edges \(e\in E\). Type-2 saddles are not retained as graph vertices after the cleaning procedure described in \S\ref{subsubsec:cps-filament_definition}; their geometry, together with the intermediate sampling points along each filament, is retained only to describe the filament path and length. Type-4 bifurcations remain part of the graph because they preserve the resolved branching structure, but they are not used as halo-associated density peaks.

For each cleaned graph, we measure the number of vertices $|V|$, the number of edges $|E|$, the number of connected components $N_{\rm cc}$, the vertex degree $k_v$, and its graph mean
\begin{equation*}
    \bar{k}
    \equiv
    \frac{1}{|V|}
    \sum_{v\in V} k_v
    =
    \frac{2|E|}{|V|},
\end{equation*}
where $k_v$ is the number of graph edges incident on vertex $v$ \citep{Newman2003}. A connected component is a maximal subset of vertices for which every pair is joined by a path. We additionally define the graph cycle rank, or first Betti number,
\begin{equation*}
    \beta_1 = |E|-|V|+N_{\rm cc},
\end{equation*}
which gives the number of independent cycles in an undirected graph.

Together, $N_{\rm cc}$ and $\beta_1$ distinguish changes in graph size from changes in its coarse global topology. The vertex degree $k_v$ and its graph mean $\bar{k}$ are distinct from the halo-centred connectivity $\kappa$, multiplicity $\mu$, and branching contribution $b$ defined in Section~\ref{subsubsec:kappa_mu_branch}. The global graph statistics include both type-3 maxima and retained type-4 bifurcations and describe the complete cleaned network, whereas $\kappa$, $\mu$, and $b$ are defined only for halo-associated type-3 maxima and explicitly follow the surrounding graph through downstream bifurcations. The global graph analysis presented in \S\ref{sec:network_theory} is performed on the DM-derived skeletons.

For positive global graph quantities \(Q\), the response when a 1P parameter is varied is expressed relative to the corresponding fiducial value as
\begin{equation*}
    \Delta\log_{10}Q
    =
    \log_{10}
    \left(
        \frac{Q(X)}
             {Q(X_{\rm fid})}
    \right).
\end{equation*}
This convention matches the fiducial-relative response used for the filament abundance.

\begin{figure}
\includegraphics[width = \columnwidth]{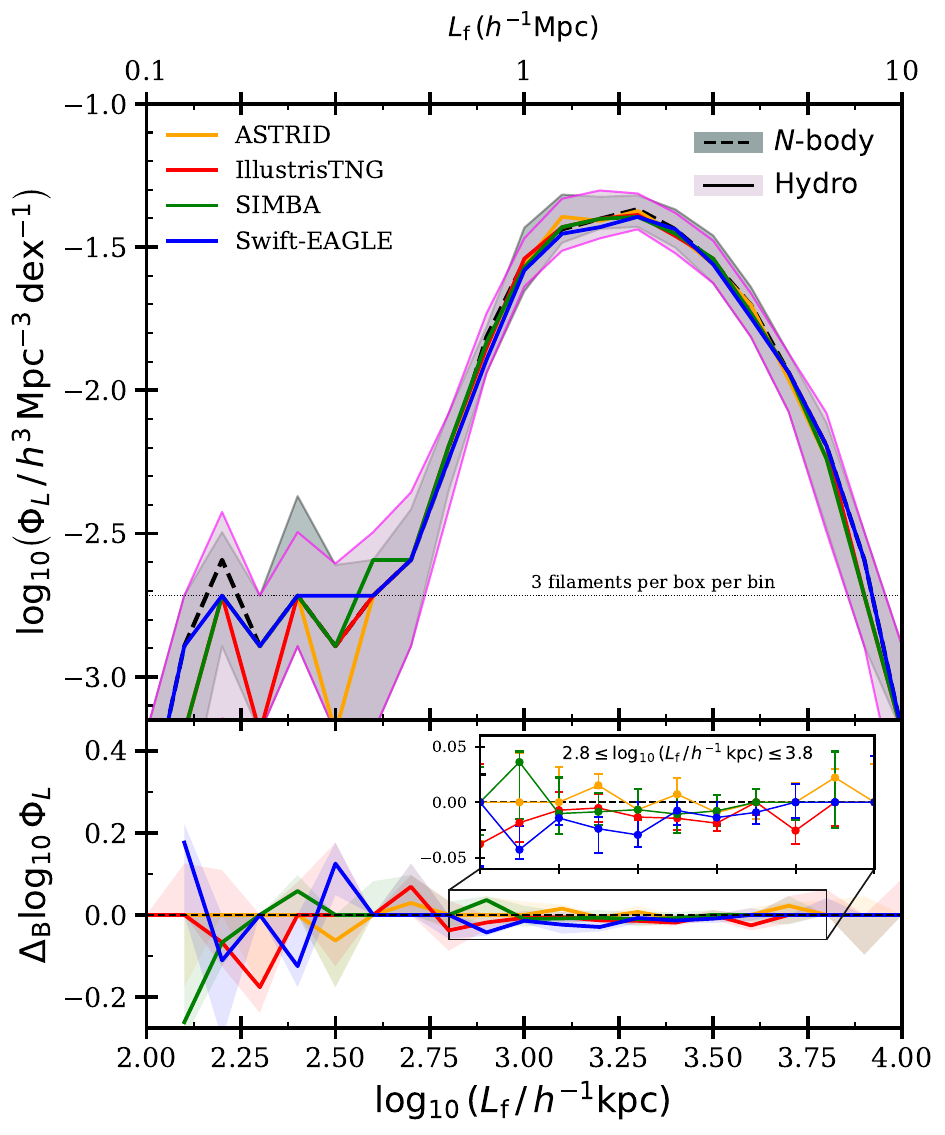}
\vspace*{-5mm}
\caption{Filament length functions measured from the DM density fields of the \nbody\ and hydrodynamic simulations across the CV set at $z=0$. \textit{Top:} Median filament length function, $\Phi_L$, for the \nbody\ simulation (dashed black line) and the hydrodynamic simulations for ASTRID, IllustrisTNG, SIMBA, and Swift-EAGLE (coloured solid lines, as labelled). Shaded regions show the 16$^{\rm th}$--84$^{\rm th}$ percentile range across the CV sets. The horizontal dotted line marks the abundance corresponding to three filaments per simulation volume in a 0.1\,dex length bin. \textit{Bottom:} Median paired hydrodynamic-minus-\nbody\ response, $\Delta_{\rm B}\log_{10}\Phi_L = \log_{10}(\Phi_{L,\rm Hydro\,DM}/\Phi_{L,N\!-\! \rm body\,DM})$, with coloured shaded regions showing the 68\% bootstrap confidence interval on the median. The inset enlarges the well-populated interval $2.8\leq\log_{10}(L_{\rm f}/h^{-1}{\rm kpc})\leq3.8$. No tested filament length bin remains significant after the paired Wilcoxon tests and Benjamini--Hochberg correction, although small suite-dependent differences are present in the total filament count.}
\label{fig:FLF_DMOvsHydro} 
\end{figure}

\section{Overview of cosmic web structure} \label{sec:filaments}

Figure~\ref{fig:filament_overview} overlays the cleaned DM filament network, defined in \S\ref{subsubsec:cps-filament_definition}, on the projected DM surface density map in the SIMBA CV\!\_0 hydrodynamic simulation. Star markers highlight the type-3 maxima, which are the density peaks used to associate halo and galaxy properties, while diamond markers denote type-4 bifurcation points.
Edges trace the merged maxima-anchored ridges across the periodic domain. The contraction of type-2 saddle points preserves the large-scale backbone visible in the raw \disperse\ output (see Appendix~\ref{app:filament_definition}). The result is a compact graph that follows the main DM structures and can be attached directly to halo and galaxy properties. This figure also serves as a visual check on the cleaning procedure. The retained network still follows the visually prominent ridges of the projected DM density field, but it is no longer dominated by small branches around individual critical points. This balance is important for the measurements below: the graph remains connected to the cosmic web morphology, while being simple enough to define lengths, counts, connectivity, multiplicity, and branching consistently across simulations.

The two panels highlight complementary aspects of this representation. The left panel emphasises the cleaned graph itself, with individual colours identifying different filaments. This view shows how the post-processing turns the pre-cleaning skeleton into a discrete graph of vertices and edges. The right panel shows the same network coloured by filament length, $L_{\rm f}$ (see \S\ref{subsubsec:flf_definition}). The recovered catalogue contains short connections concentrated around more complex regions of the network as well as filaments extending over several $h^{-1}\,{\rm Mpc}$. The wide range of filament lengths motivates the length function measurements used below rather than characterising the network only by its total number of connections. 

We use this same network definition for all subsequent comparisons. We first ask whether including baryonic physics measurably changes the DM-defined filament network by comparing matched \nbody\ and hydrodynamic simulations. We then compare the DM- and gas-derived skeletons within the same hydrodynamic simulations to quantify the dependence on the matter component used to trace the cosmic web. Finally, we combine these measurements on a common halo population to separate the baryonic and tracer contributions to changes in halo-centred topology.

\begin{figure*}
\centerline{\includegraphics[width = \textwidth]{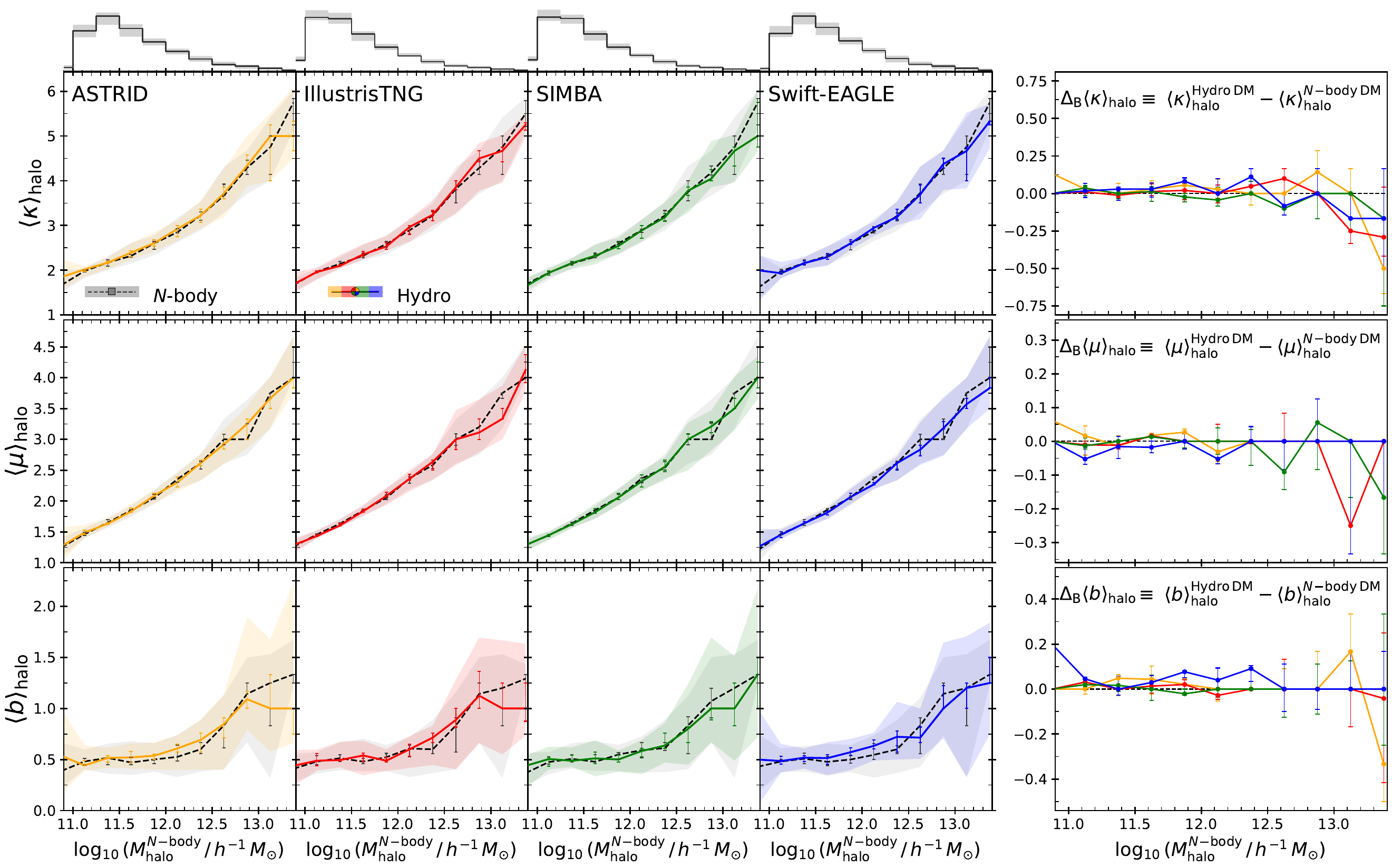}}
\vspace*{-3mm}
\caption{Halo--cosmic web topology as a function of halo mass at $z=0$ for matched \nbody--hydrodynamic halo pairs associated with the DM-derived filament networks. From top to bottom, the rows show the mean halo connectivity, $\langle\kappa\rangle_{\rm halo}$, multiplicity, $\langle\mu\rangle_{\rm halo}$, and branching contribution, $\langle b\rangle_{\rm halo}$, where $\kappa=\mu+b$. For each galaxy formation model (ASTRID, IllustrisTNG, SIMBA, and Swift-EAGLE; left to right), the dashed black and coloured solid lines show the median across CV realisations for the \nbody\ and hydrodynamic DM measurements for the same strict matched halo pairs. Shaded regions show the $16^{\rm th}$--$84^{\rm th}$ percentile variation across the CV set, and error bars show the 68\% bootstrap confidence interval on the median. Halo pairs are binned using the \nbody\ halo mass, $M_{\rm halo}^{N\!-\!\rm body}$, so that both measurements use identical mass bins. The top marginal distributions show the median probability density of the matched-halo mass distribution across the CV realisations, with the grey shaded regions indicating the corresponding $16^{\rm th}$--$84^{\rm th}$ percentile range. The right-hand panels show the paired hydrodynamic minus \nbody\ responses $\Delta_{\rm B}\langle\kappa\rangle_{\rm halo}$, $\Delta_{\rm B}\langle\mu\rangle_{\rm halo}$, and $\Delta_{\rm B}\langle b\rangle_{\rm halo}$. No tested mass bin remains significant after the paired Wilcoxon tests and Benjamini--Hochberg correction. The strong increase of halo topology with mass is preserved, while the matched DM network response to the inclusion of baryonic physics is comparatively small.}
\label{fig:DMOvsHydro-topology_Mhalo_dm-fils} 
\end{figure*}

\section{Impact of baryonic physics on DM filaments} \label{sec:dmo_vs_hydro}

Figure~\ref{fig:FLF_DMOvsHydro} shows $\Phi_{L}$ at $z=0$ for the maxima-anchored skeleton. The dashed black line shows the median filament length function across the \nbody\ CV set, and the coloured solid lines show the corresponding medians across CV realisations for each hydrodynamic galaxy formation model (ASTRID, IllustrisTNG, SIMBA, Swift-EAGLE). Shaded regions denote the $16^{\rm th}$--$84^{\rm th}$ percentile spread across the CV set (grey for \nbody, purple for all hydrodynamic CV sets combined). Extraction settings are identical for all runs.
Across the CV realisations, the median \nbody\ filament length function peaks near $\log_{10}(L_{\rm f}/h^{-1}\,{\rm kpc})\simeq3.3$, corresponding to $L_{\rm f}\sim2\,h^{-1}\,{\rm Mpc}$, and declines toward longer lengths.
This characteristic scale is specific to the adopted filament extraction and smoothing choices, rather than a universal physical filament length (see Appendix~\ref{app:numerical_robustness}).
The shortest-length portion of the distribution lies closest to the grid and smoothing scales of the extraction and also shows relatively large CV-to-CV scatter. The longest-length bins likewise become increasingly noisy as the number of filaments contributing to each individual realisation declines. We therefore place the greatest weight on the well-populated intermediate range when assessing small differences between the matched simulations. 

Across the four hydrodynamic suites, the DM filament length functions closely follow the \nbody\ distribution. All four hydrodynamic suites peak in the same length bin, and their median filament lengths range from $\sim$1.79 to 1.83\,$h^{-1}\,{\rm Mpc}$. No suite shows a broad, systematic displacement of the DM filament population toward either shorter or longer lengths. The lower panel of Figure~\ref{fig:FLF_DMOvsHydro} isolates the matched response through $\Delta_{\rm B} \log_{10}\Phi_{L}=\log_{10}\big(\Phi_{L,\,\rm Hydro\, DM}/\Phi_{L,N\!-\!\rm body\, DM}\big)$ by pairing the hydrodynamic and \nbody\ measurements within each CV realisation. Over the well populated range of $2.8\leq\log_{10}(L_{\rm f}/\,h^{-1}\,{\rm kpc})\leq 3.8$, where all 27 CV realisations contain filaments in every galaxy formation model suite, the maximum absolute median responses are only 0.022, 0.026, 0.036, and 0.043\,${\rm dex}$ for ASTRID, IllustrisTNG, SIMBA, and Swift-EAGLE, respectively. 
Within each suite, no individual length bin shows a significant paired difference after controlling the false discovery rate (FDR) at 5\% across the tested bins (\S\ref{subsubsec:binning_stats}).
Thus, at the adopted grid resolution, smoothing scale, persistence selection, and graph definition, we do not detect a statistically supported redistribution of the DM filament population as a function of filament length between the matched \nbody\ and hydrodynamic simulations.

A small but more systematic difference is present in the total number of recovered DM filaments. Relative to their matched \nbody\ simulations, the median hydrodynamic DM filament count changes by approximately $+0.6\%$, $-1.1\%$, $-1\%$, and $-3.6\%$ for ASTRID, IllustrisTNG, SIMBA, and Swift-EAGLE, respectively. The corresponding 95\% bootstrap confidence intervals on these median paired changes are $[0,+0.92]\%$, $[-1.48,-0.57]\%$, $[-1.27,-0.44]\%$, and $[-4.39,-3.23]\%$. After correcting the four suite-level paired tests, the count differences remain significant for IllustrisTNG, SIMBA, and Swift-EAGLE ($q_{\rm FDR}=1.2\times10^{-3}$, $4.3\times10^{-3}$, and $1.2\times10^{-7}$, respectively), but not for ASTRID ($q_{\rm FDR}=0.13$). 
The significant total-count differences are not inconsistent with the absence of FDR-surviving differences in individual filament length bins. The total count comparison combines filaments across lengths into one paired measurement per CV realisation. The length function comparison tests the paired response separately in each length bin. We therefore detect a small decrease in overall DM filament abundance in IllustrisTNG, SIMBA, and Swift-EAGLE, although the bin-wise tests do not identify a particular length range driving that decrease.

Figure~\ref{fig:DMOvsHydro-topology_Mhalo_dm-fils} extends the matched \nbody--hydrodynamic comparison to the halo-centred topology of the DM filament network. For each simulation suite, we show the mean halo connectivity, multiplicity, and branching contribution (defined in \S\ref{subsubsec:kappa_mu_branch}) as a function of halo mass. Each relation uses the strict common-halo sample described in \S\ref{subsubsec:matched_halo_connectivity}, where matched \nbody\ and hydrodynamic haloes are binned using the corresponding $M_{\rm halo}^{N\!-\!\mathrm{body}}$. The resulting topology relations show a strong dependence on halo mass. Mean connectivity increases from approximately \(\langle\kappa\rangle_{\rm halo}\sim2\) around \(M_{\rm halo}\sim10^{11}\,h^{-1}\,\Msun\) to $\sim$5--6 for the most massive haloes in the matched sample. Multiplicity rises in parallel, indicating that more massive halo-associated maxima have a larger number of distinct filament arms incident directly upon them. The branching contribution increases more gradually and becomes more important toward the high-mass end. The mass dependence of \(\kappa\) therefore reflects both an increase in the number of local filament arms and an increasing contribution from downstream branching.

\begin{figure*}
\centerline{\includegraphics[width = 1.0\textwidth, trim={0cm 1cm 0cm 1.2cm}, clip]{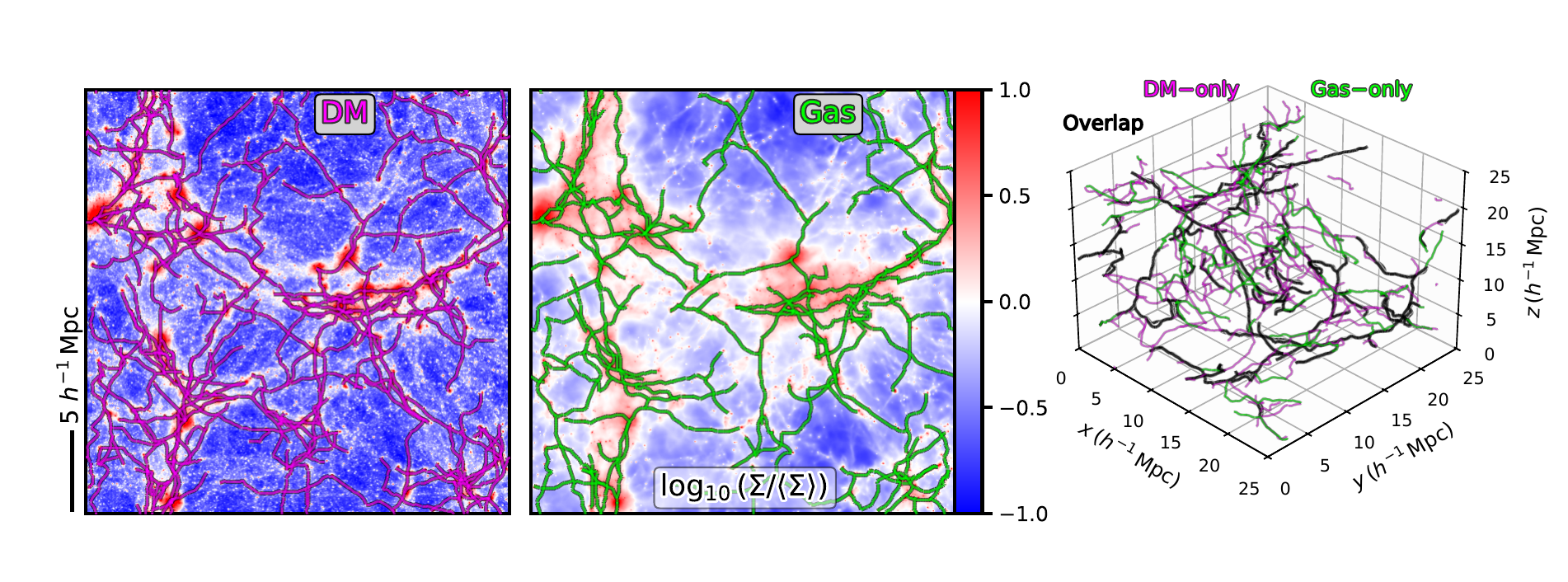}}
\vspace*{-2.5mm}
\caption{Comparison of the cosmic web structure as traced by DM and gas in the same $(25\,h^{-1}\,\mathrm{Mpc})^{3}$ simulated volume at $z=0$. The left and middle panels show mean-normalised surface density maps, $\Sigma/\langle \Sigma\rangle$, where $\Sigma$ is the projected mass surface density computed from the particle distribution and the normalisation $\langle\Sigma\rangle$ is the mean of the corresponding map, computed separately for the DM and gas panels. Both maps share the same colourbar representing $\log_{10}\!\left(\Sigma/\langle \Sigma\rangle\right)$ for direct comparison. \textcolor{violet!70!black}{Purple} and \textcolor{green!70!black}{green} lines overlay the filament skeleton extracted from the DM and gas components, respectively. \textit{Right:} 3D visualisation and geometrical comparison of the DM and gas filament cosmic web skeletons. Filaments for which at least 50\% of their sampled length lies within $R_{\rm match}=2\Delta x\simeq195\,h^{-1}\,{\rm kpc}$ of the opposite tracer skeleton are shown in black. For the simulated volume, $\sim$44\% of the DM filaments and 61\% of the gas filaments satisfy the fiducial overlap criterion.
The gas skeleton is visibly sparser than the DM skeleton; some filamentary features align closely between tracers, while other regions show DM filaments without an obvious gas counterpart under the same extraction settings.}
\label{fig:DMvsGas_maps_overlap}
\end{figure*}

The marginal histograms shown above the topology panels show the mass distributions for each galaxy formation model and indicate how well sampled the relations are as a function of halo mass. The matched samples are largest over the intermediate halo mass range and decline rapidly toward the most massive systems. Correspondingly, the CV-to-CV spread and the bootstrap uncertainty increase toward the high-mass end. We retain these bins in the figure to show the behaviour of the full matched sample, but quantitative tests are performed only where the halo count and CV-realisation requirements defined in \S\ref{subsubsec:binning_stats} are satisfied.

Despite the strong mass dependence of the absolute topology relations, the matched \nbody\ and hydrodynamic DM distributions remain closely aligned. The right-hand panels isolate the baryonic response through the paired differences $\Delta_{B}\langle T\rangle_{\rm halo} =\langle T\rangle_{\rm halo}^{\rm Hydro\,DM} -\langle T\rangle_{\rm halo}^{N\!-\! \rm body\,DM}$, for $T\in\{\kappa,\mu,b\}$. Across the well-populated mass range, the median responses remain small relative to the much larger underlying variation of each topology statistic with halo mass. The largest excursions occur primarily toward the sparsely populated high-mass end, where the number of matched haloes per CV is small and the bootstrap uncertainties correspondingly increase. No tested halo mass bin in any of the four hydrodynamic suites remains significant at $q_{\rm FDR}<0.05$ for connectivity, multiplicity, or branching. We therefore do not detect a statistically significant mass resolved change in the DM-defined halo topology between the matched \nbody\ and hydrodynamic simulations at the numerical and topological scales probed here.

These halo topology results are consistent with the filament length comparison in Figure~\ref{fig:FLF_DMOvsHydro}. The matched hydrodynamic and \nbody\ DM networks show no FDR-surviving mass resolved topology difference and no FDR-surviving filament length-bin difference, although small suite-dependent shifts remain in the total number of recovered filaments. At the adopted resolution, smoothing, persistence selection, and graph definition, the dominant signal in the halo-centred measurements is therefore the strong dependence of \(\kappa\), \(\mu\), and \(b\) on halo mass, while the matched \nbody\--hydrodynamic differences are comparatively small. We next hold the hydrodynamic simulation fixed and change the matter component used to trace the network, comparing skeletons extracted from the DM and gas density fields.

\begin{figure*}
\includegraphics[width = \textwidth]{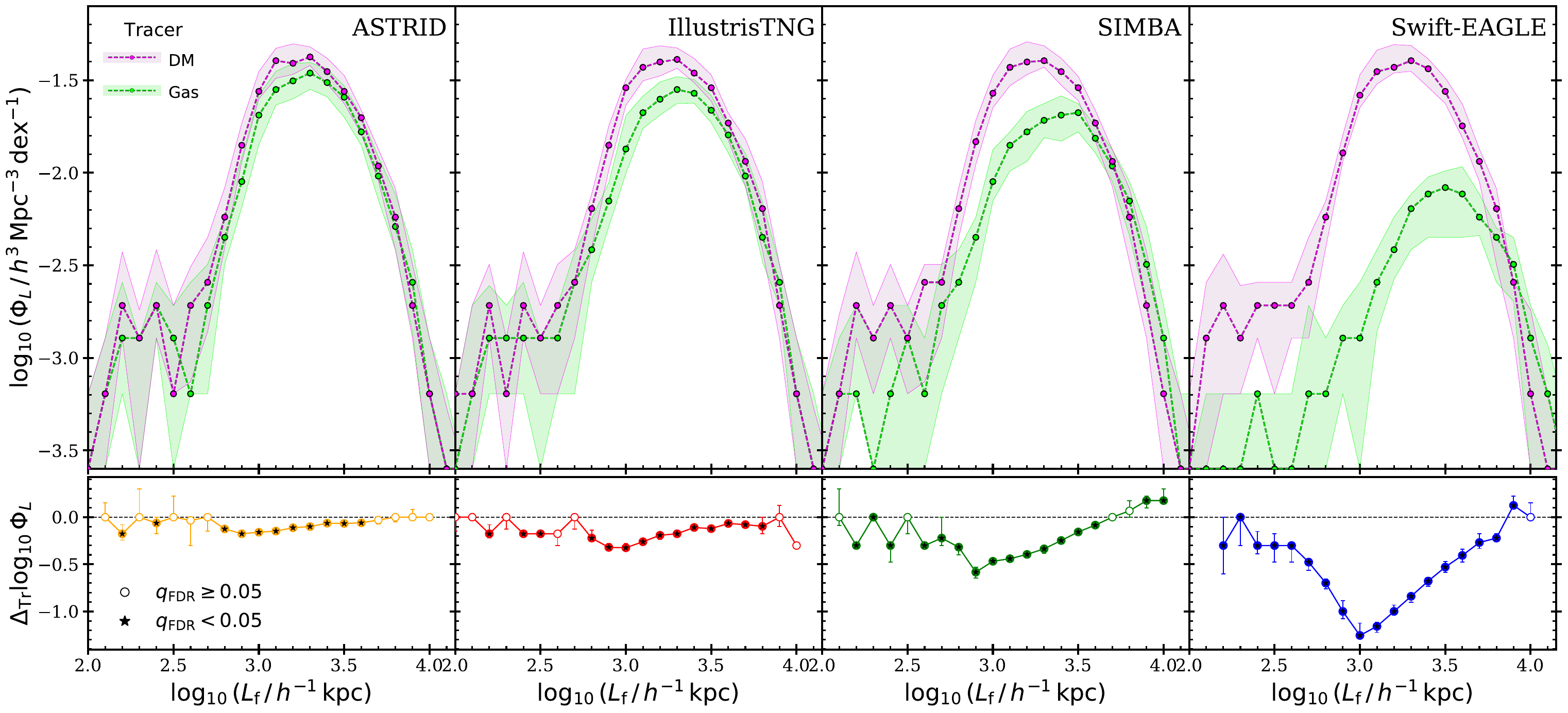}
\vspace*{-3mm}
\caption{Filament length functions measured from the hydrodynamic DM and gas density fields across the CV set at $z=0$. Columns show ASTRID, IllustrisTNG, SIMBA, and Swift-EAGLE. \textit{Top:} Median filament length function, $\Phi_L$, for the DM-derived (\textcolor{violet!70!black}{purple}) and gas-derived (\textcolor{green!70!black}{green}) cleaned filament networks; shaded regions show the $16^{\rm th}$--$84^{\rm th}$ percentile realisation-to-realisation variation. \textit{Bottom:} Median paired tracer response, $\Delta_{\rm Tr}\log_{10}\Phi_L=\log_{10}(\Phi_{L,\rm gas}/\Phi_{L,\rm DM})$, evaluated within each CV realisation before the ensemble median is taken. Error bars show the 68\% bootstrap confidence interval on the median paired response. Filled points marked by stars denote statistically significant differences ($q_{\rm FDR}<0.05$) between DM and gas. The gas-derived network is less abundant over much of the short- and intermediate-length range, with the magnitude and detailed scale dependence of the tracer response varying among the four galaxy formation models.}
\label{fig:FLF_DMvsGas}
\end{figure*}

\section{Gas as a tracer of the cosmic web} \label{sec:gastracers}

Figure~\ref{fig:DMvsGas_maps_overlap} compares the cosmic web filament network traced by the DM and gas density fields in the same $(25\,h^{-1}\,{\rm Mpc})^{3}$ volume of the fiducial SIMBA CV\_0 hydrodynamic simulation. The left and middle panels show the mean-normalised projected surface density fields, $\log_{10}(\Sigma/\langle\Sigma\rangle)$, for DM and gas, respectively. $\Sigma$ is the line-of-sight projected mass surface density and $\langle\Sigma\rangle$ is the mean of the corresponding projected map (computed separately for each tracer). Both maps share a common colour scale, enabling a direct comparison of the relative density contrast in the two components. Overlaid lines show the filament skeleton extracted from the corresponding full three-dimensional mean-normalised density fields (purple for DM and green for gas), using identical \disperse\ settings.

The projected fields share the same large-scale structures, but their small-scale appearance differs. The DM projection contains sharper compact peaks and narrow high-contrast features, whereas the gas distribution appears smoother on comparable scales. The corresponding gas skeleton is visibly sparser, with the largest differences occurring in regions where the DM network contains multiple secondary filaments or branches. At the same time, many of the most prominent large-scale ridges are recovered by both tracers. 

To quantify the spatial correspondence shown in the right-hand panel, we subdivide each filament segment into intervals no longer than $0.5\Delta x$. For each filament, we measure the fraction of its sample points that lie within $R_{\rm match}=2\Delta x\simeq 195\,h^{-1}\,{\rm kpc}$ of a sample point on the other skeleton, accounting for the periodic boundaries. We classify a filament as overlapping when at least half of its samples satisfy this criterion. The classification is applied independently to the DM and gas filament populations, so different portions of a single filament can lie close to several paths in the other network.
We use this diagnostic only to characterise the spatial correspondence of the two extracted networks. For the SIMBA CV\!\_0 realisation shown in Figure~\ref{fig:DMvsGas_maps_overlap}, the cleaned DM and gas networks contain 456 and 225 filaments, respectively. Of these, $\sim$44\% of the DM filaments and 61\% of the gas filaments satisfy this geometrical-overlap criterion. Thus, although the gas network contains roughly half as many filaments as the DM network in this realisation, a larger fraction of the gas filament population lies close to structure also recovered from the DM field. Conversely, the denser DM network contains a substantial additional filament population without an extended gas counterpart under this criterion. The remaining 255 DM filaments and 87 gas filaments fall below the threshold, showing that both networks contain paths with limited correspondence in the other tracer.

The qualitative asymmetry is insensitive to making the overlap criterion more restrictive. 
The gas overlap fraction remains higher as the criterion is tightened. Raising the required fraction of nearby samples from 50 to 80\% reduces the fraction of qualifying DM filaments from 44 to 31\% and the fraction of qualifying gas filaments from 61 to 42\%. At an intermediate threshold of 60\%, the qualifying filaments account for 32\% of the total DM path length and 45\% of the total gas path length.

Figure~\ref{fig:FLF_DMvsGas} extends the comparison across the CV set at $z=0$ for filaments extracted from the DM and gas density fields of the ASTRID, IllustrisTNG, SIMBA, and Swift-EAGLE hydrodynamic simulations. The upper panels show the median $\Phi_L$ across the CV set, with shaded regions spanning the $16^{\rm th}$--$84^{\rm th}$ percentile realisation-to-realisation variation. The lower panels show the paired tracer response,
\begin{equation*}
\Delta_{\rm Tr}\log_{10}\Phi_L = \log_{10}\left(\frac{\Phi_{L,\rm gas}}{\Phi_{L,\rm DM}}\right),
\end{equation*}
with DM and gas paired within each CV realisation before the ensemble median is evaluated. Error bars show the 68\% bootstrap confidence interval on the median paired response. The response is negative where the gas-derived network contains fewer filaments at a given length and positive where the gas filament abundance exceeds the DM value. Open points denote bins with $q_{\rm FDR}\geq0.05$, while filled points marked by stars denote $q_{\rm FDR}<0.05$.

\begin{figure*}
\includegraphics[width = \textwidth]{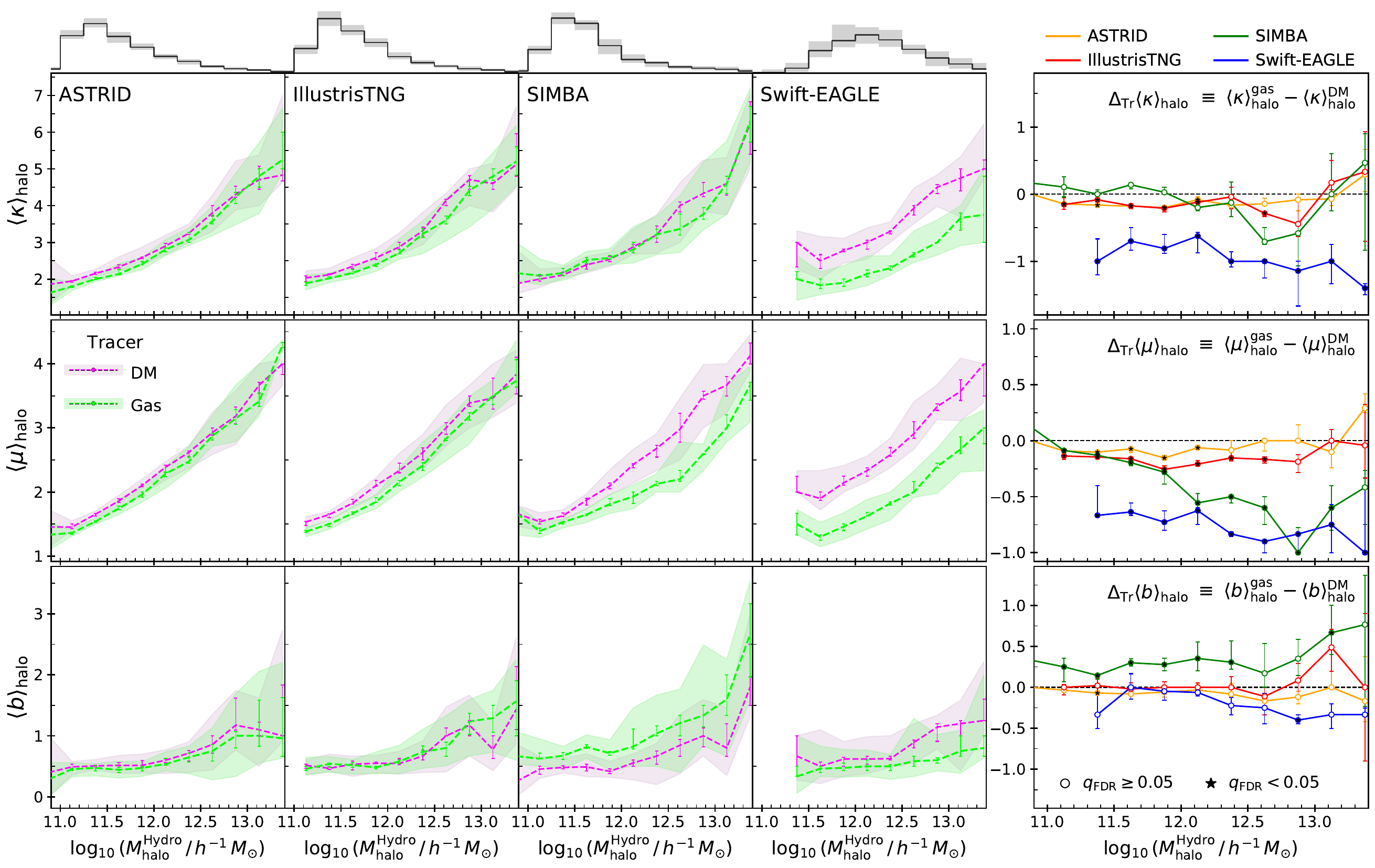}
\vspace*{-3mm}
\caption{Halo-centred topology of the hydrodynamic DM- and gas-derived cosmic web filament networks at $z=0$ for the strict same-halo sample. The four left columns show ASTRID, IllustrisTNG, SIMBA, and Swift-EAGLE, respectively. From top to bottom, the rows show the mean halo connectivity $\langle\kappa\rangle_{\rm halo}$, multiplicity $\langle\mu\rangle_{\rm halo}$, and branching contribution $\langle b\rangle_{\rm halo}$ as functions of halo mass $M_{\rm halo}^{\rm Hydro}$. \textcolor{violet!70!black}{Purple} and \textcolor{green!70!black}{green} lines show the median across CV realisations for the DM- and gas-derived networks, respectively. Shaded regions show the $16^{\rm th}$--$84^{\rm th}$ percentile variation across the CV set, and error bars show the 68\% bootstrap confidence intervals on the median. The upper marginal panels show the corresponding mass distribution of the strict same-halo sample. The right-hand panels show the paired gas-minus-DM response, $\Delta_{\rm Tr}\langle T\rangle_{\rm halo} \equiv\langle T\rangle_{\rm halo}^{\rm gas} -\langle T\rangle_{\rm halo}^{\rm DM}$, for $T\in\{\kappa,\mu,b\}$. Filled points marked by black stars denote statistical significance in the response ($q_{\rm FDR}<0.05$) within each suite and topology statistic. The gas-derived network has lower connectivity and multiplicity in several suites, while in SIMBA the decrease in multiplicity is partly compensated by enhanced branching.} 
\label{fig:DMvsGas_topology_matched}
\end{figure*}

The DM-derived filament length functions are broadly similar across the four hydrodynamic suites, whereas the gas-derived $\Phi_{L}$ distributions show substantially larger differences in both normalisation and shape. 
The DM- and gas-derived filament length functions peak at similar scales in ASTRID and IllustrisTNG, whereas the gas-derived peaks shift towards larger $L_{\rm f}$ in SIMBA and Swift-EAGLE. Around the DM peak and across much of the short-to-intermediate length range, the gas filament abundance is lower than the DM abundance in all four suites, producing a negative $\Delta_{\rm Tr}\log_{10}\Phi_L$.
For SIMBA and Swift-EAGLE, the median response approaches zero and becomes mildly positive at $\log_{10}(L_{\rm f}/h^{-1}\,{\rm kpc})\sim 4$, although these longest-length bins contain relatively few filaments per realisation. The tracer difference is therefore not well described by a single length-independent reduction in the number of filaments. The relative abundance changes with $L_{\rm f}$, indicating a change in the shape of the recovered filament length distribution as well as in its overall normalisation. For SIMBA, the additional numerical tests in Appendix~\ref{app:numerical_robustness} show that the detailed absolute filament length function depends on the physical smoothing scale, while the paired gas--DM response is closely reproduced across the $128^3$, $256^3$, and $512^3$ grid resolutions with matched physical smoothing. The characteristic negative response near $L_{\rm f}\sim1\,h^{-1}\,\mathrm{Mpc}$ remains within one $0.1$-dex filament length bin across these configurations.

The change in the overall filament population is substantial and strongly model dependent. Relative to the DM skeleton, the median number of gas-derived filaments per CV realisation is lower by approximately 20\% in ASTRID, 32\% in IllustrisTNG, 47\% in SIMBA, and 80\% in Swift-EAGLE. At the same time, the median filament length increases from $1.79$ to $1.91\,h^{-1}\,{\rm Mpc}$ in ASTRID, $1.8$ to $2\,h^{-1}\,{\rm Mpc}$ in IllustrisTNG, $1.8$ to $2.34\,h^{-1}\,{\rm Mpc}$ in SIMBA, and $1.83$ to $3.02\,h^{-1}\,{\rm Mpc}$ in Swift-EAGLE. The corresponding median paired shifts in $\log_{10}L_{\rm f}$ are $+0.027$, $+0.044$, $+0.106$, and $+0.219$ dex, respectively. Both the filament-count and median-length differences remain significant after correction across the four simulation suites. The bin-by-bin paired tests show that the tracer dependence extends across a broad range of filament lengths. After FDR correction, significant gas--DM differences occur in 11 of 22 tested bins for ASTRID, 14 of 22 for IllustrisTNG, 17 of 23 for SIMBA, and 21 of 23 for Swift-EAGLE. The most coherent significant intervals span  approximately $2.8\lesssim\log_{10}(L_{\rm f}/h^{-1}\,{\rm kpc})\lesssim3.6$ for ASTRID, $2.8\lesssim\log_{10}(L_{\rm f}/h^{-1}\,{\rm kpc})\lesssim3.8$ for IllustrisTNG, and $2.6\lesssim\log_{10}(L_{\rm f}/h^{-1}\,{\rm kpc})\lesssim3.6$ for SIMBA, while Swift-EAGLE shows an FDR-surviving tracer difference across nearly the entire populated length range. 

Together, Figures~\ref{fig:DMvsGas_maps_overlap} and~\ref{fig:FLF_DMvsGas} show that the matter component used to trace the cosmic web has a substantially larger effect on the recovered filament population than the \nbody--hydrodynamic DM difference measured in \S\ref{sec:dmo_vs_hydro}. 
The SIMBA example in Figure~\ref{fig:DMvsGas_maps_overlap} shows that many prominent filaments are recovered in both tracers. Across all four suites, the gas-derived networks contain fewer filaments and have larger median filament lengths than the corresponding DM-derived networks, with the largest differences in Swift-EAGLE.
Because the DM and gas fields are separately mean normalised before extraction and are processed using the same dimensionless additive persistence threshold selection, these differences are not produced simply by their different absolute mean density amplitudes. Appendix~\ref{app:persistence_normalisation} shows explicitly why this is not true if a common native-field persistence threshold is used.

\begin{figure*}
\includegraphics[width = \textwidth]{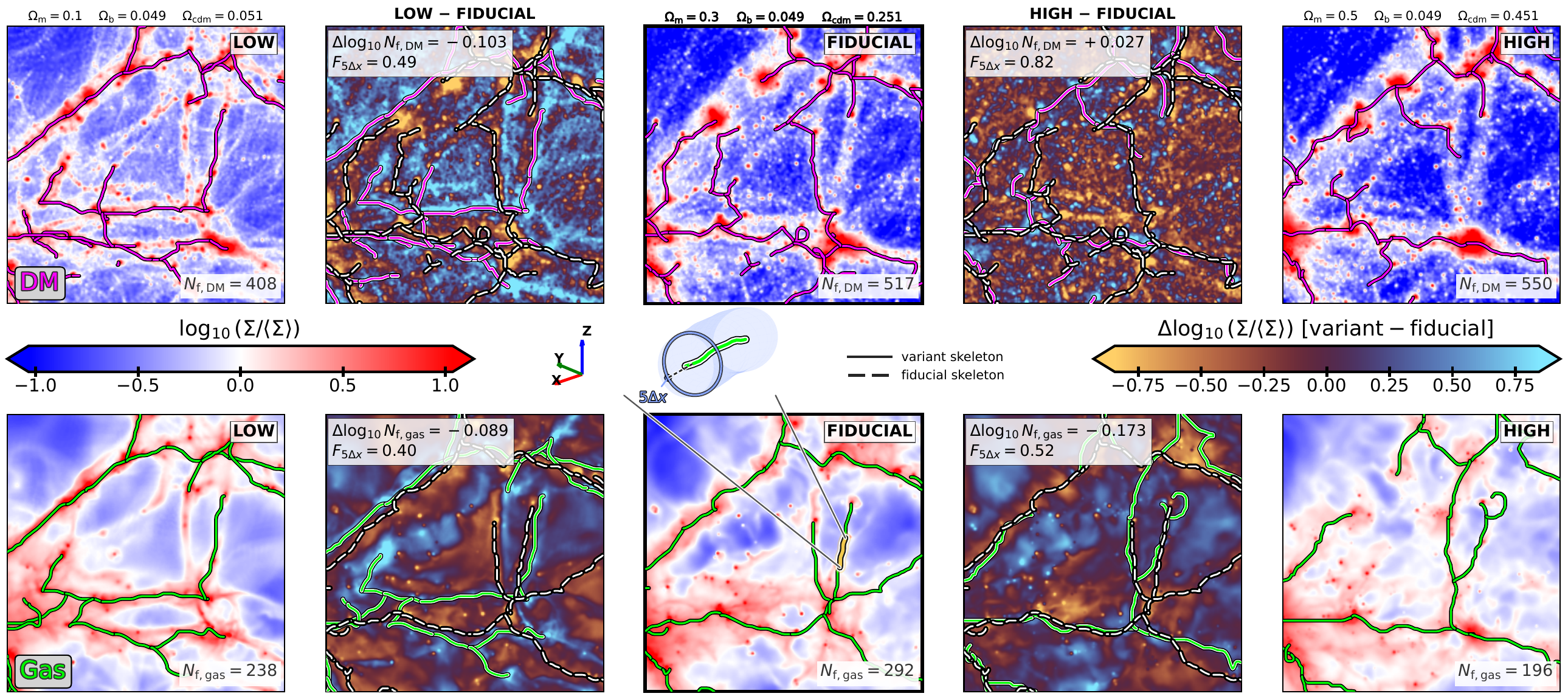}
\vspace*{-5mm}
\caption{Morphological response of the SIMBA filament network to variations in $\Omega_{\rm m}$ at fixed normalised persistence threshold $c_{\rm per}=10$. The upper and lower rows show skeletons extracted from the hydrodynamic DM and gas density fields, respectively, within a $10\times10\times5\,(h^{-1}\,{\rm Mpc})^{3}$ region. The left, centre, and right panels show the low-$\Omega_{\rm m}$, fiducial, and high-$\Omega_{\rm m}$ simulations, while the intervening panels show the change in the projected logarithmic density contrast relative to the fiducial model and overlay the varied skeleton (coloured solid lines) with the fiducial skeleton (white dashed lines). Annotations give the change in the total filament abundance, $\Delta\log_{10}N_{\rm f,\,DM}$ in the upper row and $\Delta\log_{10}N_{\rm f,\,gas}$ in the lower row, together with the directional pointwise skeleton-overlap fraction $F_{5\Delta x}$, defined as the fraction of the fiducial skeleton lying within $5\Delta x\simeq0.49\,h^{-1}\mathrm{Mpc}$ of the varied skeleton. Mean normalisation removes the direct field amplitude rescaling of persistence, but the recovered skeleton geometry can still change with cosmology and respond differently for the DM- and gas-derived networks.}
\label{fig:1P_morphology_OmegaM}
\end{figure*}

We next ask whether the tracer dependence seen in the global filament population is also present in the local network topology around haloes. To prevent changes in halo selection from entering the comparison, we use the strict same-halo sample described in \S\ref{subsubsec:matched_halo_connectivity}, so that the DM- and gas-derived topology measurements in a given mass bin are evaluated for exactly the same halo population.

Figure~\ref{fig:DMvsGas_topology_matched} shows the resulting halo-centred topology as a function of halo mass. 
At fixed halo mass, the lines show the median across CV realisations, the shaded regions show the 16$^{\rm th}$--84$^{\rm th}$ percentiles, and the error bars show the 68\% bootstrap confidence intervals on the median.
Across all four suites, connectivity, multiplicity, and branching generally increase with halo mass for both tracer choices, preserving the broad mass dependence already seen in the DM networks. The DM-derived relations are comparatively similar among the four simulation suites, whereas the gas-derived relations show larger suite-to-suite differences. The offsets between the two tracers are also strongly dependent on which topology component is considered. Throughout the following comparison, significance refers to $q_{\rm FDR}<0.05$ as defined in \S\ref{subsubsec:binning_stats}.
For ASTRID and IllustrisTNG, the gas-derived network generally has lower connectivity and multiplicity than the DM-derived network over the low- and intermediate-mass ranges. ASTRID shows significant tracer differences in 6 of 11 tested mass bins for both $\kappa$ and $\mu$, but in only one branching bin. IllustrisTNG shows significant differences in 6 of 10 connectivity bins and 7 of 10 multiplicity bins, while no branching bin is significant. The tracer response in these two suites is therefore associated primarily with a reduction in the number of distinct filamentary arms reaching or connecting with a halo, rather than with a large change in the downstream branching along those arms.

SIMBA exhibits a qualitatively different decomposition. Although no connectivity bin remains significant, multiplicity differs significantly in 9 of 11 tested bins and branching in 7 of 11. The gas-derived network has lower multiplicity but larger branching across much of the well sampled mass range. Because $\kappa=\mu+b$ for each halo, these two tracer responses have opposite signs and partially cancel in the net connectivity. The comparatively small change in $\kappa$ in SIMBA therefore does not imply that the local filament topology is unchanged. Instead, it provides an example in which connectivity alone is hiding a redistribution between the number of arms incident directly on the halo-associated maximum and the amount of subsequent branching carried by those arms. 

Swift-EAGLE shows the largest tracer difference among the four models. Its gas-derived connectivity and multiplicity are systematically lower than their DM-derived counterparts, and all 9 tested mass bins remain significant for both quantities, whereas only one branching bin remains significant. This is different from SIMBA: the dominant Swift-EAGLE response is a reduction in both the direct arm multiplicity and the resulting peak-to-peak connectivity rather than a strong compensating increase in branching. 
Pooling the strict same-halo sample across the 27 CV realisations, the fraction with fewer arms at the gas-associated maximum than at the DM-associated maximum ($\mu_{\rm gas}<\mu_{\rm DM}$) is 17\% in ASTRID, 24\% in IllustrisTNG, 33\% in SIMBA, and 56\% in Swift-EAGLE.
Swift-EAGLE is also the suite with the largest reduction in the number of gas-derived filaments in Figure~\ref{fig:FLF_DMvsGas}. The global filament-population and halo topology measurements therefore identify the same suite as having the largest DM--gas difference, although the two statistics probe different aspects of the cosmic web network.

At the highest masses the relations become increasingly poorly constrained as the number of matched haloes and the contributing CV realisations decline. Individual excursions in these high-mass bins should therefore not be interpreted independently of their large CV and bootstrap uncertainties. The particularly large Swift-EAGLE offset also motivates testing whether the strict same-halo requirement could preferentially select an unusual subset of the halo population. We test this by repeating the analysis using the DM- and gas-associated halo samples independently in Appendix~\ref{app:halo_topology_robustness}. Although this changes some response amplitudes, the matched and independent-population measurements generally remain close to the one-to-one relation, including the large negative Swift-EAGLE connectivity and multiplicity responses and the compensating multiplicity--branching behaviour in SIMBA. As an additional check, Appendix~\ref{app:topology_mass_coordinate} repeats the strict matched-halo topology comparison as a function of central stellar mass rather than halo mass. The principal tracer-dependent behaviours persist, demonstrating that suite-to-suite differences seen at fixed halo mass cannot be explained solely by differences in the stellar-to-halo mass relation.

Finally, we compare the baryonic and tracer contributions directly using the exact three-way halo sample defined in \S\ref{subsubsec:matched_halo_connectivity}. The full decomposition is shown in Appendix~\ref{app:appendix_threeway}. Across all four suites, the baryonic contribution to the halo topology remains small, with no tested baryonic-response mass bin remaining significant, whereas the tracer contribution is generally larger and significant over substantial parts of the sampled mass range. Consequently, the total change from the \nbody\ DM to the hydrodynamic gas network follows the tracer contribution much more closely than the baryonic modification of the DM network. The detailed form remains model dependent: in particular, the lower gas-derived multiplicity in SIMBA is partly offset by enhanced downstream branching.

\begin{figure*}
\includegraphics[width = \textwidth]{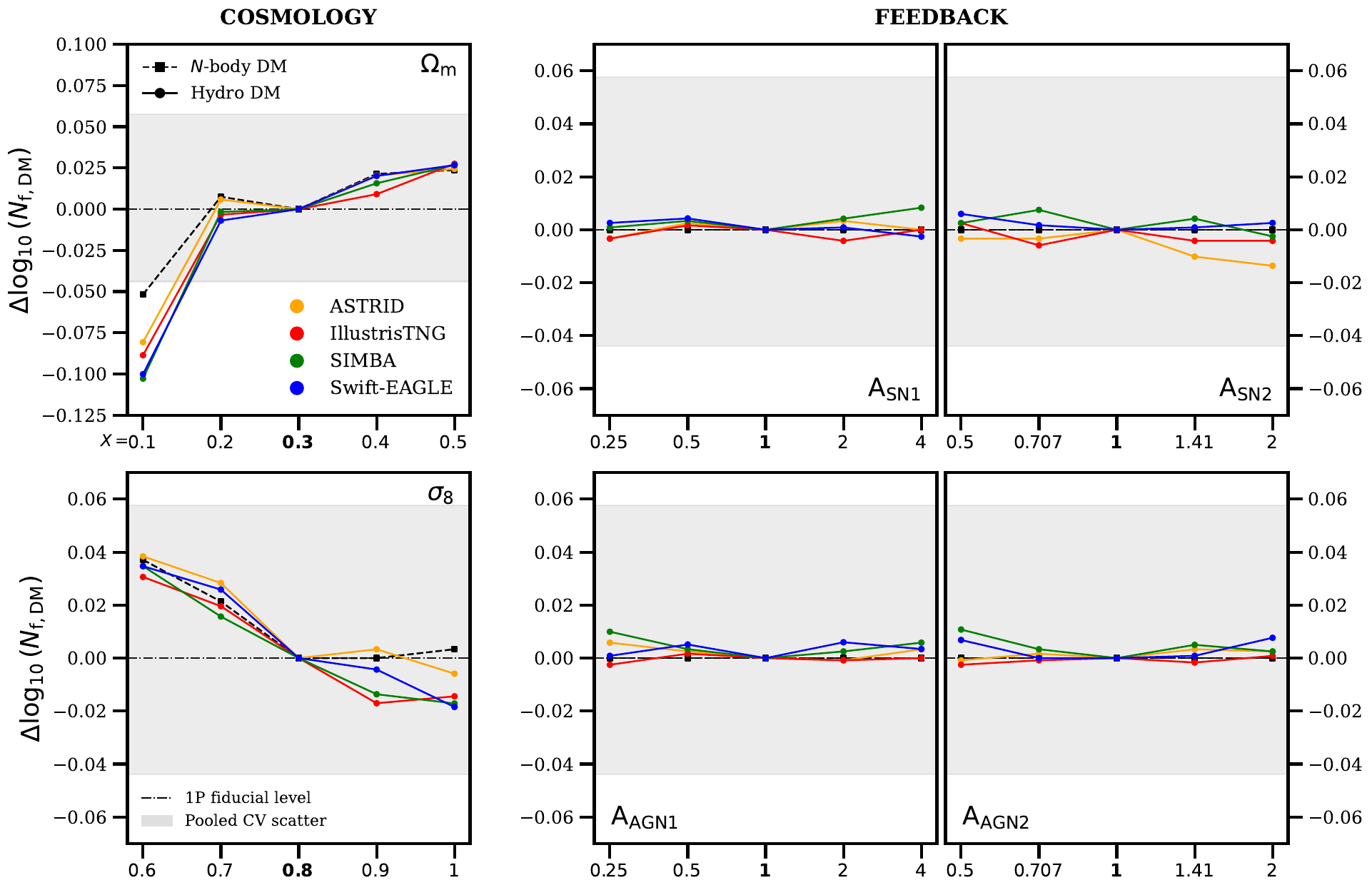}
\vspace*{-7mm}
\caption{Response of the DM filament abundance to variations of the six CAMELS 1P parameters. Each panel shows $\Delta\log_{10}N_{\rm f,\,{\rm DM}}$, measured relative to the corresponding fiducial 1P simulation, for ASTRID, IllustrisTNG, SIMBA, and Swift-EAGLE. The first two panels vary the cosmological parameters $\Omega_{\rm m}$ and $\sigma_8$, while the remaining panels vary the stellar and AGN feedback parameters $A_{\rm SN1}$, $A_{\rm AGN1}$, $A_{\rm SN2}$, and $A_{\rm AGN2}$. For the cosmological parameters, the common \nbody\ DM response is also shown for comparison; the feedback parameters have no corresponding \nbody\ variation. The bold central tick marks the fiducial parameter value. 
The grey shaded region spans the $16^{\rm th}$--$84^{\rm th}$ percentiles range of the pooled CV offsets, obtained by subtracting each suite's median $\log_{10}N_{\rm f,\,DM}$ from its individual CV measurements, illustrating the impact of cosmic variance at fiducial parameters.
Across the four hydrodynamic suites, DM filament counts generally rise with $\Omega_{\rm m}$ and fall with $\sigma_{8}$. Over the sampled ranges, both cosmological parameters produce larger changes in the filament abundance than the four feedback parameters.
}
\label{fig:1P_DM_Nf}
\end{figure*}

\section{Dependence on cosmological and astrophysical parameters} \label{sec:1P_variations}

We next examine how the recovered filament network responds to variations in the cosmological and astrophysical parameters of the CAMELS 1P simulations. For each 1P variation, one parameter is varied while the remaining parameters are held fixed at their fiducial values. We consider the two cosmological parameters, $\Omega_{\rm m}$ and $\sigma_8$, together with the four feedback parameters $A_{\rm SN1}$, $A_{\rm AGN1}$, $A_{\rm SN2}$, and $A_{\rm AGN2}$. All skeleton networks are extracted from the same mean-normalised density field definition and with the fiducial persistence threshold $c_{\rm per}=10$. The response to each parameter can therefore be measured directly relative to the corresponding fiducial 1P simulation so that the quantities below describe changes within a given simulation suite and tracer rather than differences in their absolute network normalisations.

Figure~\ref{fig:1P_morphology_OmegaM} illustrates the resulting morphological response for the SIMBA $\Omega_{\rm m}$ 1P variation. The upper and lower rows show the hydrodynamic DM- and gas-derived cosmic web networks, respectively, while the columns from left to right show the low-, fiducial-, and high-$\Omega_{\rm m}$ simulations within the same $10\times10\times5\,(h^{-1}\,{\rm Mpc})^{3}$ slab. The intervening panels show the corresponding changes in the projected normalised density field and overlay the varied and fiducial filament skeletons (solid and dashed lines, respectively).
Increasing $\Omega_{\rm m}$ produces a clear change in the mean-normalised DM density field, with greater contrast between overdense and underdense regions and corresponding changes in the recovered filament geometry. The gas field responds differently: although it traces the same underlying large-scale structure, its normalised morphology and filament network do not simply mirror the DM response. This difference is consistent with the stronger dependence of the gas distribution on galaxy formation physics \citep{Gebhardt2024}.

We show the DM- and gas-derived networks separately in order to distinguish changes in the underlying density field from changes associated with the matter component used to trace the network. We quantify the geometrical correspondence using $F_{5\Delta x}$, the fraction of sampled points on the fiducial skeleton that lie within $5\Delta x\sim 0.5\,h^{-1}\,{\rm Mpc}$ of the varied skeleton. This directional pointwise-overlap diagnostic provides a physical scale for the change in network geometry and is not a one-to-one filament match.
Figure~\ref{fig:DMvsGas_maps_overlap} classifies each filament using the fraction of its samples within $2\Delta x$ of the other tracer's skeleton, with a threshold of 50\%. In Figure~\ref{fig:1P_morphology_OmegaM}, $F_{5\Delta x}$ gives the fraction of all sampled points on the fiducial skeleton that lie within $5\Delta x$ of the skeleton in the varied run.

For the DM-derived network, the low-$\Omega_{\rm m}$ SIMBA model has a reduced filament abundance by $\Delta\log_{10}N_{\rm f,\,DM}=-0.103$, relative to the fiducial model, with $F_{5\Delta x}=0.49$. At high $\Omega_{\rm m}$, the abundance increases to $\Delta\log_{10}N_{\rm f,\,DM}=+0.027$ and $F_{5\Delta x}=0.82$. The gas network responds differently. The low-$\Omega_{\rm m}$ model has $\Delta\log_{10}N_{\rm f,\,gas}=-0.089$ and $F_{5\Delta x}=0.40$, whereas the high-$\Omega_{\rm m}$ model has substantially fewer recovered filaments, $\Delta\log_{10}N_{\rm f,\,gas}=-0.173$, with $F_{5\Delta x}=0.52$. The overlap fractions $F_{5\Delta x}$ are qualitatively consistent with the visual mismatch of filaments resulting from non-linear evolution in simulations with varying $\Omega_{\rm m}$. Overall, Figure~\ref{fig:1P_morphology_OmegaM} shows that mean-normalised density grids remove the direct rescaling of the persistence threshold without making the recovered skeleton geometrically invariant to changes in cosmology, where the quantitative response to cosmology is also tracer dependent: changes in the DM and gas networks do not necessarily occur with the same magnitude or even the same trend in filament abundance.

\begin{figure*}
\includegraphics[width = \textwidth]{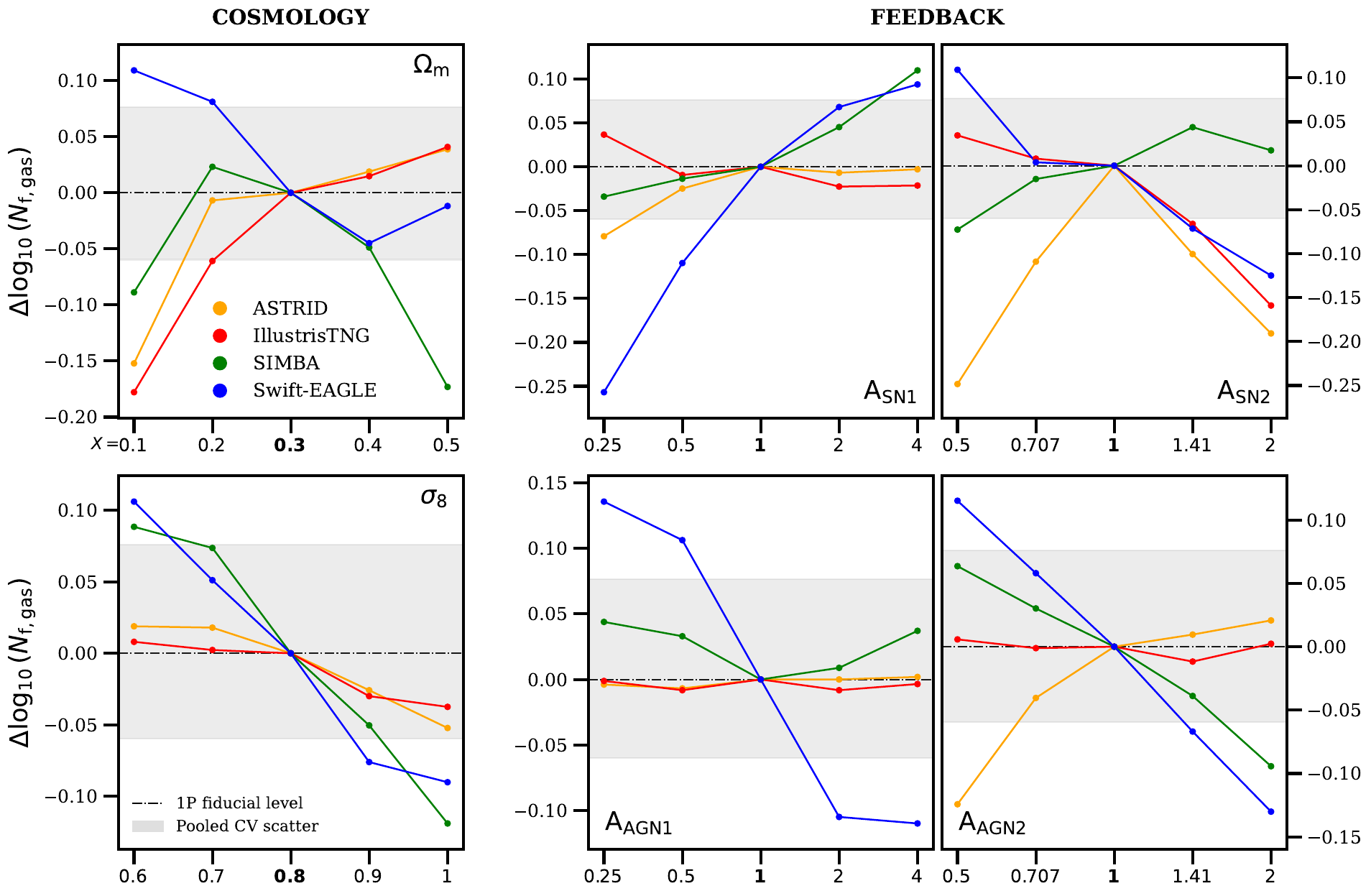}
\vspace*{-7mm}
\caption{
Response of the gas filament abundance to variations of the six CAMELS 1P parameters. The plotted quantity is $\Delta\log_{10}N_{\rm f,\,{\rm gas}}$ relative to the corresponding fiducial 1P simulation for each of the four galaxy formation models. Panels show variations in $\Omega_{\rm m}$, $\sigma_8$, $A_{\rm SN1}$, $A_{\rm AGN1}$, $A_{\rm SN2}$, and $A_{\rm AGN2}$, with the bold central tick denoting the fiducial value. 
The grey shaded region spans the $16^{\rm th}$--$84^{\rm th}$ percentiles range of the pooled CV offsets, obtained by subtracting each suite's median $\log_{10}N_{\rm f,\,gas}$ from its individual CV measurements. 
The gas filament abundance is sensitive to both cosmological and feedback variations, with a coherent decrease with increasing $\sigma_8$ but more model-dependent responses to $\Omega_{\rm m}$ and the feedback parameters.}
\label{fig:1P_gas_Nf}
\end{figure*}

We next quantify the global response to parameter variations across all four galaxy formation models using the total number of recovered filaments. Figure~\ref{fig:1P_DM_Nf} shows the fiducial-relative response of the hydrodynamic DM filament abundance,
\begin{equation*}
    \Delta\log_{10}N_{\rm f,\,\mathrm{DM}}
    =
    \log_{10}N_{\rm f,\,\mathrm{DM}}(X)
    -
    \log_{10}N_{\rm f,\,\mathrm{DM}}(X_{\rm fid}),
\end{equation*}
for each of the six 1P parameters. Here $X$ denotes the varied parameter and $X_{\rm fid}$ denotes the fiducial value of the parameter varied in a given 1P variation. The grey shaded region provides a descriptive reference for realisation-to-realisation variation at the fiducial parameter values. For each hydrodynamic suite, the 27 CV measurements are first centred on that suite's own median, after which the centred offsets are pooled across the four suites. The resulting $16^{\rm th}$--$84^{\rm th}$ percentile interval is therefore a reference scale for the pooled, suite-centred CV scatter, not a confidence interval or formal significance region for the plotted 1P lines.

Across the four hydrodynamic suites, the DM filament abundance shows a coherent response to both cosmological parameters. Increasing $\Omega_{\rm m}$ increases $N_{\rm f,\, DM}$ overall in every suite, with $\rho_S=0.9$ for ASTRID and $\rho_S=1$ for IllustrisTNG, SIMBA, and Swift-EAGLE. The latter three sequences remain significant after FDR correction across the four galaxy formation models ($q_{\rm FDR}=0.022$), while ASTRID has $q_{\rm FDR}=0.083$. Increasing $\sigma_8$, by contrast, decreases $N_{f,\rm DM}$ in all four suites. SIMBA and Swift-EAGLE show perfectly monotonic responses ($\rho_S=-1$, $q_{\rm FDR}=0.033$), while ASTRID and IllustrisTNG have $\rho_S=-0.9$ and $q_{\rm FDR}=0.083$.

The common response direction across all four galaxy formation models is therefore clear even where an individual five-point sequence does not reach $q_{\rm FDR}<0.05$. Over the sampled ranges, the cosmological responses reach approximately 0.10\,dex in $\Delta\log_{10}N_{\rm f,\, DM}$ for $\Omega_{\rm m}$ and $\sim$0.04\,dex for $\sigma_8$, and are broadly comparable to the corresponding changes in the matched \nbody\ simulations shown in the first two panels (left column). In contrast, variations in the four feedback parameters produce much smaller changes in the DM filament abundance, and none of the feedback parameter sequences remains significant after FDR correction. The DM-derived filament population therefore retains a coherent cosmological response across the four galaxy formation models while remaining comparatively insensitive to the feedback variations considered here.

\begin{figure*}
\includegraphics[width = \textwidth]{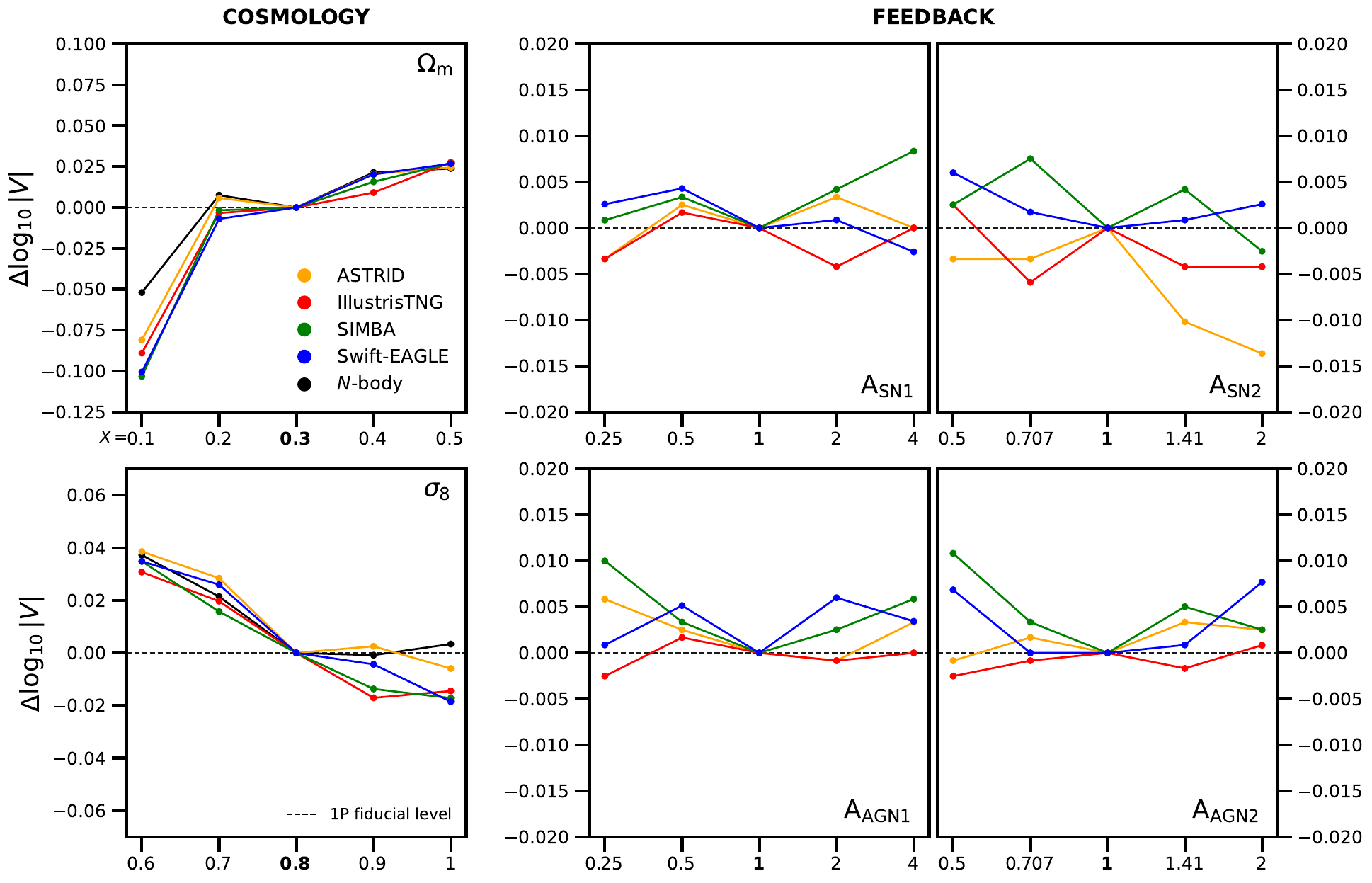}
\vspace*{-3mm}
\caption{Fiducial-relative response of the number of vertices in the cleaned DM-derived cosmic web graph across the six common CAMELS parameter variations. We show \(\Delta\log_{10}|V| = \log_{10}[|V|(X)/|V|(X_{\rm fid})]\), where \(|V|\) includes the retained type-3 maxima and retained type-4 bifurcations. The left column shows the cosmological parameters \(\Omega_{\rm m}\) and \(\sigma_8\), while the four right-hand panels show the stellar and AGN feedback parameters. Coloured lines show ASTRID, IllustrisTNG, SIMBA, and Swift-EAGLE. The black line shows the corresponding \nbody\ response for the two cosmological parameter variations. The bold tick marks the fiducial value of each parameter and the horizontal dashed line marks zero response. The graph size response is substantially larger and more coherent for the cosmological variations than for the feedback variations, which remain smaller and more model dependent.}
\label{fig:graph_vertex_response}
\end{figure*}

The gas-derived filament population shows a qualitatively less uniform response across models. Figure~\ref{fig:1P_gas_Nf} shows
\begin{equation*}
    \Delta\log_{10}N_{\rm f,\,\mathrm{gas}}
    =
    \log_{10}N_{\rm f,\,\mathrm{gas}}(X)
    -
    \log_{10}N_{\rm f,\,\mathrm{gas}}(X_{\rm fid}),
\end{equation*}
for the same six 1P parameter variations. As in Figure~\ref{fig:1P_DM_Nf}, the grey shaded region is a centred CV reference range rather than a formal uncertainty interval on the 1P response.
The gas network is sensitive to cosmological parameter variations, but its response differs more strongly among the four galaxy formation models than the DM-derived filament count.
The gas response to $\Omega_{\rm m}$ is substantially more model dependent than the DM response. ASTRID and IllustrisTNG increase monotonically across the full range $\Omega_{\rm m}=0.1\rightarrow0.5$ ($\rho_S=+1$, $q_{\rm FDR}=0.033$ for both), whereas SIMBA exhibits a non-monotonic response ($\rho_S=-0.4$, $q_{\rm FDR}=0.517$) and Swift-EAGLE shows an overall decrease with increasing $\Omega_{\rm m} $($\rho_S=-0.9$, $q_{\rm FDR}=0.111$). The response to $\sigma_8$ is considerably more coherent: $N_{f,\rm gas}$ decreases systematically with increasing $\sigma_8$ in all models, with $\rho_S=-1$ and $p_{\rm exact}=q_{\rm FDR}=0.0167$ in every case. However, the relative decrease is substantially larger in SIMBA and Swift-EAGLE than in ASTRID and IllustrisTNG.

The feedback responses of the gas filament abundance are larger and more model dependent. Varying $A_{\rm SN1}$ produces significant monotonic increases in SIMBA and Swift-EAGLE ($\rho_S=+1$, $q_{\rm FDR}=0.033$), while the other suites do not show the same significant trend. For $A_{\rm SN2}$, IllustrisTNG and Swift-EAGLE instead show significant monotonic decreases ($\rho_S=-1$, $q_{\rm FDR}=0.033$). The $A_{\rm AGN2}$ response is particularly model dependent: ASTRID increases monotonically, whereas SIMBA and Swift-EAGLE decrease monotonically, with all three sequences remaining significant after FDR correction ($q_{\rm FDR}=0.022$). No $A_{\rm AGN1}$ sequence remains significant after the correction. Thus, feedback variations can substantially change the recovered gas filament abundance, but neither the sign nor the relative importance of a given feedback parameter is universal across the four galaxy formation models.

As emphasised in Table~\ref{tab:feedback_parameters}, the common CAMELS feedback labels do not correspond to identical physical perturbations in the four galaxy formation models. The cross-suite comparison should therefore be interpreted as a test of whether analogous classes of stellar or AGN feedback variation affect the recovered gas network, rather than as a comparison of identical physical changes. Appendix~\ref{app:1p_topology} provides a complementary halo-centred analysis of the tracer-differential responses of connectivity, multiplicity, and branching across the 1P variations.

\section{Global graph properties of the DM skeleton}
\label{sec:network_theory}

We next examine how the DM-derived filament graphs respond to the parameter variations in the 1P set, using the global graph properties defined in \S\ref{subsubsec:graph_construction}. Unlike the halo-centred statistics considered above, these measurements describe the complete cleaned network, including both type-3 maxima and retained type-4 bifurcations. We first characterise changes in the overall graph size using the fiducial-relative vertex-count response $$\Delta\log_{10}|V| = \log_{10}|V|(X) - \log_{10}|V|(X_{\rm fid}).$$

Figure~\ref{fig:graph_vertex_response} shows this quantity for all six parameter variations. The strongest and most coherent responses occur for the cosmological parameters. Across the four hydrodynamic suites, lowering \(\Omega_{\rm m}\) from its fiducial value substantially decreases the number of retained graph vertices, reaching approximately \(-0.08\) to \(-0.1\) dex at \(\Omega_{\rm m}=0.1\). Increasing \(\Omega_{\rm m}\) to 0.5 produces a positive response of approximately \(0.03\)--\(0.04\) dex. The matched \nbody\ variation follows the same broad trend, although with a somewhat smaller response at the lowest $\Omega_{\rm m}$. Varying \(\sigma_8\) shows the opposite overall dependence: the graph contains more vertices at lower \(\sigma_8\) and fewer at the highest values. The hydrodynamic suites and the matched \nbody\ variation again show broadly similar behaviour. Thus, after placing the density fields on a common dimensionless persistence scale, the size of the recovered DM graph retains a clear dependence on the underlying cosmological parameters.

The four feedback parameter variations produce much smaller responses. Across \(A_{\rm SN1}\), \(A_{\rm SN2}\), \(A_{\rm AGN1}\), and \(A_{\rm AGN2}\), most changes in \(|V|\) remain at the \(10^{-3}\)--\(10^{-2}\) dex level and are less coherent across the four galaxy formation models. The largest feedback excursions occur in individual suites rather than as a common response shared by all four suites. For this global graph statistic, the DM network is therefore considerably more sensitive to the cosmological parameter variations than to the feedback parameter variations.

The number of graph edges $|E|$ closely tracks the number of vertices over the complete parameter set. All cleaned graphs form a single connected component, \(N_{\rm cc}=1\). 
Their cycle rank is also nearly invariant, with $\beta_1=3$ for all but two graphs, consistent with the periodic connectivity of the extracted networks. The only exceptions are the ASTRID and \nbody\ graphs at $\sigma_8=0.9$, for which $\beta_1=4$.
Since \(|E|-|V|=\beta_{1}-N_{\rm cc}\), the edge and vertex counts differ by only two or three throughout the full set of graphs. Their fiducial-relative logarithmic responses are consequently nearly indistinguishable, so \(\Delta\log_{10}|E|\) does not provide an independent graph size measurement.

\begin{figure}
\includegraphics[width = \columnwidth]{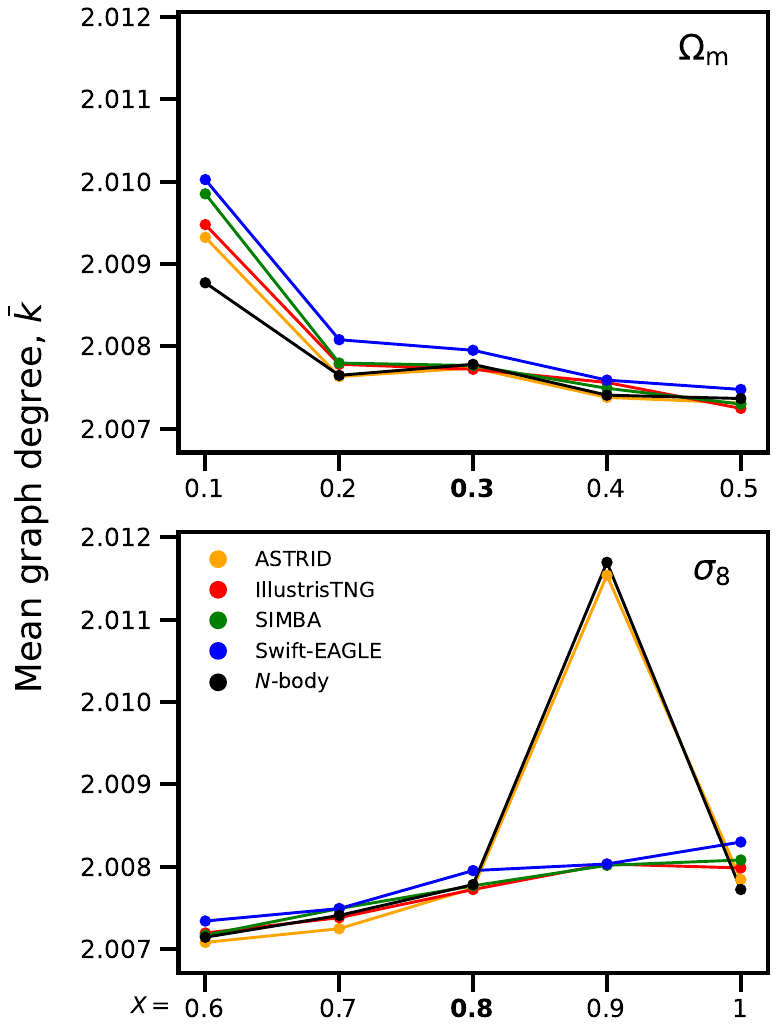}
\vspace*{-3mm}
\caption{Mean graph degree, $\bar{k}=2|E|/|V|$, of the cleaned DM-derived cosmic web graph across the two CAMELS cosmological parameter variations. The upper panel shows \(\Omega_{\rm m}\) and the lower panel shows \(\sigma_8\). Lines show ASTRID, IllustrisTNG, SIMBA, Swift-EAGLE, and the matched \nbody\ calculation; bold ticks mark the fiducial cosmological values. Despite the substantially larger cosmological response of the graph size shown in Figure~\ref{fig:graph_vertex_response}, the mean degree remains confined to a very narrow range around $\bar{k}\simeq 2$.
}
\label{fig:graph_mean_degree}
\end{figure}

The change in graph size does not correspond to a comparable change in the average graph degree. Figure~\ref{fig:graph_mean_degree} shows \(\bar{k}=2|E|/|V|\) for the two cosmological parameter variations. Across both \(\Omega_{\rm m}\) and \(\sigma_8\), the mean degree remains close to $\bar{k}=2$, varying only at the level of a few \(10^{-3}\). This stability follows from the coarse topology of the cleaned graphs. For the dominant case \(N_{\rm cc}=1\) and \(\beta_1=3\), $|E|=|V|+2$ and therefore
\begin{equation*}
    \bar{k}
    =
    \frac{2|E|}{|V|}
    =
    2+\frac{4}{|V|}.
\end{equation*}
Here $|V|$ is the number of vertices in an individual cleaned graph. Figure~\ref{fig:graph_vertex_response} shows the logarithmic change in this count relative to the fiducial run, while Figure~\ref{fig:graph_mean_degree} shows the mean degree of each graph. For the graphs with $\beta_{1}=3$, changes in vertex count affect $\bar{k}$ only through the small term $4/|V|$. At $\sigma_{8}=0.9$, the ASTRID and \nbody\ skeletons each contain two distinct filament paths connecting the same pair of maxima. Retaining both paths adds one independent cycle to each of these two graphs, giving $\beta_{1}=4$ and $\bar{k}=2+6/|V|$.

We restrict Figure~\ref{fig:graph_mean_degree} to the two cosmological parameter variations because these produce by far the largest changes in graph size and therefore provide the most informative test of whether changes in \(|V|\) are accompanied by changes in the average graph degree. The feedback variations produce much smaller changes in \(|V|\) while retaining the same single connected component and nearly constant cycle-rank structure. Their corresponding changes in \(\bar{k}\) are therefore even smaller and do not introduce a qualitatively distinct graph-degree response.

The global graph measurements therefore separate changes in the resolved size of the network from changes in its coarse topology. Cosmological variations can substantially alter the number of retained vertices in the DM-derived filament graph, whereas the feedback variations produce smaller and more model-dependent responses. Nevertheless, the networks remain globally connected and have an almost fixed number of independent cycles, leaving the mean graph degree close to two. The dominant global response of the DM graph is therefore a change in its resolved size rather than a large-scale reorganisation of its connectedness or cycle structure.

\section{Discussion} \label{sec:discussion}

\subsection{Relation to prior filament studies}

Cosmic web analyses have long emphasised that filaments are not unique objects independent of the tracer, smoothing scale, and identification method \citep[e.g.,][]{Aragon-Calvo2010,Sousbie2011theory,Cautun2013,Tempel2014,Libeskind2018}. This is especially relevant for \disperse-based work, where the skeleton is defined topologically through critical points and persistence. In observational and mock-survey applications, the web is often reconstructed from galaxy or halo catalogues rather than from the continuous matter field \citep[e.g.,][]{Kraljic2018,Laigle2018,Malavasi2020,Zakharova2023,OKane2024,Bahe2025}. Such approaches are essential for connecting to surveys and determining whether a sparsely sampled galaxy population traces the DM skeleton. However, sampling effects, tracer bias, and density-reconstruction choices may combine with intrinsic physical differences in the underlying density field resulting from changes in e.g. the background cosmology or galaxy formation model. \disperse\ can also identify filaments directly from DM particle positions, using either the full particle sample \citep{Zakharova2023} or a subsample \citep{Sousbie2011illustration}. Across the CAMELS suites, we chose a gridded approach as it  makes it computationally practical to use the full DM and gas mass distributions, while Gaussian smoothing reduces sensitivity to sampling noise and sets a common physical scale for comparing the two tracers \citep[see also][]{Bahe2025}.

In this work, we quantify the impact of cosmology and baryonic physics on the topology of the cosmic web as traced by dark matter compared to gas and across different galaxy formation models. 
We compare DM and gas density fields on the same grid and smoothing scale, normalising each field by its own volume mean before applying a common persistence threshold. This removes the dependence of the effective threshold on the mean density of the tracer or simulation (Appendix~\ref{app:persistence_normalisation}).
Our gridded density approach also allows us to compare galaxy formation models and astrophysical parameter variations independently of the number of galaxies available to reconstruct the web in each simulation.

The differences in the DM- and gas-derived cosmic web properties reported here, and their dependence on galaxy formation model, therefore represent intrinsic differences in their density distributions which cannot be attributed simply to the lower mean density of the gas field.
Appendix~\ref{app:sensitivity} examines how the recovered filament length functions vary with the adopted persistence threshold.
Previous simulation studies likewise show that tracer dependence is not universal in either magnitude or form. Galaxy- and DM-derived filament networks can differ even when they trace the same underlying large-scale structure \citep[e.g.,][]{Chen2015,Zakharova2023}, while gas- and galaxy-traced connectivity can show closer correspondence in some cluster environments \citep{Santoni2024}. These comparisons reinforce that tracer sensitivity depends on the components being compared, the physical scale, and the statistic used. 

Studies of gas in cosmic web environments provide complementary physical context for this tracer dependence. Using IllustrisTNG, \citet{Martizzi2019} found that a substantial fraction of filamentary baryons occupy warm--hot gas phases, while \citet{Tuominen2021} identified similarly strong warm--hot filamentary gas components in EAGLE using both Bisous and NEXUS+ web classifications. Filament-centred analyses further show that gas, stars, and DM do not have identical radial distributions around filament spines \citep{Galarraga-Espinosa2022}, which may further depend on the size and environment of filaments \citep{Zhang2024}.
These studies do not independently extract gas and DM skeletons in the same manner as we do here, but together they show that the baryonic component does not spatially reproduce the collisionless matter distribution. Our analysis measures the consequence of the gas--DM redistribution at the level of the recovered filament network itself.

\subsection{Physical interpretation of the DM--gas differences}

The reduction of the gas filament population relative to the DM filaments in hydrodynamic simulations is concentrated primarily toward the shorter and intermediate-length part of the recovered network, reflecting the differences in the spatial structure of the two tracers after their global mean amplitudes have been removed.
The suite ordering of the gas filament deficits also broadly follows the gas--maximum association completeness shown in Appendix~\ref{app:halo_topology_robustness}, with larger deficits occurring in suites where fewer low-mass haloes are associated with gas density maxima. This may reflect a common sensitivity to the suppression or displacement of gas density peaks, although the filament counts are measured independently of halo--maximum associations. 
For each of the 27 CV realisations, we measure the standard deviation of each mean-normalised density field across grid cells and take the ratio of the gas value to the DM value. The median of these ratios is 0.34 in SIMBA and 0.64 in Swift-EAGLE. Yet we recover approximately 47\% fewer filaments from gas than from DM in SIMBA, compared with 80\% fewer in Swift-EAGLE (\S\ref{sec:gastracers}). The relative amplitude of gas density fluctuations alone therefore does not explain why the gas filament deficit is larger in Swift-EAGLE. The stronger stellar feedback in Swift-EAGLE may redistribute gas around low-mass haloes more efficiently and weaken the density contrast of some filaments, leaving fewer filaments above the adopted persistence threshold.

Several physical processes can contribute to these differences. Cosmological hydrodynamic simulations have long shown that accretion onto sheets, filaments, and knots generates shocks that heat the intergalactic medium \citep{Ryu2003}. More recent simulations find strong temperature and density structure within filaments and show that gravitational heating and accretion shocks can contribute substantially to their thermodynamic state \citep{GhellerVazza2019,Zhu2021}. Pressure support and shock heating can therefore broaden or displace gas-density ridges relative to the collisionless matter distribution, while radiative cooling can modify the denser gas phases. Stellar and AGN feedback provide an additional, model-dependent mechanism for moving gas beyond halo boundaries \citep{Borrow2020,Ayromlou2023,Gebhardt2024,Mercedes-Feliz2025}. 

Previous work using CAMELS simulations has demonstrated explicitly that feedback can redistribute baryons far from their initially neighbouring DM, with the extent of baryon spread depending on the feedback channel and its implementation \citep{Gebhardt2024}. The feedback interpretation for DM--gas skeleton differences is further supported by \citet{Schimd2024}, who studied the large-scale geometry and topology of gas fields in SIMBA using Minkowski functionals. They showed that stellar and AGN feedback leave measurable signatures in gas density, temperature, pressure, metallicity, and molecular/atomic gas fields on scales extending beyond individual galaxies, in qualitative agreement with our filament-based comparison of DM and gas fields. Furthermore, \citet{Sunseri2023} showed that there is substantial redistribution of baryons among cosmic web environments in the IllustrisTNG simulation, while the boundaries and volume fractions of those structures change comparatively little.

The redistribution of baryons by feedback has a direct impact on matter clustering, as seen in a broad range of simulations \citep[e.g.,][]{Chisari2018,vanDaalen2020,Delgado2023,Gebhardt2024}. Feedback can also indirectly affect the DM distribution through baryonic back-reaction, with significant effects from the level of halo structure to the DM power spectrum \citep{vanDaalen2011,Gebhardt2026}.  Interestingly, our direct comparison of DM-derived cosmic web topology in hydrodynamic simulations and matched N-body simulations shows that back-reaction effects do not translate into a comparably large reorganization of the resolved DM filamentary backbone. Within the resolution, halo mass range, and filament extraction method of this analysis, we do not detect significant differences in the filament length function or halo-based connectivity properties.

Our halo-based analysis provides additional information beyond the filament abundance. As expected, we find a broad increase of connectivity and multiplicity with halo mass which is consistent with previous theoretical, simulation, and observational studies in which more massive peaks, haloes, or galaxy systems occupy more highly connected regions of the web \citep{Aragon-Calvo2010,Codis2018,DarraghFord2019,Santoni2024}. In addition, we find that the gas skeleton generally lowers both connectivity and multiplicity relative to the DM skeleton for the same halo. Importantly, modest changes in connectivity do not necessarily imply that the local cosmic web is insensitive to gas versus DM tracer, since changes in multiplicity can be partly compensated by changes in branching, as illustrated by SIMBA.
The 1P analysis likewise shows that parameter-dependent gas--DM differences can appear preferentially in the branching component for some model--parameter combinations. This behaviour is not universal, but it demonstrates that changes in the recovered branching structure can accompany changes in the number of incident arms.

\subsection{Cosmology versus feedback effects on the cosmic web}

We have shown that there is a coherent response of DM filament statistics to changes in cosmology. Across all four galaxy formation models, the abundance of DM filaments increases with $\Omega_{\rm m}$, consistent with enhanced structure formation and changes in the shape of the matter power spectrum at fixed $\sigma_8$, and decreases with $\sigma_{8}$, suggesting the merging or consolidation of filaments into larger structures in the presence of higher amplitude fluctuations in all four suites.
The gas response to changes in $\sigma_{8}$ is qualitatively similar, where the gas filament abundance monotonically decreases with increasing $\sigma_{8}$ in all models. In contrast, the gas response to $\Omega_{\rm m}$ is model dependent: ASTRID and IllustrisTNG show significant monotonic increases, SIMBA exhibits a non-monotonic response, and Swift-EAGLE shows an overall decrease.

In the CAMELS 1P variations, $\Omega_{\rm b}=0.049$ is held fixed, so increasing $\Omega_{\rm m}$ decreases the cosmic baryon fraction, $f_{\rm b}=\Omega_{\rm b}/\Omega_{\rm m}$, from $0.49$ to $0.098$ over the sampled range. This may contribute to the model-dependent gas response, since mean normalisation removes differences in the overall density amplitude but not the effects of the baryon fraction on the evolved gas distribution.
One possibility is that some of the additional DM filaments recovered at higher $\Omega_{\rm m}$ have weaker counterparts in gas.
The global graph analysis leads to qualitatively similar conclusions, with the number of retained graph vertices in the DM skeleton increasing monotonically with $\Omega_{\rm m}$ and decreasing with $\sigma_{8}$.

These results are generally consistent with the cosmological imprints on cosmic filaments reported by \citet{Wu2025}. Using a large suite of \nbody\ simulations, with box sizes of 300 and 512\,$h^{-1}$\,Mpc and variations in three cosmological parameters ($\Omega_{\rm m}$, $\sigma_8$, and $n_s$), they identified filaments using \disperse\ applied to gridded DM density fields and measured the filament length function as a function of cosmology. They found that increasing $\Omega_{\rm m}$, $\sigma_8$, or $n_s$ generally increases the abundance of shorter filaments while reducing the abundance of longer filaments, with a stronger dependence on $\sigma_8$ and $n_s$ than on $\Omega_{\rm m}$. These findings are consistent with our results in demonstrating that DM filament statistics are sensitive to cosmological parameters, although the two studies probe different filament properties and spatial scales. 
More generally, cosmological information in the web is not unique to filament statistics: independent minimum-spanning-tree and persistent-topology analyses likewise find sensitivity to cosmological parameters beyond conventional low-order clustering statistics \citep{Naidoo2020,Yip2024}, and graph neural networks trained on galaxy positions and velocities can extract cosmological information beyond two-point functions \citep{deSanti2023}.
Our results extend this picture by showing that the direction of the DM filament count response is coherent across four independent galaxy formation models. Across all four models, DM filament abundance also responds only weakly to the feedback parameter variations explored here.

The corresponding gas filament response depends more strongly on the parameter considered and on the adopted galaxy formation model. The decrease in the gas filament abundance with $\sigma_8$ across all four suites provides an important exception to this broader model dependence. 
Increasing $A_{\rm SN1}$ raises the gas filament abundance significantly in Swift-EAGLE, with weaker effects in SIMBA and no systematic trends in IllustrisTNG and ASTRID (Figure~\ref{fig:1P_gas_Nf}). In Swift-EAGLE, this parameter increases the stellar feedback energy injected per unit star formation rate (Table~\ref{tab:feedback_parameters}), and \citet{Gebhardt2026} found that increasing $A_{\rm SN1}$ reduces the suppression of matter clustering on large scales, possibly because stronger stellar feedback limits SMBH growth and weakens subsequent AGN feedback. Self-regulation of galaxy growth could thus contribute to the strong increase in gas filament abundance with $A_{\rm SN1}$ in Swift-EAGLE, but testing this interpretation would require relating the gas distribution around haloes to the star formation and SMBH accretion histories of their galaxies.

Increasing $A_{\rm SN2}$ lowers the gas filament abundance in IllustrisTNG and Swift-EAGLE, while increasing $A_{\rm AGN2}$ raises it in ASTRID and lowers it in SIMBA and Swift-EAGLE. A similar suite dependence appears in the total matter power spectrum: increasing $A_{\rm AGN2}$ produces greater power suppression in SIMBA and Swift-EAGLE but less in ASTRID \citep{Gebhardt2026}. In SIMBA, higher $A_{\rm AGN2}$ also increases the distance over which jets redistribute gas relative to its initially neighbouring DM \citep{Gebhardt2024}, which may help explain the decline in gas filament abundance. Previous CAMELS analyses show that stellar feedback can also affect gas redistribution indirectly by regulating BH and AGN activity \citep[][Oh et al. in prep.]{Tillman2023,Gebhardt2024,Medlock2024}. 
Similar implementation dependence is seen in broader cross-suite comparisons, where the spatial extent of baryon redistribution, outflow propagation, and recycling differs substantially among IllustrisTNG, EAGLE, and SIMBA \citep{Ayromlou2023,Wright2024}.
Across the five values sampled for each parameter, neither stellar nor AGN feedback consistently produces the larger change in gas filament abundance.

The halo topology diagnostics provide a complementary view of the impact of individual parameter variations. Comparing the tracer-differential response of connectivity, multiplicity, and branching between the DM and gas skeletons with the corresponding cosmic variance expectations, we find that no single cosmological or feedback parameter produces a universal ordering across all four galaxy formation models and all three topology statistics. In some model--parameter combinations, changes in branching are comparable to or larger than changes in multiplicity, and the two contributions can partially cancel in the net connectivity. Parameter variations can therefore alter the internal decomposition of the local filament environment even when the connectivity itself changes only modestly.
These results show that the parameter responses are often non-linear, non-monotonic, mass dependent, or differ between galaxy formation models.

\subsection{Future work}

The filament abundance, filament length distribution, halo topology statistics, and global graph measurements provide complementary diagnostics of how the baryonic and collisionless components occupy the cosmic web. They complement standard measures such as gas fractions, baryon fractions, matter power spectra, or halo density profiles by probing the spatial organisation, characteristic scales, and local branching structure of the diffuse density field. 
The \disperse\ outputs also provide a natural route to galaxy evolution applications. Each galaxy or halo can be assigned properties such as distance to the nearest filament, host  connectivity, multiplicity, and branching, filament length, or local graph environment.
These quantities can then be compared against e.g. the star formation rate, gas content, morphology, and spin alignment of galaxies.
Previous works have shown that galaxy properties depend on web environment, connectivity, and filament proximity \citep[e.g.,][]{Kraljic2018,GaneshaiahVeena2019,Donnan2022,Bulichi2024,Hoosain2024,Perez2024,Zakharova2026,Jego2026,Sarkar2026}, important results that can now be revisited in the context of CAMELS for systematic comparison across galaxy formation models and parameter variations.

Extending our analysis to the CAMELS Latin hypercube (LH) simulation sets would enable evaluating the response of DM- and gas-based skeletons to simultaneous variations of cosmological and astrophysical parameters.  This would make it possible to quantify degeneracies, determine whether different parameter combinations generate similar filament statistics, and assess whether combining matter-tracing and baryon-sensitive web observables helps distinguish them. The LH sets would also allow filament statistics to be connected to machine learning emulators, either by predicting skeleton statistics from cosmological and feedback parameters or by testing their utility as summary statistics for cosmological parameter inference. Since environmental effects in CAMELS depend on the galaxy formation model \citep{Sims2026}, comparing the DM and gas networks may help determine whether some of those model differences are associated with the structure of the surrounding web rather than solely with halo mass, local overdensity, or integrated baryon content.

A natural next methodological step is to compare the gridded DM and gas skeletons to skeletons built from haloes, galaxies, and projected observables. This would connect the controlled simulation-space comparison in this work to survey-facing analyses such as SDSS, COSMOS, DESI, Euclid, and miniJPAS filament reconstructions \citep[e.g.,][]{Laigle2018,Malavasi2020,EuclidCollaboration2025,Galarraga-Espinosa2026}. It would also show which of our skeleton-level differences survive when the web is reconstructed from observable tracers rather than directly from the density field. 
Comparisons of absolute halo connectivity across such reconstructions will require consistent filament definitions, tracer sampling, and halo selection, since these choices can affect the recovered connectivity.
Using the overlap criterion in \S\ref{sec:gastracers}, we could test whether gas filaments with higher densities along their spines, or those associated with more massive haloes, more frequently overlap the DM network. For each selection, we could also measure the fraction of all DM filaments that overlap the selected gas filaments.

Forward modelling provides a complementary route to observations. Gas filaments may be traced indirectly through the thermal and kinetic Sunyaev-Zel'dovich (tSZ and kSZ) effects, X-ray emission, absorption systems, fast radio burst (FRB) dispersion measures, and other baryon-sensitive observables, while weak lensing provides a more direct probe of the projected matter distribution \citep[e.g.,][]{Burchett2020,Mo2025,Li2026}. None of these observables map uniquely onto the three-dimensional gridded gas or DM skeleton used here. Projection, thermodynamic weighting, phase selection, instrumental sensitivity, foregrounds, survey geometry, and reconstruction choices will all modify the recovered network. The relevant observational question is therefore not whether an observed filament catalogue exactly reproduces the intrinsic three-dimensional skeleton, but which of the differential quantities identified here remain measurable after forward modelling. In particular, differences in filament abundance and characteristic length, halo-centred topology, and the relative locations of matter-tracing and gas-sensitive filament reconstructions may provide observational routes to testing how baryons are redistributed through the cosmic web.

\section{Conclusions} \label{sec:conclusions}

We have analysed how the filamentary structure of the cosmic web depends on cosmology, baryonic physics, and density-field tracer in the CAMELS simulations at \(z=0\). We construct \disperse\ skeletons from mean-normalised DM and gas density fields for four galaxy formation models (ASTRID, IllustrisTNG, SIMBA, and Swift-EAGLE), using a common dimensionless persistence threshold. We compare matched \nbody\ and hydrodynamic simulations to isolate baryonic back-reaction on the DM distribution, and compare DM and gas networks within the same hydrodynamic simulations to isolate tracer-dependent changes. We further use the CAMELS 1P simulations to examine responses to \(\Omega_{\rm m}\), \(\sigma_8\), and four feedback parameters that tune the strength of stellar and AGN feedback. Our main conclusions are as follows:

\begin{enumerate}[wide,labelwidth=!,itemindent=!]
    \item At the scales probed here, baryonic back-reaction has little effect on the DM filament length function or on the halo-centred topology of matched haloes. However, the total DM filament count shows percent-level decreases in IllustrisTNG, SIMBA, and Swift-EAGLE owing to baryonic effects.

    \item Across all four suites, gas traces fewer filaments than DM and has a larger median filament length. The deficit is most consistently significant at short and intermediate lengths and is largest overall in Swift-EAGLE, which implements the strongest stellar feedback model.

    \item Halo connectivity and multiplicity generally increase with halo mass for both tracers, but their gas-derived values can differ substantially from those measured from the DM skeleton. The decomposition of halo connectivity is not universal across models, where changes in the number of local arms and downstream branching can contribute differently.
    
    \item For haloes matched across all three networks, halo topology generally changes more between gas and DM in the same hydrodynamic simulation than between DM in the matched hydrodynamic and \nbody\ simulations.
    
    \item Across all four suites, DM filament abundance generally increases with $\Omega_{\rm m}$ and decreases with $\sigma_8$, although the trends are significant in only a subset of suites. Stellar and AGN feedback variations produce much smaller changes in the DM skeleton, with no statistically significant trend.

    \item The gas-derived filament abundance is more sensitive to both cosmology and galaxy formation physics, and its response is more model dependent than that of the DM skeleton. Gas filament abundance decreases significantly with increasing $\sigma_8$ in all four suites while the response to $\Omega_{\rm m}$ is strongly model dependent. Stellar and AGN feedback variations can produce substantial gas responses, but their magnitude and sign differ among the four galaxy formation models.

\end{enumerate}

Together, these results show that, at the spatial scales resolved here, the collisionless matter distribution defines a cosmology-dependent filamentary backbone that is comparatively stable to baryonic back-reaction.
Gas filament abundance responds more strongly to feedback variations, and its dependence on $\Omega_{\rm m}$ varies among the four galaxy formation models.
Extensions to larger volumes and additional redshifts using second-generation CAMELS simulations \citep{Genel2026,Nagamine2026}, together with the thousands of LH simulations with simultaneous parameter variations, will be useful for determining how general these trends are and for separating cosmological and astrophysical degeneracies. 
Applying the same methodology to galaxy- and halo-defined skeletons and to forward-modelled observables such as tSZ, kSZ, X-ray emission, absorption systems, FRB dispersion measures, and weak lensing will further establish which of the intrinsic DM--gas differences identified here can be recovered observationally.

\section*{Acknowledgements}
JMF thanks Daniela Gal{\'a}rraga-Espinosa for helpful discussions during the preparation of this work.
JMF was supported in part by a NASA CT Space Grant.
DAA acknowledges support from NSF CAREER award AST-2442788, NASA grant ATP23-0156, an Alfred P. Sloan Research Fellowship, and Cottrell Scholar Award CS-CSA-2023-028 by the Research Corporation for Science Advancement.
DN and IM are supported by the NSF grant AST 2511137.
TS is supported by NSF through grants AST-2510183 and AST-2511543, and by NASA through grant 22-ROMAN22-0013.
Generative AI tools (OpenAI ChatGPT, GPT-5.6--6.1 Sol) were used to assist with manuscript editing and with code development and debugging. All scientific analyses, interpretations, references, and final manuscript content were reviewed and verified by the authors, who take full responsibility for the work.

\section*{Data Availability}
The CAMELS data are publicly available \citep[see][]{Ni2023,Villaescusa-Navarro2023}. More information and instructions for downloading the data can be found at \url{https://camels.readthedocs.io}. The full \disperse\ outputs are made publicly available as part of the CAMELS data repository.



\bibliographystyle{mnras}
\bibliography{main} 




\appendix

\section{Filament graph construction and post-processing}
\label{app:filament_definition}

\begin{figure*}
\centerline{
\includegraphics[width=\textwidth]{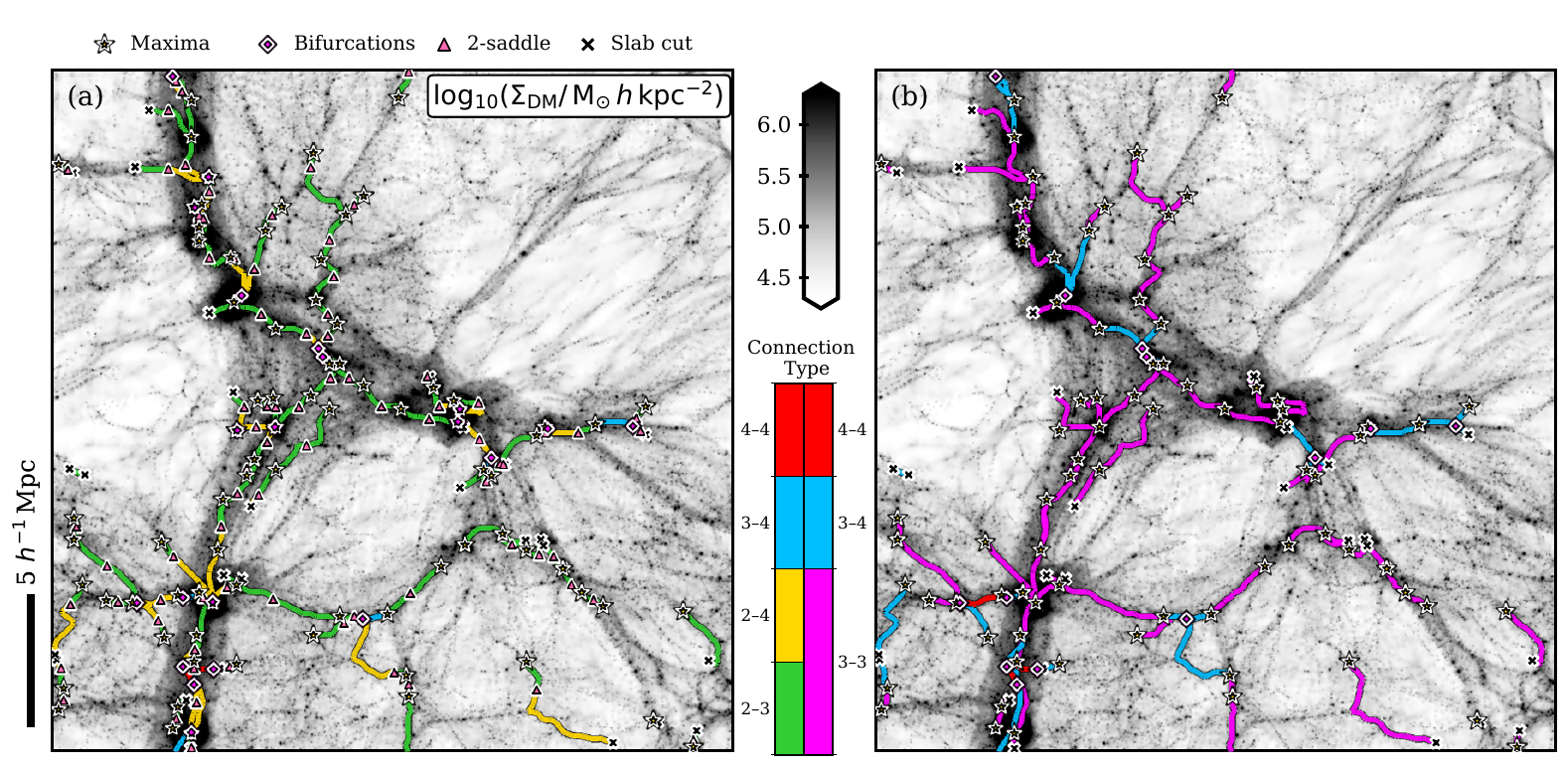}}
\vspace*{-3mm}
\caption{Construction of the filament graph used throughout this work, illustrated for a $25\times25\times5\,(h^{-1}\,{\rm Mpc})^{3}$ slab of the SIMBA CV\!\_0 hydrodynamic DM density field at $z=0$. The background shows the projected DM surface density, $\Sigma_{\rm DM}$, while the filament extraction and graph construction are performed on the full three-dimensional periodic volume. \textit{Left:} Decomposed skeleton representation before graph post-processing. Type-2 saddle points are shown as pink triangles, type-3 maxima as gold stars, and type-4 bifurcations as magenta-outlined diamonds. Filament colours denote the endpoint types: $2$--$3$, $2$--$4$, $3$--$4$, and $4$--$4$. \textit{Right:} Cleaned graph used for the analysis. Type-2 saddles are contracted out of the graph while their filament geometry is retained, leaving connections between type-3 maxima and retained type-4 bifurcations: $3$--$3$, $3$--$4$, and $4$--$4$. The same maximum and bifurcation symbols are used in both panels to emphasise that the graph representation, rather than the physical identity of these vertices, is being changed. Black crosses mark locations where a filament intersects the boundary of the displayed $5\,h^{-1}\,{\rm Mpc}$-deep slab; these are display truncations and are not additional critical points or filament endpoints. Periodic crossings in the projected directions are treated consistently with the full three-dimensional catalogue. Haloes are associated only with type-3 maxima, whereas retained type-4 vertices retain the internal branching structure used to distinguish distinct filament arms from additional branching.}
\label{fig:filament_definitions}
\end{figure*}

For the fiducial FITS grids, we extract the upper skeleton using \texttt{mse} with the options \texttt{-forceLoops -periodicity 111 -cut 10 -upSkl}. We then convert the skeleton using \texttt{skelconv} with the options \texttt{-smooth 1 -breakdown -rmOutside -rmBoundary} before applying the graph cleaning procedure described below.
Figure~\ref{fig:filament_definitions} illustrates how the native \disperse\ skeleton is converted into the graph used for the filament and halo topology measurements. For visual clarity, we display only a $25\times25\times5\,(h^{-1}\,{\rm Mpc})^{3}$ slab rather than projecting the full simulation volume along the line of sight. This restriction is purely visual: the filament extraction, periodic treatment, and graph cleaning are performed on the full simulation volume. Filaments that leave the displayed slab are marked by crosses at the corresponding intersection with the slab boundary, so that these artificial display truncations can be distinguished from genuine graph endpoints.

The left panel shows the decomposed skeleton representation before graph post-processing. The \disperse\ skeleton contains type-2 saddle points and type-3 maxima, while the subsequent \texttt{skelconv -breakdown} representation introduces type-4 bifurcation points that divide branching or overlapping structures into non-overlapping skeleton arcs. In this decomposed representation, the resulting connections therefore include $2$--$3$, $2$--$4$, $3$--$4$, and $4$--$4$ endpoint-type pairs. This representation preserves the geometry of the Morse--Smale skeleton, but its point bookkeeping is not itself the graph on which we measure halo connectivity. In particular, type-2 saddles trace the geometry connecting higher-index critical points but are not locations at which halo properties are attached.

We therefore construct a cleaned graph in which type-2 saddles are contracted out of the graph representation while the sampled filament paths connecting the remaining vertices are retained. The endpoints of the resulting cleaned filaments are restricted to type-3 maxima and retained type-4 bifurcations, giving only $3$--$3$, $3$--$4$, and $4$--$4$ connections. The same periodic treatment and one-cell geometric cleaning criterion used throughout the analysis are applied during this construction. No other endpoint types remain in the final filament catalogue.

For the example shown here, this procedure reduces the full-box catalogue from 880 native connections to 456 cleaned filaments, while leaving the underlying sampled ridge geometry nearly unchanged. The total filament length changes by only $0.19\%$, and the number of sampling-point intervals changes by $0.38\%$. Thus, the substantial reduction in the number of graph connections primarily reflects the contraction of intermediate critical-point bookkeeping rather than removal of the filamentary backbone.

The distinction between graph vertices and halo-association points is important. Both type-3 maxima and retained type-4 bifurcations are vertices of the cleaned network, but haloes are matched only to type-3 maxima. Type-4 vertices instead preserve internal branching within the filament network. Consequently, for the final cleaned graph,
\begin{equation}
    N_{\rm graph}=N_{\rm max}+N_{\rm bif},
\end{equation}
where $N_{\rm max}$ is the number of unique type-3 graph vertices and $N_{\rm bif}$ is the number of unique retained type-4 graph vertices. Type-4 bifurcation entries retained in the underlying metadata but absent from the endpoints of the cleaned filament catalogue are therefore not counted as retained network bifurcations.

This graph construction also motivates the decomposition of halo connectivity used in the main text. For a halo associated with a type-3 maximum, the connectivity $\kappa$ counts the distinct type-3 maxima reached by following its local filament arms through any intervening retained type-4 bifurcations. We separate this into the number of distinct filament arms, $\mu$, and the additional branching contributed by bifurcations along those arms,
 
\begin{equation}
    \kappa=\mu+b.
\end{equation}
This identity is enforced exactly for each halo in the final catalogue. Accordingly, changes in connectivity can be separated into changes in the number of distinct filament arms and changes in the additional branching structure carried by those arms. When presenting binned summary statistics, we compute the corresponding quantities from these per-halo measurements; non-linear summaries such as medians do not themselves need to obey the above identity exactly.

\begin{figure}
\includegraphics[width = \columnwidth]{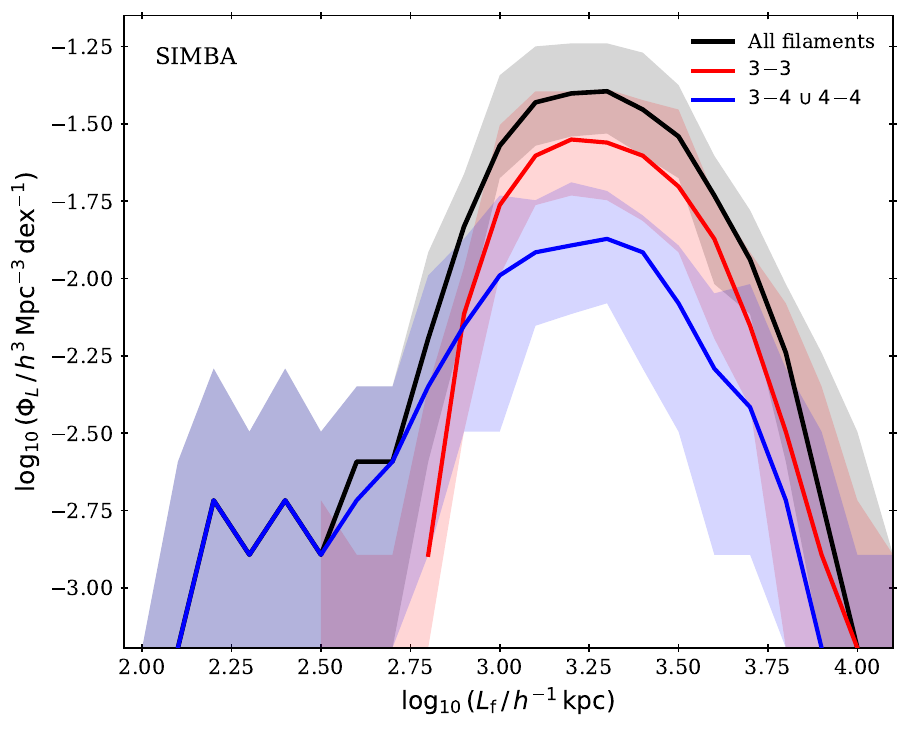}
\vspace*{-5mm}
\caption{Filament length function at $z=0$ for the SIMBA CV ensemble, decomposed by connection type in the cleaned DM-derived network of the hydrodynamic simulation, extracted from the mean-normalised density field. We show the differential filament length function, $\Phi_L=dN/(V\,d\log_{10}L_{\rm f})$, for all cleaned filaments (black), maxima--maxima connections ($3$--$3$; red), and filaments with at least one retained bifurcation endpoint ($3$--$4\cup4$--$4$; blue). These two endpoint classes form an exact partition of the cleaned filament catalogue because type-2 saddles are contracted out during graph post-processing (Figure~\ref{fig:filament_definitions}). Solid lines show the median across the 27 CV realisations and shaded regions show the full CV-to-CV range. The $3$--$3$ population first appears in the median distribution at $\log_{10}(L_{\rm f}/h^{-1}\,{\rm kpc})\simeq2.8$, whereas bifurcation-involving filaments extend to substantially shorter lengths. At intermediate and large lengths the $3$--$3$ population dominates, and extends to larger characteristic maximum lengths than the bifurcation-involving population.}
\label{fig:FLF_decomposed} 
\end{figure}

Figure~\ref{fig:FLF_decomposed} shows how the filament length function of the final cleaned network is distributed between its two endpoint classes. We separate direct connections between two type-3 maxima ($3$--$3$) from filaments containing at least one retained type-4 bifurcation ($3$--$4$ or $4$--$4$). Because type-2 saddles are contracted out during graph cleaning, these two populations form an exact partition of the final filament catalogue. For each individual CV realisation,
\begin{equation}
    \Phi_{L,\mathrm{all}}
    =
    \Phi_{L,33}
    +
    \Phi_{L,\mathrm{bif}},
\end{equation}
where $\Phi_{L,\mathrm{bif}}\equiv\Phi_{L,34}+\Phi_{L,44}$. This equality applies to the individual realisation-level distributions; the median distributions shown in Figure~\ref{fig:FLF_decomposed} does not need to add exactly bin-by-bin because the median is a non-linear summary across the CV
ensemble.

The cleaned catalogue is numerically dominated by maxima--maxima connections. Across the 27 SIMBA CV realisations, the median fractions of the cleaned filament population are approximately $0.63$ for $3$--$3$, $0.35$ for $3$--$4$, and only $0.025$ for $4$--$4$. The rarity of $4$--$4$ connections motivates grouping the two type-4-containing classes  when examining the filament length function, while retaining them separately in the graph representation itself.

The decomposition is strongly length dependent. The median bifurcation-involving distribution is already populated at $\log_{10}(L_{\rm f}/h^{-1}\,{\rm kpc})\simeq2.1$ and accounts for the shortest cleaned filaments. By contrast, the median $3$--$3$ distribution remains zero until the bin centred at $\log_{10}(L_{\rm f}/h^{-1}\,{\rm kpc})=2.8$. Around $\log_{10}(L_{\rm f}/h^{-1}\,{\rm kpc})\simeq2.9$ the two contributions become comparable, after which $3$--$3$ filaments dominate the median length function over most of the intermediate- and long-length regime.

The two populations also differ at the high-length end. Across the CV ensemble, the median of the maximum $3$--$3$ filament length is $\simeq9.96\,h^{-1}\,{\rm Mpc}$, compared with $\simeq7.97\,h^{-1}\,{\rm Mpc}$ for filaments containing a retained bifurcation. Thus, the longest surviving connections are preferentially direct maxima--maxima links, although bifurcation-containing filaments remain present over a broad range of filament lengths.

This behaviour clarifies the role of retained type-4 bifurcations in the cleaned network. Their principal contribution to the filament length function is at the short-length end, where complex branching regions are represented by multiple non-overlapping filaments terminating at an internal bifurcation. Collapsing these bifurcation points into a purely maxima--maxima graph would therefore alter the short-scale filament length distribution and erase information about internal network branching. Retaining type-4 vertices preserves this local branching structure while keeping halo association restricted to type-3 maxima, which is also the distinction required for the multiplicity--connectivity decomposition used in the main analysis.

\begin{figure*}
\includegraphics[width=\textwidth]{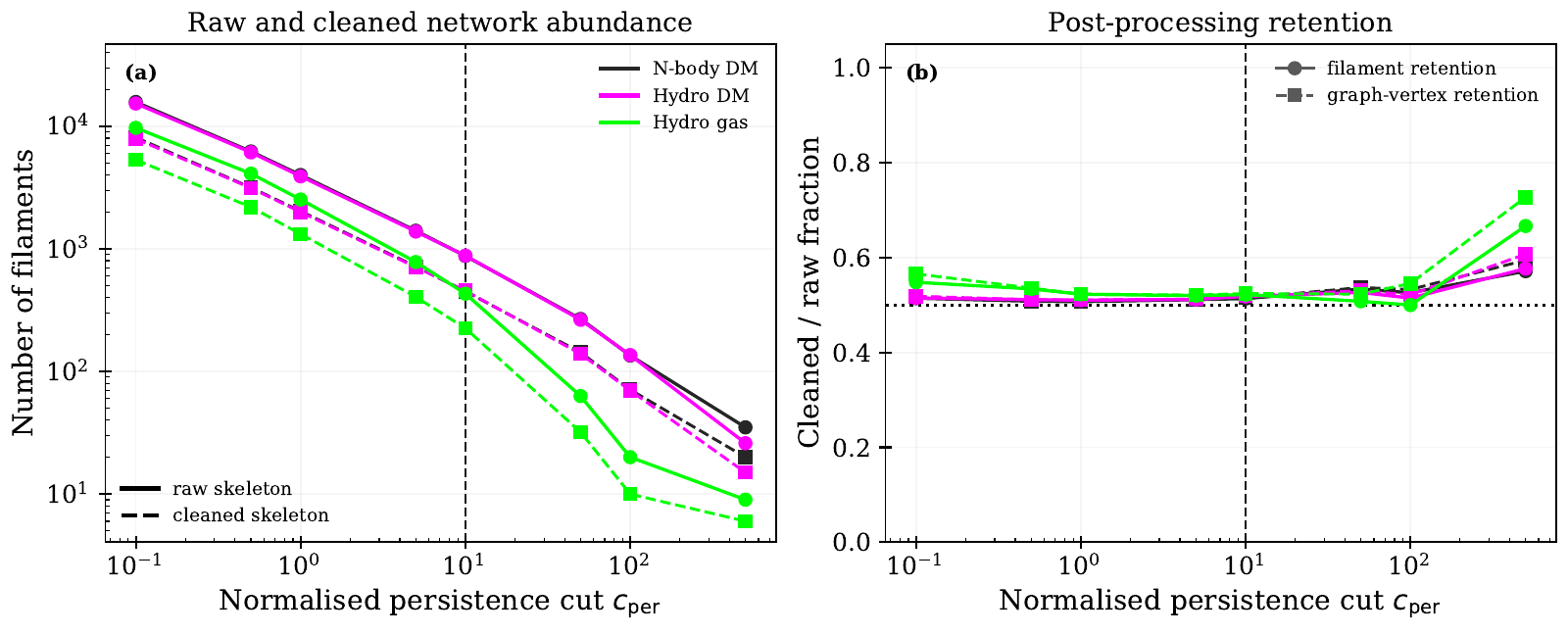}
\caption{Effect of graph post-processing on the persistence-selected filament network for the SIMBA CV\!\_0 realisation at $z=0$. The input fields are mean-normalised and the same normalised persistence threshold is applied to the \nbody\ DM (black), hydrodynamic DM (magenta), and hydrodynamic gas (green) fields. \textit{Left:} Number of filament connections in the native persistence-selected skeleton (solid) and after the graph-cleaning procedure described in Figure~\ref{fig:filament_definitions} (dashed), as a function of the dimensionless persistence cut $c_{\rm per}$. Increasing persistence strongly reduces the abundance of both the raw and cleaned networks, with the gas skeleton becoming sparse more rapidly than either DM skeleton. \textit{Right:} Fraction of the raw network retained after post-processing, shown separately for filament connections (circles; solid) and critical points (squares; dashed). The vertical dashed line marks the fiducial choice $c_{\rm per}=10$, while the horizontal dotted line at $0.5$ is included as a visual reference. Around the fiducial threshold, post-processing retains approximately one half of the raw filament and graph-vertex counts for all three tracers. The similar retention fractions indicate that the cleaning procedure does not preferentially simplify one tracer over another over the persistence range relevant to the fiducial analysis. At the largest persistence cuts the networks contain comparatively few surviving structures, and the retention fractions become correspondingly more sensitive to individual graph elements.}
\label{fig:postprocessing_retention}
\end{figure*}

Figure~\ref{fig:postprocessing_retention} provides a complementary check that the graph-cleaning procedure itself does not drive the differences between the networks traced by dark matter and gas. Persistence filtering and graph post-processing represent two distinct stages of the analysis. The persistence threshold first determines which topological structures survive in the \disperse\ skeleton, whereas the subsequent cleaning changes how those  surviving structures are represented as a graph by contracting type-2 saddles, joining the corresponding ridge geometry, and retaining only the type-3 maxima and retained type-4 bifurcations required by our final network definition.

The left panel shows that increasing the normalised persistence threshold reduces the abundance of the raw skeleton by orders of magnitude for all three tracer choices. The \nbody\ and hydrodynamic DM networks remain similar over much of the tested range, while the gas-derived network is systematically less abundant and becomes sparse more rapidly toward large $c_{\rm per}$. The same ordering is present before and after graph post-processing. Thus, the lower abundance of the cleaned gas network is not introduced solely by the cleaning procedure, but is already present in the persistence-selected skeleton from which the cleaned graph is constructed.

The right panel isolates the effect of the post-processing by dividing the cleaned filament and critical-point counts by their corresponding raw values. Over the low- and intermediate-persistence regime, including the fiducial $c_{\rm per}=10$, the retention fractions cluster near one half and are similar for \nbody\ DM, hydrodynamic DM, and hydrodynamic gas. For example, the fiducial SIMBA hydrodynamic DM network shown in Figure~\ref{fig:filament_definitions} is reduced from 880 raw connections to 456 cleaned filaments, corresponding to a filament-count retention fraction of $0.518$. The comparable behaviour among tracers indicates that applying the same graph definition does not selectively remove a substantially larger fraction of the gas network than of the DM networks.

Importantly, the reduction in the number of graph elements should not be interpreted as removal of a comparable fraction of the filamentary ridge geometry. For the same fiducial hydrodynamic DM example, the number of logical filaments decreases by $48.2\%$, whereas the total represented filament length changes by only $0.19\%$ and the number of sampling-point intervals changes by only $0.38\%$. The cleaned network therefore contains far fewer graph connections primarily because intermediate critical-point bookkeeping is contracted and neighbouring pieces are joined into longer graph filaments, rather than because approximately half of the cosmic web backbone has been discarded.

At the most aggressive persistence cuts, the retention fractions increase, particularly for the gas network. These points correspond to very sparse skeletons in which only a small number of high-persistence structures remain, so individual retained or contracted vertices have a much larger effect on the ratio. The high-$c_{\rm per}$ behaviour instead reflects the small number of surviving structures, for which individual retained or contracted vertices have a much larger effect on the retention fraction. Around the fiducial persistence selection, Figure~\ref{fig:postprocessing_retention} shows that  the post-processing provides a stable and broadly tracer-independent mapping from the native \disperse\ skeleton to the cleaned graph used throughout the analysis.

\section{Sensitivity to the persistence threshold}
\label{app:sensitivity}

\subsection{Density normalisation and persistence selection}
\label{app:persistence_normalisation}

The persistence assigned by \disperse\ depends on the scalar field supplied to the topological analysis. For an additive persistence measure, $P=f_{\rm high}-f_{\rm low}$, dividing the density field by its volume mean rescales the persistence according to
\begin{equation}
    P^{\prime}
    =
    \frac{f_{\rm high}-f_{\rm low}}
         {\langle \rho \rangle}
    =
    \frac{P}{\langle \rho \rangle}.
\end{equation}
Consequently, applying the same numerical persistence threshold to density fields with different mean amplitudes does not impose the same effective topological selection. This is particularly important when comparing the DM and gas fields, whose mean densities differ substantially.

\begin{figure*}
\includegraphics[width = \textwidth]{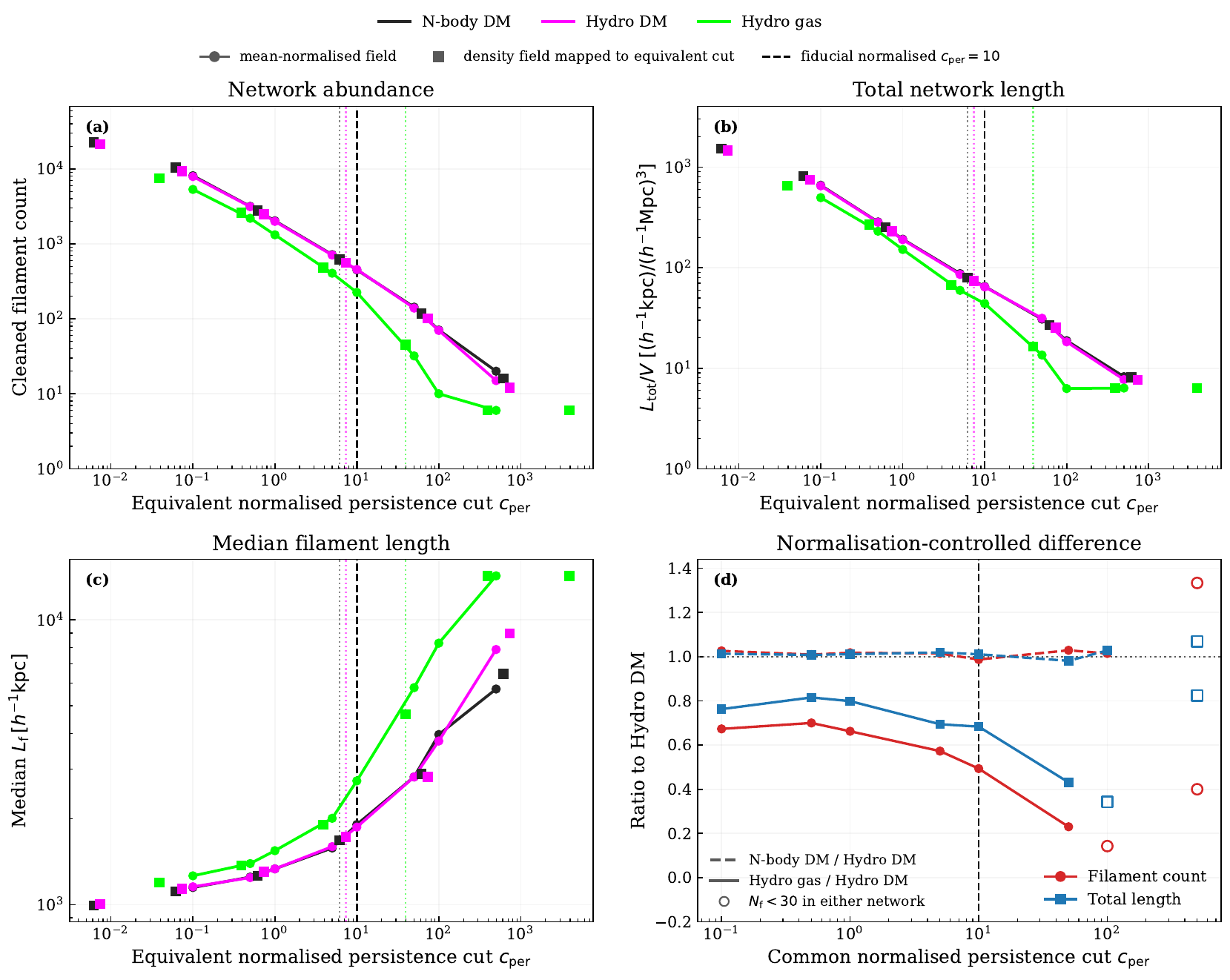}
\vspace*{-5mm}
\caption{Dependence of the fiducial SIMBA filament network on the definition and magnitude of the persistence threshold. Panels (a)--(c) show the number of cleaned filaments, total network length per unit volume, and median filament length, respectively, for skeletons extracted from the \nbody\ DM, hydrodynamic DM, and hydrodynamic gas density fields. Circles show extractions from the mean-normalised fields, $\rho/\langle\rho\rangle$, as a function of the common dimensionless persistence threshold $c_{\rm per}$. Squares show the corresponding native-density diagnostic extractions after mapping their persistence thresholds to the equivalent normalised value, $c_{\rm eq}=c_{\rm native}/\langle\rho\rangle$. The coloured dotted vertical lines indicate the values corresponding to the diagnostic native-density threshold $c_{\rm native}=500$: $c_{\rm eq}=6.16$, $7.36$, and $39.11$ for \nbody\ DM, hydrodynamic DM, and hydrodynamic gas, respectively. The black dashed line marks the fiducial normalised threshold $c_{\rm per}=10$ used throughout the main analysis. Panel (d) shows filament-count and total-network-length ratios at a common normalised persistence threshold, relative to the hydrodynamic DM network. The dashed and solid lines denote \nbody\ DM/hydrodynamic DM and hydrodynamic gas/hydrodynamic DM, respectively. Open symbols mark thresholds for which either network contains fewer than 30 cleaned filaments. Once persistence is defined on the mean-normalised field, the \nbody\ and hydrodynamic DM networks remain closely matched over a broad range of thresholds, whereas the gas network remains systematically sparser. 
By contrast, using raw density grids with a fixed native-density persistence threshold would place the three fields at different effective dimensionless persistence cuts, increasing the apparent difference between the gas- and DM-derived networks and introducing an artificial offset between the \nbody\ and hydrodynamic DM skeletons.
}
\label{fig:persistence_normalisation}
\end{figure*}

Figure~\ref{fig:persistence_normalisation} illustrates this effect for the fiducial SIMBA realisation. As a diagnostic of field normalisation, we also extract skeletons from the native-density fields using the same threshold $c_{\rm native}=500$ on the \nbody\ DM, hydrodynamic DM, and hydrodynamic gas density fields. After expressing these cuts in the units of the mean-normalised field, $\rho/\langle\rho\rangle$, they correspond to $c_{\rm eq}=6.16$, $7.36$, and $39.11$ for \nbody\ DM, hydrodynamic DM, and hydrodynamic gas, respectively. Thus, this nominally common threshold imposes similar effective cuts on the two DM fields but a substantially more restrictive cut on the gas field. The current analysis instead uses a common dimensionless threshold, $c_{\rm per}=10$, after each density field has been divided by its own volume mean.

The mapped native-density measurements closely follow the corresponding mean-normalised persistence ladders in Fig.~\ref{fig:persistence_normalisation}. Where the two persistence ladders overlap, the median absolute difference between the native-density measurements and an interpolation of the normalised persistence ladder is only $0.005$ dex, with a maximum difference of $0.070$ dex. This agreement is consistent with the expected linear rescaling of additive persistence under division of the scalar field by a constant. This agreement confirms that division by the mean provides the expected linear rescaling of additive persistence, placing fields with different mean amplitudes on a common dimensionless persistence scale.

Panels (a)--(c) of Fig.~\ref{fig:persistence_normalisation} show that the global \nbody\ DM and hydrodynamic DM networks remain closely matched over a broad range of common normalised persistence thresholds. This is also evident in panel (d), which compares each network directly with the hydrodynamic DM skeleton at the same $c_{\rm per}$. At the fiducial $c_{\rm per}=10$, the \nbody\ to hydrodynamic DM ratios are $0.987$ in filament abundance and $1.011$ in total network length, whereas the hydrodynamic gas to hydrodynamic DM ratios are $0.493$ and $0.683$, respectively. The gas network therefore remains substantially sparser even after the persistence selection has been placed on the same normalised scale.

The gas--DM difference persists across a broad range of common dimensionless persistence thresholds. As $c_{\rm per}$ is increased, the \nbody\ DM and hydrodynamic DM ratios remain close to unity until the surviving filament samples become small, whereas the gas network is progressively depleted relative to hydrodynamic DM. The open symbols in panel (d) mark thresholds for which either member of a comparison contains fewer than 30 cleaned filaments and are therefore shown only as small-number diagnostics. 
These tests show why the main analysis instead uses mean-normalised density fields with a common dimensionless persistence threshold. Applying a fixed persistence threshold directly to the raw density fields can exaggerate the apparent gas-to-DM difference and can also introduce an artificial difference between the \nbody\ and hydrodynamic DM skeletons.

\begin{figure*}
\includegraphics[width = \textwidth]{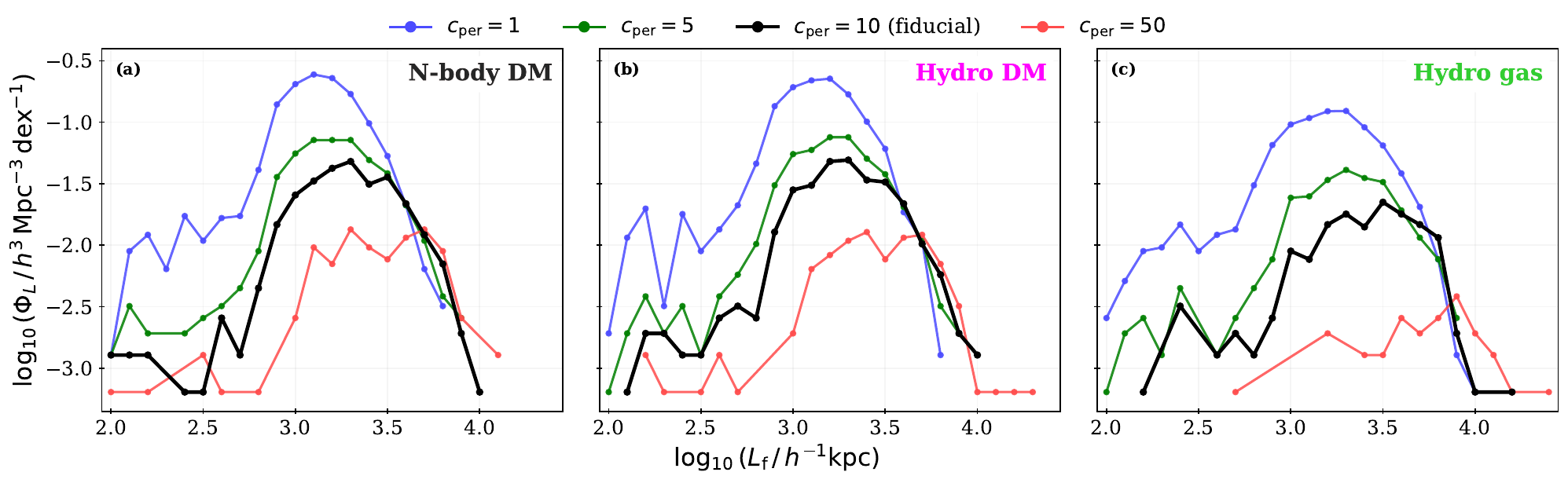}
\vspace*{-5mm}
\caption{Filament length functions for the \nbody\ DM, hydrodynamic DM, and hydrodynamic gas skeletons as the common mean-normalised persistence threshold is varied. All fields are Gaussian smoothed in the same manner before division by their own volume mean, and therefore the same value of $c_{\rm per}$ represents the same dimensionless persistence difference for all three tracers. Lines show $c_{\rm per}=1$, $5$, $10$, and $50$, with the fiducial $c_{\rm per}=10$ highlighted in black. Increasing the persistence threshold preferentially removes shorter structures and lowers the normalisation of the filament length function. The \nbody\ and hydrodynamic DM distributions remain similar throughout this threshold range, whereas the gas filament length function is more strongly suppressed, particularly at short and intermediate lengths. At $c_{\rm per}=50$ the gas catalogue contains only 32 cleaned filaments, so the detailed bin-to-bin structure of that distribution should be interpreted cautiously.}
\label{fig:FLF_persistence}
\end{figure*}

\subsection{Persistence dependence of the filament length function}
\label{app:persistence_flf}

Having placed all three density fields on the same mean-normalised scale, we next test how the filament length distribution depends on the remaining choice of persistence threshold. Figure~\ref{fig:FLF_persistence} shows the filament length functions for the \nbody\ DM, hydrodynamic DM, and hydrodynamic gas skeletons at $c_{\rm per}=1$, $5$, $10$, and $50$. In every case the density field, Gaussian pre-smoothing, periodic treatment, and subsequent graph-cleaning procedure are held fixed; only the common dimensionless persistence threshold is varied. The fiducial value used throughout the main analysis is $c_{\rm per}=10$.

Increasing $c_{\rm per}$ lowers the overall amplitude of $\Phi_L$ and preferentially removes short- and intermediate-length structures. The median length of the surviving filament population therefore increases with increasing persistence threshold. This should not be interpreted as individual filaments physically becoming longer. Rather, progressively more restrictive persistence selection removes a larger fraction of the short, lower-persistence population, leaving a catalogue increasingly dominated by longer surviving structures.

The \nbody\ DM and hydrodynamic DM filament length functions respond very similarly to this pruning. At $c_{\rm per}=1$, the two catalogues contain 2031 and 1996 cleaned filaments, respectively, while at the fiducial $c_{\rm per}=10$ they contain 450 and 456. Their median filament lengths at the fiducial threshold are $1913$ and $1874\,h^{-1}\,{\rm kpc}$, respectively. This close correspondence across several persistence thresholds is consistent with the weak baryonic back-reaction inferred from the matched DM-network comparisons in the main analysis.

The hydrodynamic gas skeleton shows a markedly stronger dependence on persistence. Its cleaned filament count decreases from 1322 at $c_{\rm per}=1$ to 225 at $c_{\rm per}=10$ and 32 at $c_{\rm per}=50$. At the same time, the median length of the surviving gas filaments increases from $1548\,h^{-1}\,{\rm kpc}$ to $2723\,h^{-1}\,{\rm kpc}$ and $5785\,h^{-1}\,{\rm kpc}$ across these thresholds. The gas length function is therefore preferentially depleted at short and intermediate lengths as the persistence requirement is strengthened. At $c_{\rm per}=50$, the gas catalogue contains only 32 cleaned filaments, so the detailed bin-to-bin shape of that distribution should be interpreted cautiously.

Most importantly, the qualitative separation between the DM- and gas-derived networks is already present below the fiducial threshold and remains visible throughout the range over which all three catalogues retain substantial statistics. The main result is therefore not tied to the precise choice $c_{\rm per}=10$: a common increase or decrease in the normalised persistence threshold changes the absolute number and length distribution of retained filaments, but does not make the gas skeleton converge to the DM skeleton. We therefore adopt $c_{\rm per}=10$ as the fiducial threshold for the main analysis while treating the variation shown in Fig.~\ref{fig:FLF_persistence} as a robustness test of that choice.

\section{Numerical resolution, smoothing-scale, and finite-volume robustness}
\label{app:numerical_robustness}

The filament catalogue depends operationally on both the grid used to represent the density field and the physical scale over which that field is smoothed before the topological extraction. We therefore use the additional SIMBA calculations to separate two related questions: how strongly the absolute filament length function depends on the adopted smoothing scale, and whether the gas--DM tracer difference remains stable when the numerical representation is changed.

These tests use all 27 SIMBA CV realisations. All density fields are mean-normalised and use the same dimensionless persistence threshold $c_{\rm per}=10$, periodic treatment, \disperse\ settings, and graph post-processing adopted in the fiducial analysis. The fiducial calculation uses a $256^3$ grid with Gaussian smoothing $\sigma=2$ cells. For the $25\,h^{-1}\,\mathrm{Mpc}$ CAMELS box, this corresponds to
\begin{equation}
 \Delta x = 0.0977\,h^{-1}\,\mathrm{Mpc}, \qquad \sigma_{\rm phys} = \sigma\Delta x = 0.195\,h^{-1}\,\mathrm{Mpc}.
\end{equation}
We consider two complementary comparisons. First, we hold the grid fixed at $256^3$ and vary the Gaussian kernel over $\sigma=1$, $2$, and $4$ cells, corresponding to physical widths $\sigma_{\rm phys}=0.0977$, $0.195$, and $0.391\,h^{-1}\,\mathrm{Mpc}$. This directly demonstrates the dependence of the recovered filament catalogue on the physical smoothing scale.

Second, we compare $(N_{\rm grid},\sigma)=(128,1)$, $(256,2)$, and $(512,4)$. These configurations have different grid spacings but the same physical Gaussian width, $\sigma_{\rm phys}=0.195\,h^{-1}\,\mathrm{Mpc}$. The short-stub cleaning scale is also held fixed in physical units at $0.0977\,h^{-1}\,\mathrm{Mpc}$, corresponding to cleaning thresholds of $0.5$, $1$, and $2$ cells, respectively. Because the grid spacing and Gaussian kernel width are changed together, this comparison should not be interpreted as a pure resolution-convergence test. Instead, it tests whether different numerical representations with the same effective physical smoothing recover compatible filament statistics.

\subsection{Dependence of the DM-derived filament length function on gridding and smoothing}
\label{app:dm_flf_numerics}
\begin{figure}
\includegraphics[width = \columnwidth]{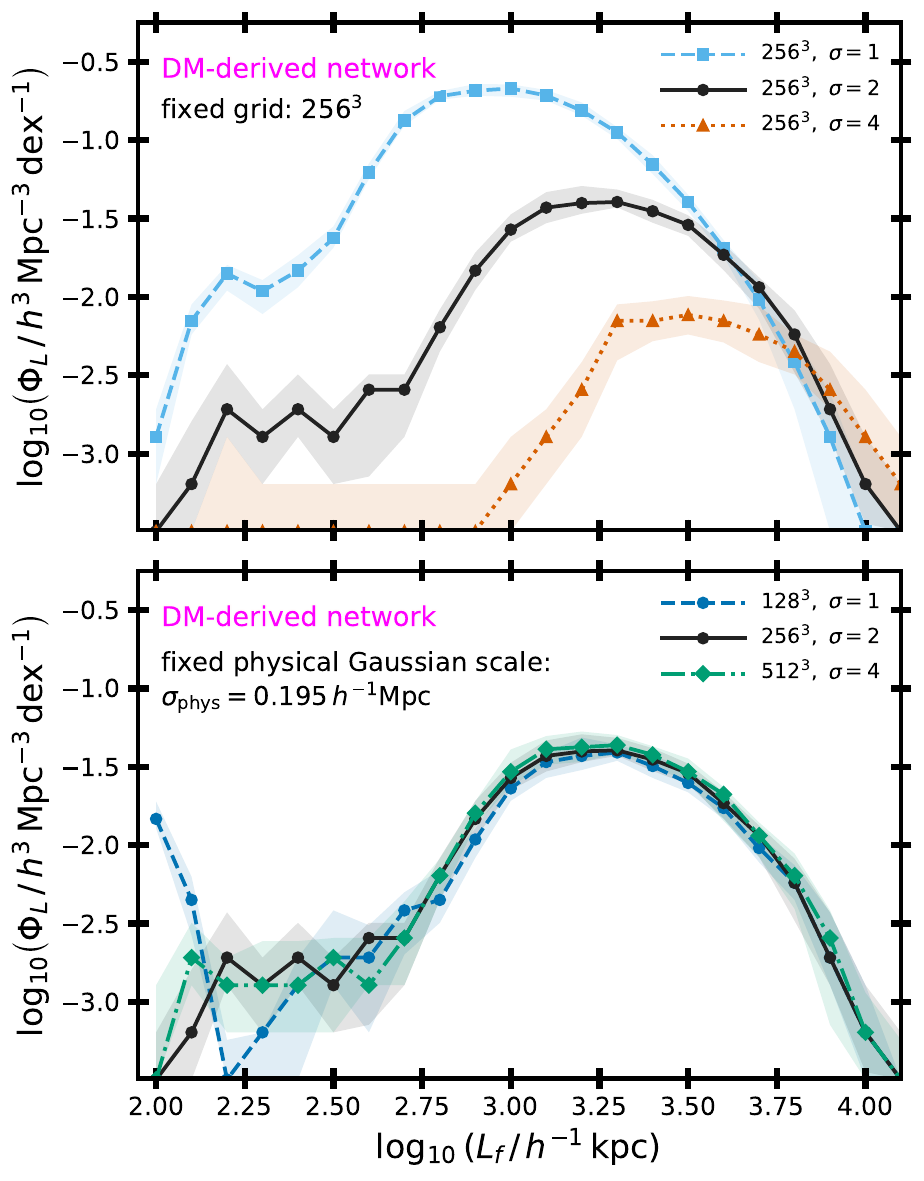}
\vspace*{-5mm}
\caption{Dependence of the SIMBA hydrodynamic DM filament length function on the gridding and Gaussian smoothing choices. Lines show the median $\log_{10}\Phi_L$ across the 27 CV realisations and shaded regions show the 16$^{\rm th}$--84$^{\rm th}$ percentile realisation-to-realisation variation. \textit{Top:} Smoothing-scale dependence at fixed $256^3$ grid resolution for $\sigma=1$, $2$, and $4$ cells. Decreasing the physical smoothing scale recovers substantially more short filaments, while stronger smoothing suppresses the short-filament population and shifts the distribution toward larger $L_{\rm f}$. \textit{Bottom:} Comparison of $(N_{\rm grid},\sigma)=(128,1)$, $(256,2)$, and $(512,4)$, which all correspond to the same physical Gaussian width $\sigma_{\rm phys}=0.195\,h^{-1}\,\mathrm{Mpc}$. The matched-physical-scale calculations give similar filament length functions over the well-populated intermediate-length regime.}
\label{fig:dm_flf_numerics}
\end{figure}

Figure~\ref{fig:dm_flf_numerics} first shows the absolute hydrodynamic DM filament length function, before taking any gas--DM ratio. This makes the sensitivity of the recovered network to the numerical extraction scale explicit.

At fixed $256^3$ grid resolution, changing the Gaussian smoothing scale substantially changes the filament population. Reducing the kernel from $\sigma=2$ to $\sigma=1$ retains many more short structures and increases the overall filament abundance, whereas increasing it to $\sigma=4$ suppresses the short-filament population and shifts the surviving distribution toward larger $L_{\rm f}$. The absolute filament length function is therefore not independent of the physical smoothing scale used to define the resolved cosmic web.

The lower panel instead compares the three calculations with matched physical Gaussian smoothing, $\sigma_{\rm phys}=0.195\,h^{-1}\,\mathrm{Mpc}$. The resulting filament length functions are substantially more similar despite the factor-of-four range in grid spacing. In particular, the $256^3$ and $512^3$ results agree closely over the well-populated intermediate-length regime. This comparison indicates that much of the variation seen when the numerical setup is changed is associated with the effective physical smoothing scale rather than with the grid size in isolation.

\subsection{Stability of the gas--DM tracer response}
\label{app:tracer_response_numerics}

Although the absolute filament catalogue depends on the numerical scale of the extraction, the principal result of this work is differential: gas and DM are compared after applying the same numerical choices to both tracers. We therefore next ask whether the gas--DM response is more stable than either absolute filament length function individually.

\begin{figure}
\includegraphics[width = \columnwidth]{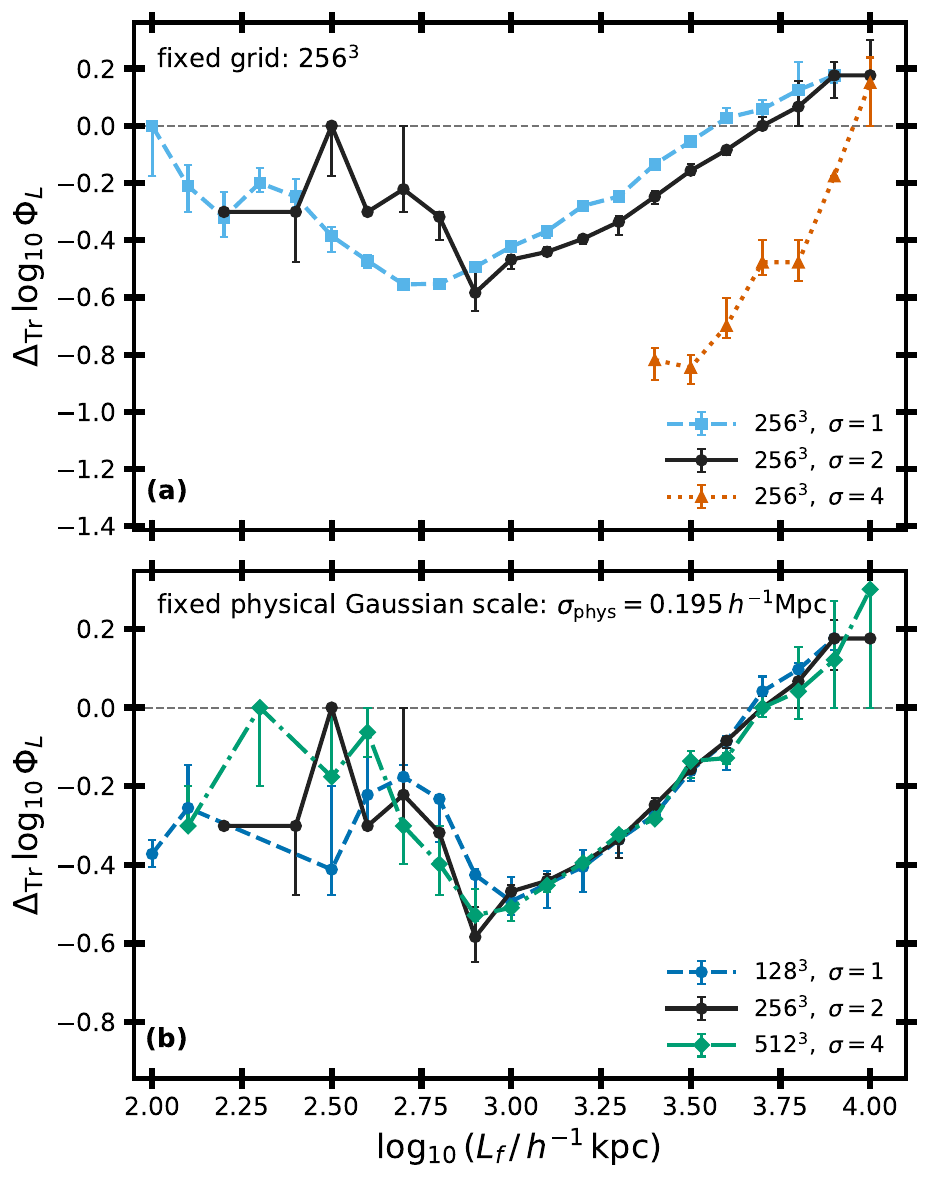}
\vspace*{-5mm}
\caption{Sensitivity of the SIMBA gas-to-DM filament response to the gridding and Gaussian smoothing choices. We show the paired tracer response $\Delta_{\rm Tr}\log_{10}\Phi_L =\log_{10}(\Phi_{L,\rm gas}/\Phi_{L,\rm DM})$ as a function of filament length. Points give the median across the 27 CV realisations and error bars show the 68\% bootstrap confidence interval on the median. Only bins with valid paired measurements in at least 20 CV realisations are shown. \textit{Top:} Smoothing-scale dependence at fixed $256^3$ grid resolution for $\sigma=1$, $2$, and $4$ cells. The detailed scale dependence changes as the physical smoothing scale is varied but the systematic gas--DM difference remains, with significantly lower filament abundance in the gas skeleton compared to DM for low-to-interemediate lengths. \textit{Bottom:} Comparison of $(N_{\rm grid},\sigma)=(128,1)$, $(256,2)$, and $(512,4)$ at the same physical Gaussian width $\sigma_{\rm phys}=0.195\,h^{-1}\,\mathrm{Mpc}$. The gas--DM response is closely reproduced across these matched-physical-scale configurations. The horizontal dashed line marks equal gas and DM filament abundance.}
\label{fig:grid_smoothing_convergence} 
\end{figure}

Figure~\ref{fig:grid_smoothing_convergence} shows
\begin{equation} 
 \Delta_{\rm Tr}\log_{10}\Phi_L = \log_{10} \left( \frac{\Phi_{L,\rm gas}} {\Phi_{L,\rm DM}} \right),
\end{equation}
using the same definition as in Figure~\ref{fig:FLF_DMvsGas}. Gas and DM are paired within each CV realisation before the median response is evaluated. Error bars show the 68\% bootstrap confidence interval on the median from 10,000 bootstrap resamples. For this numerical diagnostic we display only bins containing valid paired gas--DM measurements in at least 20 of the 27 CV realisations.

\subsection{Sensitivity to the finite simulation volume}
\label{app:finite_volume}

The CAMELS CV simulations have a fixed box size of $L_{\rm box}=25\,h^{-1}\,\mathrm{Mpc}$ and therefore do not provide a direct volume-convergence test. The bulk of the recovered filament population lies well below this scale, but the longest filament paths can span a substantial fraction of the box. This is particularly relevant for the gas-derived networks in SIMBA and Swift-EAGLE, where the long-length tail contains a larger fraction of the retained filaments.

As an internal robustness test, we repeated the DM--gas filament length function comparison after excluding all filaments with $L_{\rm f}>0.25L_{\rm box}=6.25\,h^{-1}\,\mathrm{Mpc}$. Because $\Phi_L$ is differential in filament length, all 18 bins whose upper edges lie completely below this threshold are exactly unchanged. 
Their paired raw $p$-values are consequently also identical. When the FDR correction is applied to the same set of testable bins in both comparisons, the significance classification of each of these 18 bins is unchanged in all four simulation suites.
After the cut, the numbers of FDR-significant DM--gas filament length bins are 11, 14, 14, and 19 for ASTRID, IllustrisTNG, SIMBA, and Swift-EAGLE, respectively. The principal short- and intermediate-length tracer differences are therefore not driven by the longest structures in the finite CAMELS volumes.

This test does not replace a genuine volume-convergence study. The 27 CV realisations quantify variation among independent boxes of the same size but do not restore modes larger than the simulation volume. The sparsely populated long-filament tail should therefore be interpreted more cautiously, and larger-volume simulations will be required to test that regime directly.

\section{Robustness of the matched-halo topology measurements}
\label{app:halo_topology_robustness}

The matched-halo topology measurements in the main text require two additional steps beyond the construction of the filament network itself. First, each halo must be associated with a type-3 maximum in the relevant skeleton. Second, comparisons between the hydrodynamic DM- and hydrodynamic gas-derived networks are restricted to the same haloes with valid associations in both tracers. Here we test whether the resulting topology differences could be produced by incomplete type-3 maximum association, by the strict common-halo selection, or by the particular mass coordinate used to organise the sample.

Throughout this appendix we use the same CV ensemble, halo--maximum association procedure, topology definitions, and halo mass binning adopted in the main analysis. The strict hydrodynamic DM--gas sample contains 21,676 haloes across the four simulation suites and 27 CV realisations. For every retained halo, the identity $\kappa = \mu + b$ is satisfied exactly for both the DM- and gas-derived networks.

\subsection{Type-3 maxima association and sample completeness}
\label{app:topology_completeness}

\begin{figure*}
\centerline{
\includegraphics[width=\textwidth]{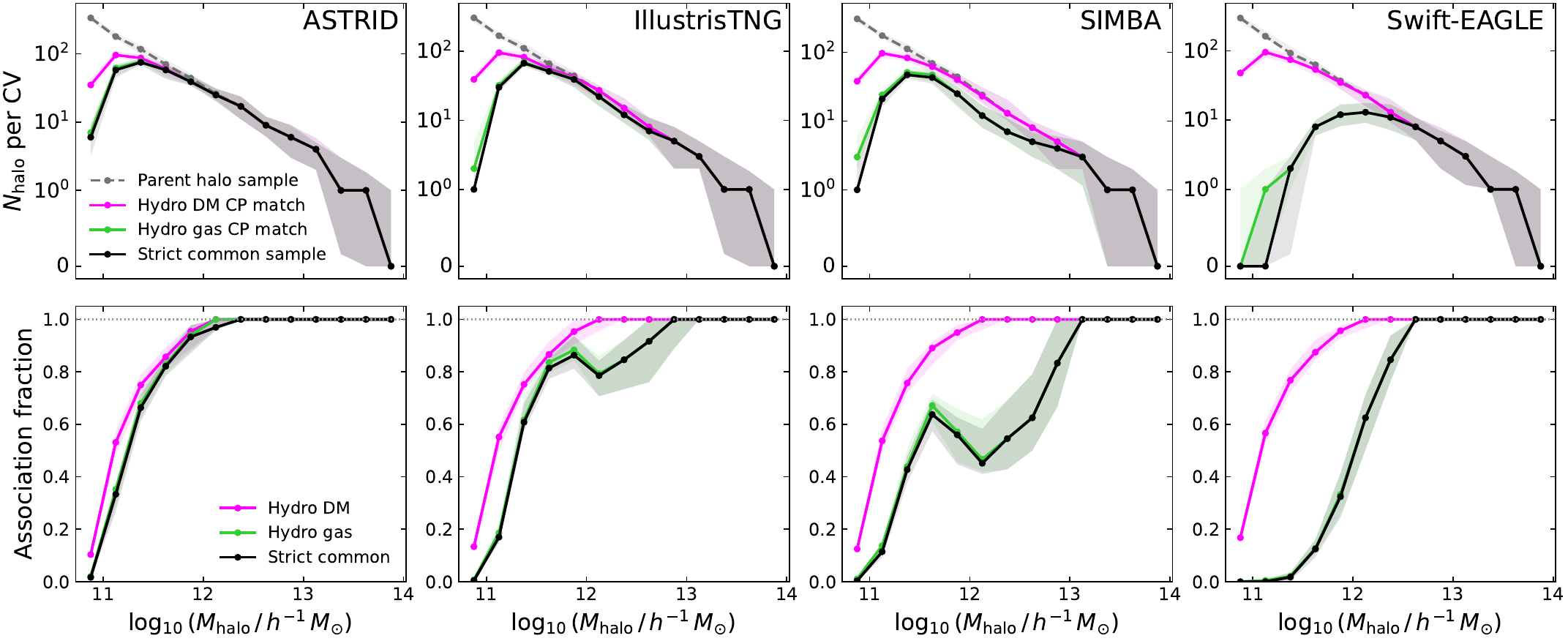}
}
\vspace*{-3mm}
\caption{Type-3 maximum association and sample completeness for the matched hydrodynamic DM--gas topology analysis at $z=0$. Columns correspond to the four simulation suites. \textit{Top:} Median number of haloes per CV realisation in each halo mass bin for the parent hydrodynamic halo sample (grey), haloes with a hydrodynamic DM maximum association (magenta), haloes with a hydrodynamic gas maximum association (green), and the final strict common sample (black). \textit{Bottom:} Corresponding association fractions relative to the parent halo sample. Lines show medians across the 27 CV realisations and shaded regions show the $16^{\rm th}$--$84^{\rm th}$ percentile variation. The strict common sample requires valid type-3 maximum associations and finite topology measurements in both gas and DM tracers. Hydrodynamic gas association is the limiting requirement over much of the low-mass regime, most strongly in SIMBA and Swift-EAGLE, while the association fractions approach unity toward larger halo masses.}
\label{fig:topology_completeness}
\end{figure*}

Figure~\ref{fig:topology_completeness} shows how the sample entering the matched-halo topology analysis is reduced by the type-3 maximum association requirements. The parent sample contains all hydrodynamic haloes in the relevant mass bin, while the subsequent lines show the numbers that can be associated with a type-3 maximum in the hydrodynamic DM skeleton, in the hydrodynamic gas skeleton, and in both simultaneously. The final strict sample additionally requires finite topology measurements for both tracers.

The association completeness is strongly mass dependent. Hydrodynamic DM maxima can generally be associated with a larger fraction of the halo population than hydrodynamic gas maxima, particularly toward lower halo masses. The strict common-halo sample therefore closely follows the gas-association completeness over much of the mass range, showing that the gas--maximum association is usually the limiting requirement. The severity of this effect is also suite dependent. ASTRID reaches high completeness at comparatively low halo mass, IllustrisTNG shows an intermediate behaviour, while SIMBA and especially Swift-EAGLE retain substantially smaller common-halo fractions over a broader low-mass interval.

At sufficiently large halo mass, the association fractions approach unity for all suites and both tracers. The decline in the strict sample at low mass therefore does not reflect a loss of parent haloes, but rather the decreasing probability that the same halo can be robustly associated with maxima in both independently extracted filament networks. This motivates treating the lowest-mass topology measurements with additional caution and testing explicitly whether the strict common-halo requirement shifts the inferred topology relations.

\subsection{Sensitivity to the strict common-halo selection}
\label{app:topology_strict_selection}

The reduced completeness at low halo mass raises a separate question: even when a sufficiently large strict sample remains, could requiring an association in both tracers preferentially select haloes with unusual topology? We test this directly in Figure~\ref{fig:topology_selection_shift} by comparing each tracer's topology measured from all haloes available to that tracer with the topology measured after imposing the strict common-halo selection.

For a topology statistic $X\in\{\kappa,\mu,b\}$, we define the selection shift separately for each tracer as
\begin{equation}
    \Delta_{\rm select}\,X
    =
    \langle X\rangle_{\rm strict}
    -
    \langle X\rangle_{\rm available},
\end{equation}
where the tracer-available sample contains haloes with a valid type-3 maximum association in that tracer alone, while the strict sample requires valid associations in both the hydrodynamic DM and gas skeletons. The comparison is therefore not a gas-minus-DM physical response; it isolates only the effect of imposing the common-sample requirement.

Across most of the mass range with adequate association completeness, the median selection shifts are small and lie close to zero. ASTRID and IllustrisTNG show only weak changes for all three topology statistics. SIMBA exhibits somewhat larger fluctuations toward the lower-mass end, while Swift-EAGLE shows the largest low-mass shift in the DM-derived quantities. These are the same regimes in which Figure~\ref{fig:topology_completeness} shows the strongest reduction in the strict common sample.

The convergence of $\Delta_{\rm select}\,\kappa$, $\Delta_{\rm select}\,\mu$, and $\Delta_{\rm select}\,b$ toward zero as the association completeness increases indicates that the strict same-halo selection does not generate the principal topology differences measured in the well sampled mass range. The lowest-mass bins remain more sensitive to the association criterion and should therefore be interpreted together with the completeness information in Figure~\ref{fig:topology_completeness}.

\subsection{Dependence on the adopted mass coordinate}
\label{app:topology_mass_coordinate}

The fiducial matched-halo topology comparison is organised by the total mass of the hydrodynamic halo. We next test whether the inferred gas-minus-DM response depends on that particular choice of mass coordinate. We repeat the analysis using the total hydrodynamic halo mass, the mass of the central subhalo, $M_{\rm subhalo}^{\rm cen}$, and the stellar mass of the central subhalo, $M_{\star}$, while retaining the same strict common-halo selection throughout.

The alternative coordinates retain essentially the same halo population. A finite central-subhalo mass is available for 21,646 of the 21,676 strict matched haloes (99.86\%), while a finite central stellar mass is available for 21,516 systems (99.3\%). Thus, changing the mass coordinate primarily reorganises the same matched systems rather than introducing a substantially different halo sample.

\begin{figure*}
\centerline{
\includegraphics[width=\textwidth]{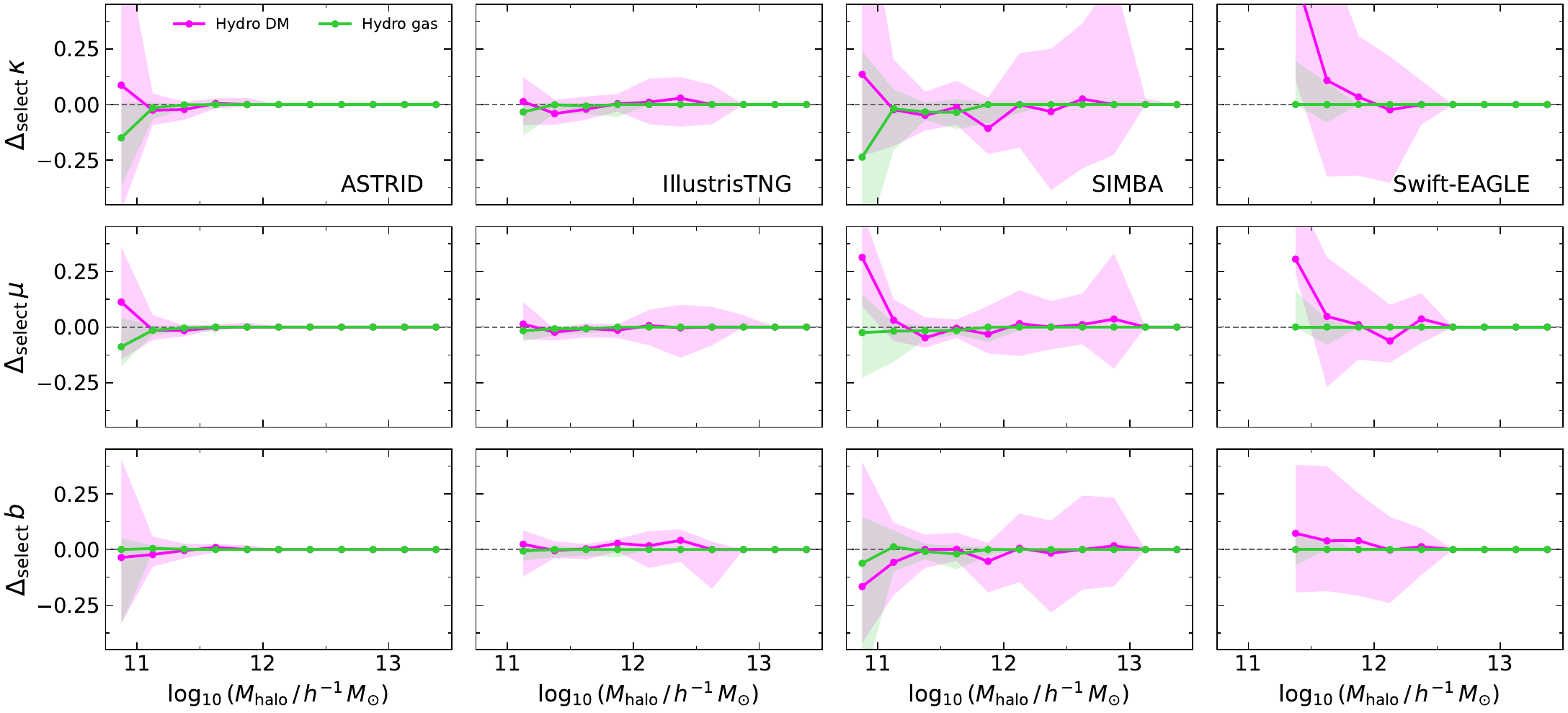}
}
\vspace*{-3mm}
\caption{Effect of the strict common-halo selection on the inferred halo topology at $z=0$. Columns correspond to the four simulation suites and rows show connectivity ($\kappa$), multiplicity ($\mu$), and branching ($b$). For each tracer separately, we plot $\Delta_{\rm select}X =\langle X\rangle_{\rm strict} -\langle X\rangle_{\rm available}$, where the available sample contains all haloes with a valid type-3 maximum association in that tracer and the strict sample requires valid associations in both the hydrodynamic DM and gas skeletons. Magenta and green lines correspond to the hydrodynamic DM- and hydrodynamic gas-derived networks, respectively. Lines show the median across the CV realisations and shaded regions show the $16^{\rm th}$--$84^{\rm th}$ percentile variation. The horizontal dashed line marks zero selection shift. Over the mass range with high association completeness, the shifts are generally small; the largest excursions occur toward the low-mass regime where the common-halo sample is least complete (Figure~\ref{fig:topology_completeness}).}
\label{fig:topology_selection_shift}
\end{figure*}

\begin{figure*}
\centering
\includegraphics[width=\textwidth]{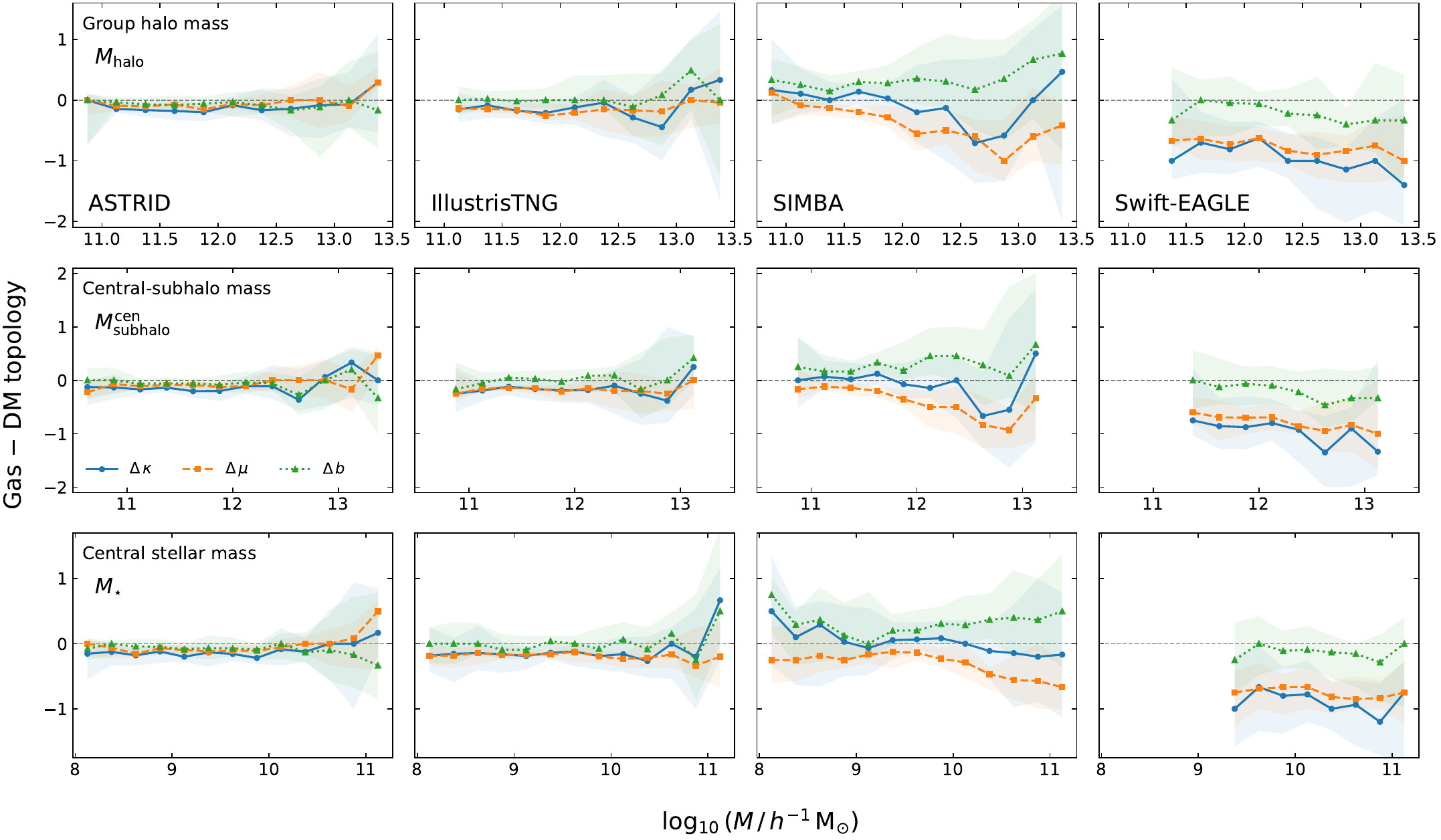}
\caption{Robustness of the paired gas-minus-DM halo topology response to the adopted mass coordinate at $z=0$. For each simulation suite and topology statistic, we compare $\Delta_{\rm Tr} X=X_{\rm gas}-X_{\rm DM}$ for $X\in\{\kappa,\mu,b\}$ when the strict matched-halo sample is organised by total hydrodynamic halo mass (top), central-subhalo mass $M_{\rm subhalo}^{\rm cen}$ (middle), or central stellar mass $M_{\star}$ (bottom). Lines show the median response across the 27 CV realisations and shaded regions show the $16^{\rm th}$--$84^{\rm th}$ percentile variation; the horizontal reference line marks zero gas--DM difference. Systems without a finite value of the adopted mass coordinate are excluded from that particular representation. The characteristic suite-dependent responses remain visible under all three choices: Swift-EAGLE retains negative connectivity and multiplicity offsets, while SIMBA retains a negative multiplicity response and positive branching response that partially compensate in the total connectivity.}
\label{fig:topology_mass_coordinate}
\end{figure*}

Figure~\ref{fig:topology_mass_coordinate} compares the paired gas-minus-DM responses
\begin{equation}
    \Delta\kappa
    =
    \kappa_{\rm gas}
    -
    \kappa_{\rm DM},
    \qquad
    \Delta\mu
    =
    \mu_{\rm gas}
    -
    \mu_{\rm DM},
    \qquad
    \Delta b
    =
    b_{\rm gas}
    -
    b_{\rm DM}
\end{equation}
under the three choices of mass coordinate. The principal suite-dependent responses remain qualitatively unchanged.

Swift-EAGLE shows the clearest and most persistent tracer difference. Connectivity and multiplicity are lower in the gas-derived network throughout the well sampled mass range for all three mass coordinates, while the branching response is smaller in magnitude. SIMBA retains a qualitatively different decomposition: its gas-derived multiplicity is systematically reduced, whereas its branching contribution is enhanced. These two responses partially compensate in the total connectivity, which consequently remains much closer to zero than either component separately.

ASTRID and IllustrisTNG exhibit smaller gas--DM offsets over most of the well-populated range, although individual bins fluctuate around the broader suite trends. The largest excursions in all suites occur toward the sparsely sampled ends of the mass distributions, where the scatter across CV realisations also increases.

The persistence of the same characteristic responses when binning by total halo mass, central-subhalo mass, or central stellar mass shows that the suite-dependent gas--DM topology differences are not specific to one particular mass parametrisation. In particular, the strong suppression of connectivity and multiplicity in Swift-EAGLE and the compensating multiplicity--branching response in SIMBA remain visible when the matched systems are organised by properties of the central subhalo or central galaxy.

Taken together, Figures~\ref{fig:topology_completeness}--\ref{fig:topology_mass_coordinate} separate the effects of sample completeness and selection from the tracer-dependent topology signal. Type-3 maximum association substantially limits the common-halo sample toward low masses, particularly for the gas skeleton in SIMBA and Swift-EAGLE, and those bins accordingly show the largest sensitivity to the strict selection. Once the association completeness is high, however, imposing the common-halo requirement produces only small shifts in the mean topology relations. The principal suite-dependent gas--DM responses also persist when the same systems are organised by three different mass coordinates. The topology differences reported in the main analysis therefore cannot be attributed solely to the strict matching selection or to the particular mass variable used to bin the matched halo population.

\begin{figure*}
\centerline{\includegraphics[width = \textwidth]{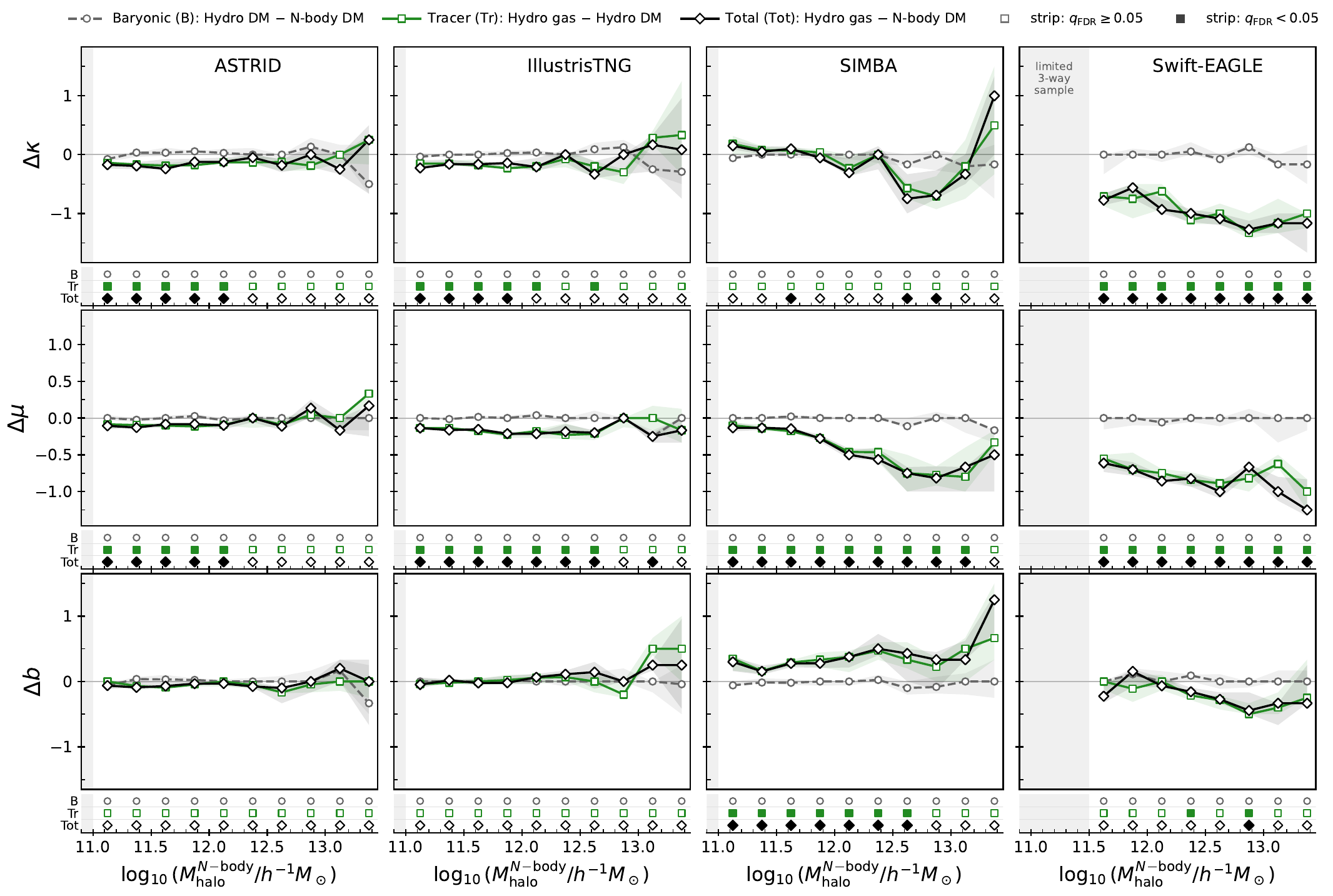}}
\vspace*{-3mm}
\caption{Decomposition of the halo-centred topology response into baryonic and tracer contributions. Columns show ASTRID, IllustrisTNG, SIMBA, and Swift-EAGLE, while rows show the change in connectivity, \(\Delta\kappa\), multiplicity, \(\Delta\mu\), and branching, \(\Delta b\), as a function of matched \nbody\ halo mass. For a topology statistic \(T\in\{\kappa,\mu,b\}\), the baryonic response is defined as \(\Delta T_{\rm B}=T_{\rm Hydro\,DM}-T_{N\!-\!\rm body\,DM}\) (grey dashed lines), the tracer response as \(\Delta T_{\rm Tr}=T_{\rm Hydro\,gas}-T_{\rm Hydro\,DM}\) (green solid lines), and the total response as \(\Delta T_{\rm Tot}=T_{\rm Hydro\,gas}-T_{N\!-\!\rm body\,DM}\) (black solid lines). All three quantities are evaluated for the same three-way matched halo sample. Each line shows the median of these CV-level responses, and shaded regions show the 68\% bootstrap confidence interval on that median. The narrow strips below each panel show the corresponding FDR-corrected significance for the baryonic (B), tracer (Tr), and total (Tot) responses: open markers denote \(q_{\rm FDR}\geq0.05\), while filled markers denote \(q_{\rm FDR}<0.05\). The vertical grey shaded region in each column marks the mass range where too few matched haloes are available for the exact three-way comparison. Overall, the total $N$-body DM to hydrodynamic gas response is dominated by the tracer contribution rather than by baryonic modification of the DM-defined topology, although the form and magnitude of this tracer response remain strongly model dependent.}
\label{fig:three_way_topology_decomposition}
\end{figure*}

\subsection{Three-way decomposition of the halo topology response}
\label{app:appendix_threeway}
The main text shows that the topology difference between the hydrodynamic DM- and gas-derived networks is substantially larger than the corresponding $N$-body--hydrodynamic DM difference. Here we separate the baryonic and tracer contributions to the total topology response using the exact three-way halo sample defined in \S\ref{subsubsec:matched_halo_connectivity}. We use the baryonic, tracer, and total responses defined in \S\ref{subsubsec:kappa_mu_branch} and show their mass dependence in Figure~\ref{fig:three_way_topology_decomposition}.

Figure~\ref{fig:three_way_topology_decomposition} shows a clear hierarchy between the baryonic and tracer contributions. The baryonic response remains close to zero for connectivity, multiplicity, and branching across all four suites, and none of the tested baryonic-response mass bins remains significant after FDR correction. The tracer response is generally larger and remains significant across substantial parts of the well sampled mass range. The end-to-end total \nbody\ DM to hydrodynamic gas response therefore tracks the tracer contribution much more closely than the baryonic contribution for the topology statistics measured here.

For ASTRID, the tracer response remains significant in 5 of 10 tested bins for both connectivity and multiplicity, while no branching bin remains significant. IllustrisTNG shows the same general behaviour, with significant tracer responses in 6 of 10 connectivity bins and 7 of 10 multiplicity bins, but again no significant branching response. In both suites, the total response closely follows the tracer contribution over the well sampled mass range. This is consistent with the interpretation from Figure~\ref{fig:DMvsGas_topology_matched} that the principal tracer-dependent change is a reduction in the number of distinct filamentary arms associated with a halo rather than a comparably large change in branching along those arms.

SIMBA shows a qualitatively different decomposition. The tracer contribution to connectivity is not significant, despite significant responses in 9 of 10 multiplicity bins and 7 of 10 branching bins. Relative to the hydrodynamic DM skeleton, gas tracing lowers $\mu$ while increasing $b$, so these two terms partially cancel in $\kappa=\mu+b$. The exact three-way comparison therefore confirms that the small net connectivity response is compatible with substantial changes in the internal decomposition of the local cosmic web network. 

Swift-EAGLE shows the strongest tracer contribution. All 8 tested mass bins remain significant for both tracer connectivity and multiplicity, while 2 of 8 branching bins remain significant. Across the retained bins, the median absolute tracer responses are approximately $1$ in connectivity and $0.78$ in multiplicity. The corresponding baryonic terms are much smaller: the median absolute connectivity response is approximately $0.065$, while the median multiplicity response is consistent with zero. The total Swift-EAGLE response therefore follows the tracer term much more closely than the baryonic term.

The more restricted low-mass range in the Swift-EAGLE three-way panels is a sample-limited effect rather than an absence of low-mass haloes. Fewer low-mass Swift-EAGLE haloes have valid gas-skeleton maximum associations, so the exact three-way sample does not  contain enough matched haloes to be retained in these bins. Once a valid hydrodynamic DM--gas association is available, imposing the additional \nbody\ requirement introduces relatively little further loss: the exact three-way sample retains a median of approximately 95\% of the strict DM--gas sample in Swift-EAGLE. As a consistency check, we repeat the pairwise response measurements using only haloes belonging to the exact three-way sample. The tracer responses remain close to their original pairwise values, including the large negative Swift-EAGLE connectivity and multiplicity responses and the compensating SIMBA multiplicity and branching behaviour. The baryonic responses remain small and centred near zero. The close agreement with the original pairwise responses indicates that the additional three-way selection does not substantially alter the measured connectivity, multiplicity, and branching responses.

\section{Tracer-differential halo topology response in the CAMELS 1P simulations}
\label{app:1p_topology}

The main text characterises the response of the cleaned filament network to the CAMELS one-parameter-at-a-time (1P) variations using the filament abundance and global DM-derived graph statistics. Here we provide an additional diagnostic focused specifically on the halo-centred topology: whether a parameter changes the relative topology traced by gas and DM by an amount that is large compared with the ordinary paired variation among the fiducial CV realisations.

For a topology statistic $T\in\{\kappa,\mu,b\}$, we define the tracer-differential 1P response at parameter value $\theta$ and halo mass $M$ as
\begin{equation}
\Delta_{\rm Tr}^{\rm 1P}\,T(\theta,M) = \left[ T_{\rm gas}(\theta,M) - T_{\rm gas}(\theta_{\rm fid},M) \right] - \left[ T_{\rm DM}(\theta,M) - T_{\rm DM}(\theta_{\rm fid},M) \right],
\label{eq:1p_tracer_topology}
\end{equation}
where each tracer is measured relative to its own fiducial 1P simulation. Thus, $\Delta_{\rm Tr}^{\rm 1P}T=0$ indicates that the gas- and DM-derived topologies respond by the same amount, even if both change relative to the fiducial model.

Because the number of strictly matched halo systems varies across the 1P simulations, the comparison is evaluated only in halo mass bins containing at least 10 strict matched systems at all five values of the parameter being varied. The retained mass range is therefore allowed to differ between simulation suites and parameters rather than interpolating across bins containing too few matched haloes. This restriction is particularly important for Swift-EAGLE, for which no halo mass bin satisfies the adopted requirement for the $\Omega_{\rm m}$ variation and only one bin satisfies it for $A_{\rm SN1}$.

We compare the 1P response against the realisation-to-realisation scatter in the paired DM--gas differences, evaluated using the same hydrodynamic halo sample.
For each simulation suite, halo mass bin, and topology statistic, we define the descriptive ratio
\begin{equation}
R_{\rm CV,\,paired} = \frac{ \left|\Delta_{\rm Tr}^{\rm 1P}T\right| }{ \left(P_{84}-P_{16}\right)_{\rm CV}/2 },
\label{eq:R_CV_paired}
\end{equation}
where $P_{16}$ and $P_{84}$ are the 16$^{\rm th}$ and 84$^{\rm th}$ percentiles of the paired CV gas-minus-DM topology difference. We use $R_{\rm CV,\,paired}$ only to place the 1P displacement on the scale of ordinary paired realisation-to-realisation variation. It is not a statistical significance measure.

\begin{figure*}
\centering
\includegraphics[width=\textwidth]{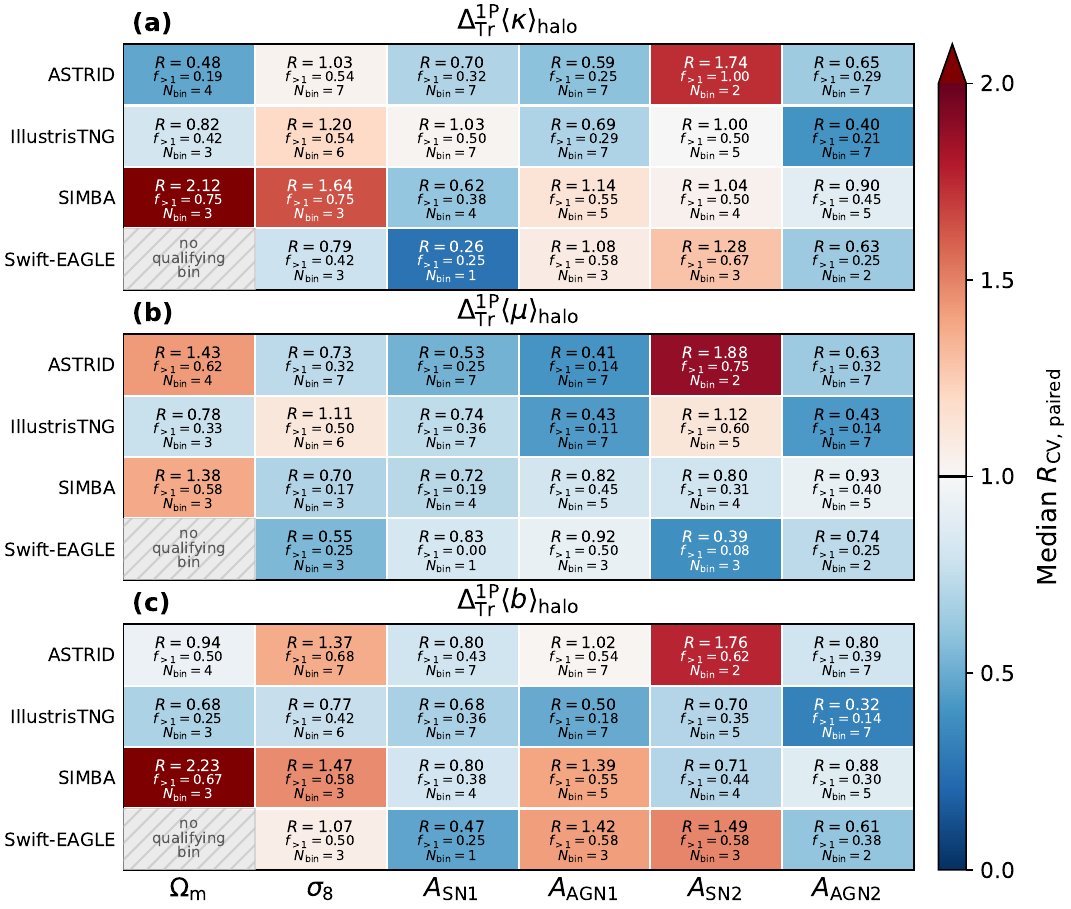}
\caption{Tracer-differential halo topology response to the six CAMELS 1P parameter variations relative to the scatter in the paired CV tracer response.
From top to bottom, the panels show connectivity $\kappa$, multiplicity $\mu$, and branching $b$; rows correspond to ASTRID, IllustrisTNG, SIMBA, and Swift-EAGLE, and columns show $\Omega_{\rm m}$, $\sigma_8$, $A_{\rm SN1}$, $A_{\rm AGN1}$, $A_{\rm SN2}$, and $A_{\rm AGN2}$. For each topology statistic, $\Delta_{\rm Tr}^{\rm 1P}\,T$ is defined by Equation~\ref{eq:1p_tracer_topology}. Cell colour gives the median $R_{\rm CV,\,paired}$ from Equation~\ref{eq:R_CV_paired} over the retained non-fiducial 1P measurements. The diverging colour scale is centred on $R_{\rm CV,paired}=1$: bluer colours indicate a median tracer-differential response smaller than one paired-CV half-width and redder colours indicate a larger response. This reference is descriptive and is not a statistical-significance threshold. Cell annotations give the median $R_{\rm CV,\,paired}$, the fraction $f_{>1}$ of retained non-fiducial measurements with $R_{\rm CV,\,paired}>1$, and $N_{\rm bin}$, the number of halo mass bins containing at least 10 strict matched systems at all five parameter values. Hatched cells marked ``no qualifying bin'' contain no halo mass bin with at least 10 strict matched systems at all five parameter values; this occurs for the Swift-EAGLE $\Omega_{\rm m}$ variation.}
\label{fig:paired_CV_topology_response}
\end{figure*}

Figure~\ref{fig:paired_CV_topology_response} summarises this comparison. The colour scale is centred on $R_{\rm CV,\,paired}=1$, so cells with median $R_{\rm CV,\,paired}<1$ correspond to tracer-differential 1P responses smaller than one paired-CV half-width, whereas cells with median $R_{\rm CV,\,paired}>1$ exceed that descriptive reference scale. This threshold is descriptive and does not define statistical significance. No single ordering of the six CAMELS parameters applies to all three topology statistics or all four galaxy formation models. The strongest $\Omega_{\rm m}$ response occurs in SIMBA, where the median ratio exceeds two for both connectivity and branching, while the corresponding ASTRID and IllustrisTNG connectivity ratios remain below unity and Swift-EAGLE has no qualifying mass bin for this variation. Varying $\sigma_8$ produces median ratios near or above unity for connectivity in ASTRID, IllustrisTNG, and SIMBA and for branching in ASTRID, SIMBA, and Swift-EAGLE, but not for multiplicity in a similarly uniform way.

The feedback parameters are likewise statistic and model dependent. $A_{\rm AGN1}$ is most clearly expressed in branching: the median branching ratio exceeds unity in ASTRID, SIMBA, and Swift-EAGLE, whereas the multiplicity ratios remain below unity in all four suites. $A_{\rm SN2}$ gives the most internally consistent tracer-differential response in ASTRID, where the median ratio exceeds unity for connectivity, multiplicity, and branching; the other suites show more statistic-specific behaviour. By contrast, $A_{\rm AGN2}$ has median $R_{\rm CV,\,paired}<1$ in every qualifying suite--statistic combination shown here. The tracer-differential halo topology response therefore depends on the topology statistic, varied parameter, and galaxy formation model, and should be interpreted together with the number of qualifying matched haloes.

\bsp	
\label{lastpage}
\end{document}